\documentclass[a4paper]{article}
\usepackage{natbib}
\usepackage[margin=25mm]{geometry}
\usepackage{hyperref}
\usepackage{authblk}
\usepackage{parskip}
\usepackage{centernot}
\usepackage{multirow}
\usepackage{bbm}
\usepackage{algorithm}
\usepackage{algpseudocode}
\usepackage{enumerate}
\usepackage{amsmath}
\usepackage{amsthm}
\usepackage{amsfonts}
\usepackage{amssymb}
\usepackage{graphicx}
\usepackage{verbatim}
\usepackage{xcolor}
\usepackage{color}
\usepackage{alphalph}
\usepackage{amssymb}
\usepackage{subcaption}
\usepackage{ulem}
\usepackage[table]{xcolor}
\usepackage[dvipsnames]{xcolor}

\newtheorem{theorem}{Theorem}[section]
\newtheorem{proposition}{Proposition}[section]

\newtheorem{lemma}{Lemma}[section]
\newtheorem{corollary}{Corollary}[section]

\newtheorem{assumption}{Assumption}[section]

\newtheorem{remark}{Remark}[section]

\newcommand{\SigmaH}{\widehat{\Sigma}}
\newcommand{\SigmaT}{\widetilde{\Sigma}}
\newcommand{\spans}[1]{{\text{span}\{#1 \} }}
\newcommand{\matnR}{\mathcal{M}_n (\R)}
\newcommand{\E}{\mathbb{E}}
\newcommand{\PP}{\mathbb{P}}
\newcommand{\R}{\mathbb{R}}
\newcommand{\N}{\mathbb{N}}

\newcommand{\2}{\rightarrow}

\newcommand{\betaH}{\widehat{\beta}}

\newcommand{\indep}{\perp\!\!\!\perp}
\newcommand{\tr}{\text{tr}}
\newcommand{\trace}{\text{trace}}

\newcommand{\suppY}{\mathcal{Y}} 
\newcommand{\suppX}{\mathcal{X}} 
\newcommand{\dimY}{d_Y} 
\newcommand{\dimX}{d_X} 
\newcommand{\Xbf}{{\bf X}} 
\newcommand{\Ybf}{{\bf Y}} 
\newcommand{\XbfTrain}{\widetilde{\Xbf}} 
\newcommand{\YbfTrain}{\widetilde{\Ybf}} 
\newcommand{\ntrain}{\widetilde{n}} 
\newcommand{\ntest}{n^{\text{test}}}
\newcommand{\distX}{\mathbb{P}_X}
\newcommand{\distY}{\mathbb{P}_Y}
\newcommand{\distYX}{\mathbb{P}_{YX}}
\newcommand{\distYcondX}{\mathbb{P}_{Y \mid X}}

\newcommand{\kerY}{k_{\mathcal{Y}}} 
\newcommand{\kerX}{k_{\mathcal{X}}} 
\newcommand{\bandwidthX}{\sigma_X} 
\newcommand{\bandwidthY}{\sigma_Y} 
\newcommand{\embY}{\phi} 
\newcommand{\embX}{\psi} 
\newcommand{\meanembX}{\mu_{X}} 
\newcommand{\meanembY}{\mu_{Y}} 
\newcommand{\condmeanembYX}{\mu_{Y \mid X}(X)}
\newcommand{\condmeanembYXi}{\mu_{Y \mid X}(X_i)}
\newcommand{\condmeanembYXk}[1]{\mu_{Y \mid X}(X_{#1})}
\newcommand{\condmeanembYx}{\mu_{Y \mid X}(x)}

\newcommand{\HiY}{\mathcal{H}_{\mathcal{Y}}} 
\newcommand{\HiX}{\mathcal{H}_{\mathcal{X}}} 
\newcommand{\elemHiX}{h_{\mathcal{X}}} 
\newcommand{\Hi}{\mathcal{H}} 
\newcommand{\elemHi}{h} 
\newcommand{\subspHi}{Z} 

\newcommand{\HS}{\mathrm{HS}}   
\newcommand{\HSHiX}{\HS(\HiX)} 
\newcommand{\HSHiY}{\HS(\HiY)} 
\newcommand{\HSHiXHiY}{\HS(\HiX, \HiY)} 

\newcommand{\etheo}{\epsilon} 
\newcommand{\eemp}{\widehat{\epsilon}} 
\newcommand{\Ebf}{{\bf E}} 
\newcommand{\Ebfemp}{\widehat{\Ebf}} 

\newcommand{\empsubspHiY}{\widehat{W}} 
\newcommand{\empsubspHiX}{\widehat{V}} 
\newcommand{\theosubspHiX}{V} 
\newcommand{\theosubspHiY}{W} 

\newcommand{\dimsubspHiX}{S} 
\newcommand{\dimsubspHiY}{T} 
\newcommand{\indexsubspHiX}{s} 
\newcommand{\indexsubspHiY}{t} 

\newcommand{\proj}[1]{\Pi_{#1}}

\newcommand{\centmat}[1]{{\textbf{H}_{#1} }} 
\newcommand{\centmatT}[1]{{\widetilde{\textbf{H}}_{#1} }}

\newcommand{\CovYXtheo}{\Sigma^{YX}}   
\newcommand{\CovXYtheo}{\Sigma^{XY}}   
\newcommand{\CovYcondXtheo}{\Sigma^{Y \mid X}}   
\newcommand{\CovYXemp}{\SigmaH^{YX}}   
\newcommand{\CovXYemp}{\SigmaH^{XY}}   
\newcommand{\CovYXempTrain}{\SigmaT^{YX}}   
\newcommand{\CovMatXYempTrain}{\widetilde{C}^{XY}}

\newcommand{\CovXYempTrain}{\SigmaT^{XY}}   

\newcommand{\CovXtheo}{\Sigma^X}     
\newcommand{\CovXtheompinv}{{(\Sigma^{X})}^{ \dagger}}    
\newcommand{\CovXtheoreg}{\CovXtheo_{\empsubspHiX}} 
\newcommand{\CovXemp}{\SigmaH^X}     
\newcommand{\CovXempreg}{\CovXemp_{\empsubspHiX}} 
\newcommand{\CovXempreginv}{{(\CovXemp)}^{-}}

\newcommand{\CovEtheo}{\Sigma^{\epsilon}} 
\newcommand{\CovEtheok}[1]{\Sigma^{\epsilon_{#1}}}
\newcommand{\CovEtheompinv}{{(\Sigma^{\epsilon})}^{ \dagger}}   
\newcommand{\CovEtheosumn}{\overline{\Sigma^{\epsilon_n}}}
\newcommand{\CovEtheoreg}{\CovEtheo_{\theosubspHiY}} 
\newcommand{\CovEemp}{\SigmaH^{\eemp}} 
\newcommand{\CovEempreg}{\CovEemp_{\empsubspHiY}} 
\newcommand{\CovEempreginv}{{(\CovEemp)}^{-}}

\newcommand{\CovYtheo}{\Sigma^Y}     

\newcommand{\evalCovXtheo}{\lambda^{ X}} 
\newcommand{\efunCovXtheoreg}{f^{\empsubspHiX, X}} 
\newcommand{\evalCovXtheoreg}{\lambda^{\empsubspHiX, X}} 
\newcommand{\efunCovXempreg}{\widehat{f}^{\empsubspHiX, X}} 
\newcommand{\evalCovXempreg}{\widehat{\lambda}^{\empsubspHiX, X}} 
\newcommand{\efunCovXYempTrain}{\widetilde{f}^{XY}} 
\newcommand{\evalCovXYempTrain}{\widetilde{\lambda}^{XY}} 
\newcommand{\efunCovEtheo}{f^{\epsilon}} 
\newcommand{\evalCovEtheo}{\lambda^{\epsilon}} 
\newcommand{\efunCovEtheoi}{f^{\epsilon_i}} 
\newcommand{\evalCovEtheoi}{\lambda^{\epsilon_i}} 
\newcommand{\efunCovEemp}{\widehat{f}^{\eemp}} 
\newcommand{\evalCovEemp}{\widehat{\lambda}^{\eemp}} 

\newcommand{\TstatnormHSIC}{\widehat{\mathcal{T}}}
\newcommand{\TstatnormHSICtheo}{\widehat{\mathcal{T}}_{\theosubspHiY}}

\newcommand{\hypnull}{\mathbb{H}_0}
\newcommand{\hypalt}{\mathbb{H}_1}

\newcommand{\XUi}{\widetilde{X}_i}
\newcommand{\XUiT}{\widetilde{X}_i'}
\newcommand{\XbfU}{\widetilde{\Xbf}}
\newcommand{\XbfUT}{\widetilde{\Xbf}'}
\newcommand{\Ye}{\widetilde{Y}}

\newcommand{\Yei}{\widetilde{Y}_i}
\newcommand{\Ybfe}{\widetilde{\Ybf}}

\newcommand{\epsei}{\widetilde{\epsilon}_i}
\newcommand{\epseiT}{\widetilde{\epsilon}_i'}

\newcommand{\betaHUe}{\betaH^{\widetilde{X}, \widetilde{Y}}}
\newcommand{\betaHUeT}{\betaH^{\widetilde{X}, \widetilde{Y}'}}

\newcommand{\boundE}{M_{\epsilon}}
\newcommand{\boundKY}{M_{\mathcal{Y}}}
\newcommand{\boundKX}{M_{\mathcal{X}}}
\newcommand{\boundCovEs}{\zeta^{\eemp, \epsilon} (n, \xi)}
\newcommand{\boundCovEsreg}{\zeta^{ \empsubspHiY, \theosubspHiY} (n, \xi)}
\newcommand{\boundCovXtheoemp}{\zeta^{X} (n, \xi)}
\newcommand{\boundCovXtheoempreginv}{\zeta^{\empsubspHiX} (n, \xi)}

\newcommand{\eigengapCovEtheoreg}[1]{\delta^{\theosubspHiY}_{#1}}
\newcommand{\eigengapCovXtheoreg}[1]{\delta^{\empsubspHiX, X}_{#1}}

\newcommand{\projembX}[1]{\textbf{A}_{#1}}
\newcommand{\projembY}[1]{\textbf{B}_{#1}}
\newcommand{\predprojembY}[1]{\widehat{\projembY{}}_{#1}}
\newcommand{\coeffbasisempsubspHiX}[1]{\widetilde{A}_{#1}}
\newcommand{\coeffbasisempsubspHiY}[1]{\widetilde{B}_{#1}}
\newcommand{\Pproj}{P} 

\newcommand{\gramXtraintrain}{K^{\widetilde{X}, \widetilde{X}}}
\newcommand{\gramYtraintrain}{K^{\widetilde{Y}, \widetilde{Y}}}
\newcommand{\gramXtesttrain}{K^{X, \widetilde{X}}}

\newcommand{\gramYtesttest}{K^{Y, Y}}

\newcommand{\CovELem}{\widetilde{\Sigma}^{\epsilon}}

\newcommand{\CovMatX}[1]{C^X_{#1}}
\newcommand{\CovMatE}[1]{C^{\epsilon}_{#1}}

\title{A Normalised Kernel Test for Independence}

\author[1,*]{Lucy Attwood}
\author[1]{Ghislain Durif}
\author[2]{Philippe Bertolino}
\author[3]{Bertrand Michel}
\author[1,*]{Franck Picard}

\affil[1]{LBMC, ENS de Lyon, CNRS UMR 5239, Inserm U1293,
Université Claude Bernard Lyon 1, 69007 Lyon, France}

\affil[2]{Cancer Research Center of Lyon (CRCL),
Inserm U1052, CNRS UMR 5286, Université Claude Bernard Lyon 1,
69373 Lyon Cedex 08, France}

\affil[3]{Nantes Université, École Centrale Nantes, CNRS,
Laboratoire de Mathématiques Jean Leray (LMJL),
UMR 6629, 44000 Nantes, France}

\affil[*]{Corresponding authors:
\href{mailto:lucy.attwood@ens-lyon.fr, franck.picard@ens-lyon.fr}
{lucy.attwood@ens-lyon.fr, franck.picard@ens-lyon.fr}}

\begin{document}

\maketitle
\abstract{Characterising dependence is a central problem in statistics. Kernel-based measures, such as the Hilbert-Schmidt Independence Criterion (HSIC), are particularly powerful for capturing nonlinear dependence through the cross-covariance of functional embeddings. However, the null distribution of HSIC is generally intractable. It's calibration often relies on computationally demanding permutations. In this work, we revisit kernel independence testing from a regression perspective by extending the multivariate Hotelling-Lawley trace statistic to reproducing kernel Hilbert spaces. This formulation naturally leads to a covariance-normalised independence criterion that accounts for both the variability associated with the estimation of the dependence operator and the residual variability of the response embeddings. 
We use spectral regularisation to introduce a well-defined statistic for which we establish an asymptotic chi-squared null distribution. Specifically we propose a dependence-informed regularisation strategy drawing on principles from kernel partial least squares. This provides finite-dimensional representations of the embedded variables, allowing the nonlinear dependence captured by the test to be visualised and interpreted. We demonstrate the gains in statistical power over HSIC through simulation studies and illustrate the practical benefits of our approach in the analysis of spatial transcriptomics data. Our test outperforms existing methods for identifying spatially variable genes on an independent benchmark.}

\section{Introduction}\label{sec: introduction}
Describing the association between two random variables is a central problem in statistics. The linear correlation between uni-dimensional variables can be measured using the Pearson correlation coefficient. The RV coefficient~\citep{escoufier_traitement_1973} that extends Pearson correlation to multivariate data detects the presence of a linear relationship. Alternatively, one may model a linear relationship between the variables and assess its statistical significance~\citep{wilks_certain_1932, pillai_new_1955, lawley_generalization_1938}. Assuming such a model gives a different meaning to each variable, one being an explanatory variable and the other a response. The Hotelling-Lawley trace statistic normalises an estimator for the model's linear operator by the variance of it's estimation error, therefore correcting by the covariance matrices of the explanatory variable and the error of prediction of the response. It is well suited for inference on multivariate data thanks to its tractable distribution under linearly independence~\citep{Hotelling_Lawley_trace}.

Measures of association based on kernel functions are particularly powerful to capture non-linear dependence. They allow the embedding of complex probability distributions into functional spaces, known as reproducing kernel Hilbert spaces (RKHS), on which statistical properties can be studied. In particular, for characteristic kernel functions, embeddings of the random variables are linearly independent if and only if the variables are independent. Kernel measures of independence can therefore be derived by extending statistics for linear dependence on multivariate data to the functional embedded variables. The dCov Coefficient extends the RV coefficient to RKHSs, computing the correlation between embeddings defined using a distance kernel. Another kernel measure is the Hilbert Schmidt Independence Criterion (HSIC)~\citep{gretton_kernel_2005} which has been successful across a range of domains~\citep{hsic_test, song_supervised_2007, causal_inference_hsic}. Analogous to a statistic computed from the cross-covariance matrix on multivariate data, HSIC takes the norm of the cross-covariance operator between embeddings in their respective RKHSs. Despite it's popularity, HSIC has some limitations. It's distribution under a null hypothesis of independence is an intractable sum of chi-squared. Hence in practice the significance of HSIC is evaluated using permutations, a potentially costly procedure especially for large sample sizes. Furthermore, the HSIC statistic does not account for the variability of estimation. Yet, the Maximum Mean Discrepancy (MMD)~\citep{gretton_kernel_2012}, a kernel statistic for two sample testing, has been shown to be less powerful under certain alternatives than a modified version normalised by a residual covariance operator~\citep{hagrass_spectral_2024}. We suspect the same to be true of HSIC\@. Finally the conclusions drawn from a HSIC test can not go beyond the binary decision based on the $p$-value of the test. There is no possibility of visualising potential dependence or interpreting the impact of the choice of kernel on the form of the embedded variables.

In this work, we propose a normalised version of HSIC for independence testing, inspired by the Hotelling-Lawley trace statistic. Our normalisation accounts for two distinct sources of variability: the covariance structure of the explanatory variables, which governs the estimation variability of the dependence operator, and the residual covariance of the response, which quantifies the variability unexplained by the dependence model. This normalised statistic addresses some limitations of HSIC\@. Under the null hypothesis of independence, we show that this statistic follows an easily tractable chi-squared distribution. Empirically, we show a gain in power over HSIC on both simulated datasets. 

The estimators of these two normalisation operators are defined from a finite number of observations and therefore cannot be full rank on a functional space. For the normalised MMD statistic, ridge regularisation is proposed to compute a well-defined statistic~\citep{NIPS2007_4ca82782}. This requires a choice of the constant hyperparameter which with respect to the embedded variables has no clear interpretation. Furthermore a tractable null distribution only holds when this hyperparameter tends to zero asymptotically. Using spectral truncation to regularise has been shown to have a tractable null distribution~\citep{ozier-lafontaine_kernel-based_2023}. However it can result in a loss of power if the signal of interest lies in the discarded directions. Spectral truncation can equally be interpreted as projecting the embeddings onto a finite dimensional subspace of the RKHSs spanned by the spectral basis of the operator. As in Kernel Principal Component Analysis (KPCA), this is exactly the subspace where the variance of the embeddings is maximal. For the prediction error covariance operator in our statistic we use spectral truncation to regularise, restricting the embedded variables to subspace where this operator is most impactful. For the second covariance operator of the explanatory variable, we address the limitations of both ridge regularisation and spectral truncation by projecting the operator onto the subspace of maximal dependence, if it exists, between the two embedded variables. Hence we maintain the tractable null distribution in the spectral truncation approach whilst minimising the potential loss of power. This regularisation has strong links to the dimension reduction technique Kernel Partial Least Squares (KPLS)~\citep{rosipal_kernel_2001}. 

While dimension reduction is a standard approach to statistical inference in high-dimensional settings, its use as a regularisation mechanism for kernel independence testing provides an interesting connection between dimension reduction and hypothesis testing in RKHSs. Our framework exploits this connection to construct dependence-informed finite-dimensional representations while retaining a tractable asymptotic null distribution. Conversely, it provides a basis for statistical inference on KPLS representations, allowing the significance of the dependence captured by the selected components to be assessed. An additional benefit of spectral regularisation is that projecting the functional embeddings onto finite-dimensional subspaces provides vector representations that can be readily visualised. We demonstrate this on biological datasets, illustrating the form of the embedded variables and their dependence. In particular, this representation allows an interpretation of the impact of the choice of kernel on the test. 

We applied this alternative test in the analysis of single cell spatial transcriptomics data. These datasets storing the activity of tens of thousands of genes in thousands (or recently up to hundreds of thousands) of locations over a tissue contain important information to understand the function of a biological system. A key preprocessing step is to filter the genes, selecting only those whose variation over the space is most informative. These are called spatially variable genes (SVGs). Testing for independence between the locations and gene expression is one of the most common strategies for selecting SVGs. SPARK-X~\citep{sparkx} based on the the HSIC independence test is a one of the most popular SVG selection methods. We show that for this application, where the number of observations is large and measurement errors are present, our tests shows better performance than existing methods on accuracy and robustness on an independent benchmark as well as providing biological insights missed by leading methods when analysed by experts.

In Section~\ref{sec: normHSIC measure}, by considering independence defined via conditional probabilities we defined a normalised kernel statistic. In Section~\ref{sec: independence testing} we give the asymptotic distribution of the statistic under the null hypothesis necessary for testing. Section~\ref{sec: numerical experiments} outlines the experimental results studying the power of this statistic. Section~\ref{sec: real data analysis} extends this to biological data, benchmarking the normalised statistic as a method for spatially variable gene selection in the analysis of single cell spatial transcriptomics.

\section{Kernel Independence Measure}\label{sec: normHSIC measure}
\subsection{Normalised Hilbert Schmidt Independence Criterion}
We consider two random variables $Y \sim \distY$ and $X \sim \distX$ where $\distY$ and $\distY$ are Borel probability measures on the domains $\suppY$ and $\suppX$ respectively. We want to test independence between these variables, i.e.~the hypothesis $\hypnull: Y \indep X$ against $\hypalt: Y \not\indep X$. Kernel-based testing embeds such distributions into Reproducing Kernel Hilbert Spaces (RKHS). Let $\HiY$ and $\HiX$ denote RKHSs associated with positive definite kernels $\kerY$ and $\kerX$, and feature maps $\embY:\suppY\to\HiY$ and $\embX:\suppX\to\HiX$, respectively. We denote the corresponding mean embeddings $\meanembY := \E_Y[\embY(Y)] \in \HiY$, $\meanembX := \E_X[\embX(X)] \in \HiX$ and covariance operators $\CovYtheo : \HiY \2 \HiY$ and $\CovXtheo : \HiX \2 \HiX$ where $\CovYtheo := \E_Y\left[ {\big(\embY(Y)-\meanembY\big)}^{\otimes 2} \right]$, $\CovXtheo := \E_X\left[ {\big(\embX(X)-\meanembX\big)}^{\otimes 2} \right]$.
Standard kernel independence testing considers the null hypothesis $\hypnull:\distYX=\distY\distX$ and quantifies dependence through the cross-covariance operator $\CovYXtheo : \HiY \2 \HiX$ where $\CovYXtheo:= \E_{YX}\left[ \big(\embY(Y)-\meanembY\big) \otimes \big(\embX(X)-\meanembX\big) \right]$. The Hilbert-Schmidt Independence Criterion is a popular measure for dependence defined from this operator as
\[
\mathrm{HSIC}(Y,X) = \|\CovYXtheo\|_{\mathrm{HS}}^2 = \tr\big(\CovYXtheo\CovXYtheo\big).
\]
When the roles of $Y$ and $X$ are asymmetric, for instance when $X$ is viewed as explaining variation in $Y$, independence admits the equivalent conditional-distribution formulation $\hypnull: \distYcondX=\distY$, $\distX\text{-almost surely}$. This setting motivates an alternative measure of dependence based on the conditional mean embedding of $Y$ given $X$, $\condmeanembYX := \E[\embY(Y)\mid X]$. If $\kerY$ is characteristic then $\distYcondX=\distY$ if and only if $\condmeanembYX=\meanembY$, $\distX\text{-almost surely}$, which suggests quantifying dependence through the variation of the conditional mean embedding around the marginal mean embedding. We therefore introduce $\CovYcondXtheo := \E_X\left[ {\big(\condmeanembYX-\meanembY\big)}^{\otimes 2} \right]$, the covariance operator of the conditional mean embedding across the distribution of $X$. In particular, under the preceding assumptions, $\CovYcondXtheo=\mathbf 0$ if and only if $Y\indep X$. This provides the starting point for constructing a normalised measure of dependence based on conditional-distribution variation. Before defining such a measure we first note that
\begin{align*}
    \CovYtheo     &= \E_{XY} \Big[ {\big( \embY(Y) - \condmeanembYX + \condmeanembYX - \meanembY \big)}^{\otimes 2} \Big] \\
    &= \E_{XY} \Big[ {\big( \condmeanembYX - \meanembY \big)}^{\otimes 2} \Big] + \E_{XY} \Big[ {\big( \embY(Y) - \condmeanembYX  \big)}^{\otimes 2} \Big].
\end{align*}
Letting $\etheo = \embY(Y) - \condmeanembYX$ and $\CovEtheo := \E_{XY} \big[ \etheo \otimes \etheo \big]$, we therefore have an ANOVA-type population decomposition $\CovYtheo =  \CovYcondXtheo + \CovEtheo$. This decomposition suggests that the magnitude of $\CovYcondXtheo$ should be assessed relative to the residual variability. We therefore propose a normalised Hilbert-Schmidt Independence Criterion (normHSIC) by considering a signal-to-residual-variation measure of independence in the embedded space
\[
\text{normHSIC}(Y, X) = \tr \Big( \CovEtheompinv \CovYcondXtheo  \Big),
\]
where $\CovEtheompinv$ is the Moore-Penrose inverse of $\CovEtheo$. Our decomposition is related to approaches based on a kernelised coefficient of determination, where the explained variation $\CovYcondXtheo$ is normalised by the total variation through $\CovYcondXtheo {(\CovYtheo)}^{\dagger}$. In contrast, our criterion is closer in spirit to a Fisher-type ratio between explained and residual variation, for which we derive a tractable asymptotic distribution under the null hypothesis.

Under additional compatibility conditions on the conditional mean embedding~\citep{klebanov_rigorous_2020} the conditional mean embedding admits the covariance-operator representation $\condmeanembYx  =  \meanembY + \CovYXtheo \CovXtheompinv \big( \embX(x) - \meanembX \big)$, for $\distX$-almost every $x$, where ${\CovXtheompinv}$ is the Moore-Penrose inverse of $\CovXtheo$. Provided that $\condmeanembYX \in \mathcal{L}^2(\distX)$, it follows that $\CovYcondXtheo = \CovYXtheo \CovXtheompinv \CovXYtheo$, and the dependence measure can equivalently be expressed as
\begin{equation}\label{equ: normHSIC with assump}
    \text{normHSIC}(Y, X) = \tr \Big( \CovEtheompinv \CovYXtheo \CovXtheompinv \CovXYtheo  \Big).
\end{equation}
The validity of the covariance-operator representation of the conditional mean embedding is a recurrent point of discussion in the kernel literature~\citep{klebanov_rigorous_2020}, as it requires compatibility conditions between conditional expectations and the RKHS associated with $X$. We highlight Equation~\eqref{equ: normHSIC with assump} to provide a direct connection between our conditional-distribution formulation and the cross-covariance operators underlying HSIC\@.

\subsection{Empirical Estimators and Regularisation}\label{subsec: empricial estimators}
We construct empirical estimates of the covariance constructed from $n$ i.i.d\. pairs ${(Y_i, X_i)}$. Letting $\embY(\Ybf) = {\big( \embY(Y_1), \ldots, \embY(Y_n) \big)}^\top \in \HiY^n$ and $\embX(\Xbf) = {\big(\embX(X_1), \ldots, \embX(X_n) \big)}^\top \in \HiX^n$ we define $\CovYXemp := n^{-1} \sum_{i=1}^n {\big( \centmat{n}\embY(\Ybf) \big)}_i \otimes {\big( \centmat{n}\embX(\Xbf) \big)}_i$ and $\CovXemp := n^{-1} \sum_{i=1}^n {\big( \centmat{n}\embX(\Xbf) \big)}_i \otimes {\big( \centmat{n}\embX(\Xbf) \big)}_i$ where $\centmat{n} = \mathcal{I}_n - n^{-1}1_n 1_n^\top$ denotes the centering matrix. The estimator $\CovXemp$ is defined from a finite number of observations and hence has finite rank. Regularisation is therefore required to define it's inverse. We propose a regularisation by spectral truncation, which has been shown to open the door to tractable null distributions~\citep{Linear_KT_Antony,lacroix_non-asymptotic_2026}.

Consider projecting the centered embedding of $X$ onto an $\dimsubspHiX$-dimensional subspace $V \subset \HiX$. Standard spectral truncation amounts to selecting the subspace for which the projected embeddings retain the largest possible marginal variation,
\begin{eqnarray*}
\theosubspHiX &:=&  \underset{V' \subset \HiX}{\arg \max} \quad \E_X\left[\left\|\proj{V'}\big(\embX(X)-\meanembX\big)\right\|_{\HiX}^2\right] \quad \text{s.t.} \quad \dim(V') = \dimsubspHiX \\
&=&  \underset{V' \subset \HiX}{\arg \max} \quad \tr\big(\proj{V'}\CovXtheo\proj{V'}\big) \quad \text{s.t.} \quad \dim(V') = \dimsubspHiX,
\end{eqnarray*}
whose solution is the subspace spanned by the $\dimsubspHiX$ leading eigenfunctions of $\CovXtheo$. We detail the equivalence of the two formulations in Section~\ref{subsec: manipulating HS operators}. This results in a Kernel Principal Component Analysis (KPCA)-based regularisation of the embedding space~\citep{jolliffe_principal_2016,mika_kernel_1998}. However, the directions explaining most of the marginal variation of $\embX(X)$ are not necessarily those that are most informative about $\embY(Y)$. We instead propose to select the subspace for which the projected embeddings retain the largest covariance with the embedding of $Y$,
\[
\theosubspHiX := \underset{V' \subset \HiX}{\arg \max} \quad  \tr\left(\proj{V'}\CovXYtheo\CovYXtheo\proj{V'}\right)  \quad \text{s.t.} \quad \dim(V')=\dimsubspHiX.
\]
The solution is the subspace spanned by the $\dimsubspHiX$ leading eigenfunctions of $\CovXYtheo\CovYXtheo$, or equivalently by the leading right singular functions of $\CovYXtheo$. This results in a supervised spectral regularisation closely related to Kernel Partial Least Squares (KPLS)~\citep{rosipal_kernel_2001} which retains directions accounting for the largest cross-covariance between the embeddings of $X$ and $Y$. 

We use these dependence-informed directions to define a regularised inverse of $\CovXtheo$. Letting $\empsubspHiX$ be the subspace spanned by the $\dimsubspHiX$-principal eigenfunctions of the empirical cross covariance operator and $\proj{\empsubspHiX}$ the projection operator onto $\empsubspHiX$, we define the regularised estimator of $\CovXemp$, $\CovXempreg := \proj{\empsubspHiX} \CovXemp \proj{\empsubspHiX}$. Lemma~\ref{lem: rank of CovXreg} shows that under Assumption~\ref{assump: embX isnt in sev strict of HiX} $\CovXempreg$ has rank almost surely $\dimsubspHiX$, which ensures the proper definition of $\CovXempreginv := {\big( \CovXempreg \big)}^{-1}$. 

We define $ \eemp_i = {\big( \centmat{n}\embY(\Ybf) \big)}_i  -  \CovYXemp \CovXempreginv {\big( \centmat{n}\embX(\Xbf) \big)}_i$ and an empirical covariance operator for $\CovEtheo$ as $ \CovEemp = n^{-1} \sum_{i=1}^n \eemp_i \otimes \eemp_i$. As with $\CovXemp$, the $\CovEemp$ is defined from a finite number of observations and is hence singular over the entire functional space $\HiY$. The finite dimensional subspace on which the norm of the operator is greatest can be defined from it's eigenfunctions. To maximise the impact of $\CovEemp$ we define $\CovEempreg := \proj{\empsubspHiY} \CovEemp \proj{\empsubspHiY}$ where $\empsubspHiY$ is the subspace spanned by the $\dimsubspHiY$-principal eigenfunctions of the empirical residual operator. We note that is more commonly described as a spectral truncation regularisation of $\CovEemp$. Under Assumptions~\ref{assump: embX isnt in sev strict of HiX} and~\ref{assump: embY isnt in sev strict of HiY} Lemma~\ref{lem: rank of CovEreg} shows that if  $\dimsubspHiY + 2\dimsubspHiX + 1 \leq \text{min} \big( n, \text{dim}(\HiY) \big)$ then $\CovEempreg$ has rank $\dimsubspHiY$ almost surely. Under these assumptions, and supposing that in practice the dimension of $\HiY$ and $n$ are both much larger than $\dimsubspHiX$ and $\dimsubspHiY$, the inverse $\CovEempreginv := {\big( \CovEempreg \big)}^{-1}$ is therefore well defined.

\section{Independence Testing}\label{sec: independence testing}
Following (\ref{equ: normHSIC with assump}) and using the regularised estimators of covariance operators defined in Section~\ref{subsec: empricial estimators}, we propose to test independence between $Y$ and $X$ using
\begin{equation}
\label{eq:hatTau}   
\TstatnormHSIC = n \tr \big( \CovEempreginv \CovYXemp \CovXempreginv \CovXYemp \big).
\end{equation}
Proposition~\ref{prop: kernel trick on test stat} shows an equivalent construction which allows the statistic to be computed explicitly from the kernel functions $\kerY, \kerX$ and observations $\Ybf, \Xbf$ and $\YbfTrain, \XbfTrain$.  This result uses the `kernel trick' as usual with kernel methods. 

We derive a chi-square asymptotic distribution for $\TstatnormHSIC$ under $\hypnull$, with degrees of freedom determined by the dimensions of the retained subspaces defined in Section~\ref{subsec: empricial estimators}. We denote $\text{dim}(\empsubspHiY) = \dimsubspHiY$ and $\text{dim}(\empsubspHiX) = \dimsubspHiX$. 

Before stating our asymptotic result, an additional precaution is required for the dependence-informed regularisation of $\HiX$. Indeed, under $\hypnull$, $\CovYXtheo=\mathbf{0}$ and consequently $\CovXYtheo\CovYXtheo=\mathbf{0}$. The population criterion used to define the dependence-maximizing subspace is therefore identically zero for every subspace of $\HiX$, so that no particular population subspace is identified under the null. In finite samples, however, $\CovYXemp$ is not exactly zero, even under independence. Estimating $\empsubspHiX$ from $\CovXYemp\CovYXemp$ therefore selects the directions displaying the largest observed empirical dependence. If the same observations are subsequently used to compute $\TstatnormHSIC$, this selection can overfit random fluctuations under the null and invalidate the asymptotic null distribution. To avoid this selection effect, we estimate the dependence-informed subspace $\empsubspHiX$ on an independent training sample ${(\widetilde{Y}_i,\widetilde{X}_i)}_{i \in \{1, \dots, \ntrain\}}$ and compute the test statistic on a separate testing sample. Under $\hypnull$, independence holds after projection onto any such fixed finite-dimensional subspace, allowing the asymptotic null distribution of $\TstatnormHSIC$ to be derived conditionally on the selected subspace. At the same time, under the alternative, the training sample allows the projection to preferentially retain directions carrying dependence between $X$ and $Y$. 

We introduce the following additional assumptions necessary for the asymptotic null distribution to hold.
\begin{assumption}\label{assump: bound kernels}
    The kernels $\kerY$ and $\kerX$ are bounded i.e., $\| \kerY(\cdot, \cdot) \|_{\infty} = \boundKY < \infty$ and \\
     $\| \kerX(\cdot, \cdot) \|_{\infty} = \boundKX < \infty$ for some $\boundKY, \boundKX \in \R^+$.
\end{assumption}
\begin{assumption}\label{assump: rank of CovXtheo}
    The covariance operator $\CovXtheo$ has rank at least $\dimsubspHiX$. Furthermore, the $\dimsubspHiX$ largest eigenvalues $\evalCovXtheo_1, \dots, \evalCovXtheo_{\dimsubspHiX}$ are simple. 
\end{assumption}
\begin{assumption}\label{assump: rank of CovEtheo}
    For $\etheo_i := \embY(Y_i) - \condmeanembYXi$ the operator 
    $
    \CovEtheok{i} = \E \big[ \etheo_i \otimes \etheo_i \mid X_i \big]
    $
    is of rank at least $\dimsubspHiY$ for all $i \in \{1, \dots, n\}$. Furthermore the $\dimsubspHiY$ largest decreasing eigenvalues $\evalCovEtheoi_1, \dots, \evalCovEtheoi_{\dimsubspHiY}$ of $\CovEtheok{i}$ are simple.
\end{assumption}
\begin{assumption}\label{assump: homoscedastity of CovEtheo}
    The operators $\CovEtheok{1}, \dots \CovEtheok{n}$ are homoscedastic on their $\dimsubspHiY$ principal eigenfunctions. In other terms, if $\efunCovEtheoi_1, \dots, \efunCovEtheoi_{\dimsubspHiY}$ are the eigenfunctions of $\CovEtheok{i}$ corresponding to its $\dimsubspHiY$ largest eigenvalues, $\theosubspHiY := \spans{\efunCovEtheoi_1, \dots, \efunCovEtheoi_{\dimsubspHiY}}$ and $\proj{\theosubspHiY}$ is the projection operator onto $\theosubspHiY$, it holds that $ \proj{\theosubspHiY} \CovEtheok{i} \proj{\theosubspHiY} = \proj{\theosubspHiY} \CovEtheo \proj{\theosubspHiY} := \CovEtheoreg$ for all $i \in \{1, \dots, n\}$.
\end{assumption}

\begin{assumption}\label{assump: embX isnt in sev strict of HiX}
    For any strict subspace $V \subset \HiX$, $\PP(\embX(X) \in V) = 0$ almost surely.
\end{assumption}

\begin{assumption}\label{assump: embY isnt in sev strict of HiY}
    For any strict subspace $W \subset \HiY$, $\PP(\embY(Y) \in W) = 0$ almost surely.  
\end{assumption}

\begin{assumption}\label{assump: CME in HiY} For all $x \in \suppX$, $\condmeanembYx \in \HiY$.
\end{assumption}

\begin{theorem}\label{theorem: chi2 of null dist}
    Under Assumptions~\ref{assump: bound kernels},~\ref{assump: rank of CovXtheo},~\ref{assump: rank of CovEtheo},~\ref{assump: homoscedastity of CovEtheo},~\ref{assump: embX isnt in sev strict of HiX},~\ref{assump: embY isnt in sev strict of HiY}and~\ref{assump: CME in HiY} if $\hypnull: Y \indep X$ is true then  
    \[
     \TstatnormHSIC  \underset{n \2 \infty}{\overset{\mathcal{D}}{\longrightarrow}} \chi^2_{\dimsubspHiX \dimsubspHiY} 
    \]
    conditionally to ${(\widetilde{Y}_i,\widetilde{X}_i)}_{i \in \{1, \dots, \ntrain\}}$, for $\ntrain$ fixed. 
\end{theorem}
\textit{Sketch of proof.} 
The Statistic $\TstatnormHSIC$ is defined from observations of $\embY(Y)$ and $\embX(X)$. Once projected onto finite dimensional subspaces, these projected functional observations are random vectors on which a multivariate Central Limit Theorem can be applied to give an asymptotic distribution under the null. However this result requires the finite dimensional subspaces to be deterministic. The regularisation of empirical operators $\CovEemp$ and $\CovXemp$ (see Section~\ref{subsec: empricial estimators}) projects $\embY(Y)$ and $\embX(X)$ onto the subspaces $\empsubspHiY$ and $\empsubspHiX$ respectively. Conditionally to the second set of observations the subspace $\empsubspHiX$ is fixed while $\empsubspHiY$ is random. Using that under the null hypothesis the functions defining $\empsubspHiY$ converge to a deterministic limit $\theosubspHiY$, the multivariate central limit theorem can instead be applied to an intermediate statistic, $\TstatnormHSICtheo$, defined using this fixed limit. This result is shown in Proposition~\ref{prop: part theoretical test stat converges to chi2}. The convergence in probability of $\TstatnormHSIC$ to this intermediate statistic $\TstatnormHSICtheo$ is shown in Proposition~\ref{prop: part theoretical and empirical test stats converge}. The proof of Theorem~\ref{theorem: chi2 of null dist} defines this deterministic basis and combines the two results to give an asymptotic distribution for $\TstatnormHSIC$. The full proof can be found in Appendix~\ref{appendix: proof of null dist}.

\begin{remark}
    Assumption~\ref{assump: bound kernels} is standard in kernel hypothesis testing and holds for example for Gaussian and Laplacian kernels. 
\end{remark}

\begin{remark}
    Assumptions~\ref{assump: rank of CovXtheo} and~\ref{assump: rank of CovEtheo} are restrictive but necessary for the identifiability of the functional eigendirections defining the theoretical subspaces $\theosubspHiX$ and $\theosubspHiY$.
\end{remark}

\begin{remark}
    Assumption~\ref{assump: homoscedastity of CovEtheo} mirrors the standard homoscedasticity assumptions made in linear models. While restrictive, the regularisation of the operator allows it to be weakened to include only the first $\dimsubspHiY$ principal eigendirections. It can be verified using visualisations of the embedded variables and the error of prediction (Section~\ref{sec: projections interpreation on svg application}, Figure~\ref{fig: pituitary figures}).
\end{remark}

\begin{remark}
    Throughout the proof of Theorem~\ref{theorem: chi2 of null dist} the inverse of the operators $\CovXempreg$ and $\CovEempreg$ defined in Section~\ref{subsec: empricial estimators} are used without justifying their existence at each instance. Lemmas~\ref{lem: rank of CovXreg},~\ref{lem: rank of CovEreg} show the inverse of these operators, $\CovXempreginv$ and $\CovEempreginv$, are almost surely well defined  under Assumptions~\ref{assump: embX isnt in sev strict of HiX} and~\ref{assump: embY isnt in sev strict of HiY}. Indeed, these two assumptions can be roughly interpreted as stating that the pushforward distributions of $\distX$ and $\distY$ under $\embX$ and $\embY$ are in general position in their respective RKHSs.
\end{remark}

\begin{remark} Throughout the proof of Theorem~\ref{theorem: chi2 of null dist}, $\etheo_i = \embY(Y_i) - \condmeanembYXi$ is assumed to be in the RKHS $\HiY$. This follows directly from Assumption~\ref{assump: CME in HiY}. The main implication of this Assumption in the  proof is that bounds on the norm of $\etheo$ can be given in terms of the  norm of $\HiY$ in Corollary~\ref{cor: bound on norm epsilon}. Weakening Assumption~\ref{assump: CME in HiY} to suppose $\condmeanembYx \in \mathcal{L}^2(\distX)$ would require additional work.
\end{remark} 

\section{Empirical performance}\label{sec: numerical experiments}

\subsection{Simulation Design}\label{subsec: numerical experiments simulation design}

We reproduce the numerical experiments originally proposed to evaluate HSIC~\citep{hsic_test}. Univariate random variables $Y$ and $X$ are independently generated from different distribution families (Student, Laplace, Uniform, symmetric bimodal mixtures of two Gaussian distributions, and symmetric unimodal mixtures of two Gaussian distributions). Dependence is introduced by applying a rotation matrix parameterised by an angle $\theta \in [0,\pi/4]$ to the paired observations. The resulting variables remain independent when $\theta=0$ and exhibit increasing dependence as $\theta$ increases. To generate higher-dimensional datasets with $d=\dimX=\dimY \in \{1, 2, 4 \}$, independent standard Gaussian noise vectors of dimension $d-1$ are appended to each variable. Finally, the dependence structure is distributed across all dimensions by applying independent random $d$-dimensional orthogonal transformations to $X$ and $Y$. Examples of generated data are presented in Figure~\ref{fig: simulation design}.

We compute normHSIC and HSIC using Gaussian kernels for both $\kerX$ and $\kerY$, with bandwidths $\bandwidthX$, $\bandwidthY$ selected using the median heuristic~\citep{garreau2018}. For normHSIC, $p$-values are obtained from the asymptotic $\chi^2$ distribution established in Theorem~\ref{theorem: chi2 of null dist}, and we investigate the impact of spectral truncation on test performance. For HSIC, $p$-values are computed using the Gamma approximation~\citep{hsic_test}. Simulations are conducted for sample sizes $n \in \{128, 512, 2048\}$ to assess the finite-sample performance of both tests and their asymptotic approximations, as measured by empirical type-I error rates and power. To split the dataset as required for normHSIC we use Bernoulli partitioning with $p = 0.3$ to select  a `training' sample of size $\widetilde{n}$ (see Section~\ref{sec: independence testing}).

\subsection{Calibration}
\begin{figure}
    \centering
    \includegraphics[width=0.9\linewidth]{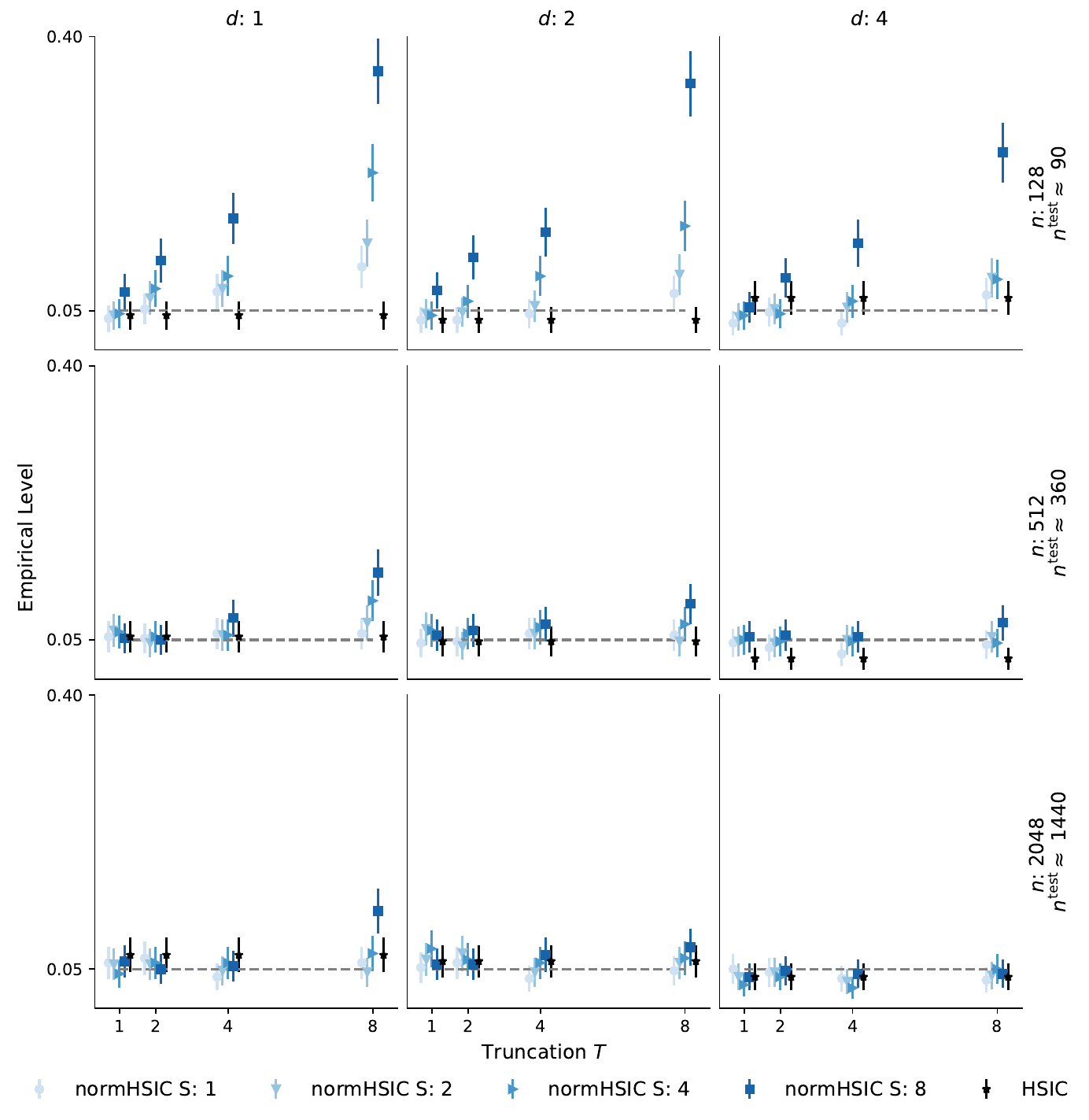}
    \caption{Empirical level at different combinations of truncation hyperparameters $S$ and $T$. For $n \in \{128, 512, 2048 \}$ (rows) and $ d \in \{1, 2, 4\}$ (columns). The size of the test sets as in Theorem\ref{theorem: chi2 of null dist} are noted $\ntest \in \{90, 360, 1440\}$. Marginal Distributions are Student T-Distributions with 3 degrees of freedom.}\label{fig: hsic comparision level dist a}
\end{figure}

Simulations first confirm that normHSIC is well calibrated asymptotically for $X$ and $Y$ of different dimensions $d$ and marginal distributions (Figure~\ref{fig: hsic comparision level dist a}, Figure~\ref{fig: hsic comparision level dist c}, Figure~\ref{fig: hsic comparision level dist g}). Computing the eigendecomposition of the operator $\CovYXemp$ for samples where $\theta = 0$ we observe as expected the eigenvalues are low and decrease quickly to zero (Figure~\ref{fig: sup_mat spectre of CovYX and Cov E}). Therefore the error in estimation of these small eigenvalues impacts the test statistic as the $\dimsubspHiX$ truncation parameter, the number of retained principal directions of $\CovYXemp$, increases. Hence for smaller samples, $n\sim 100$, the empirical level for normHSIC is therefore less controlled as truncation hyperparameters increase. We check that the size of the training sample had moderate impact on empirical level (Figure~\ref{fig: proportion train level}).

\subsection{Power}\label{subsec: numerical experiments power}
\begin{figure}
    \centering
    \includegraphics[width=0.9\linewidth]{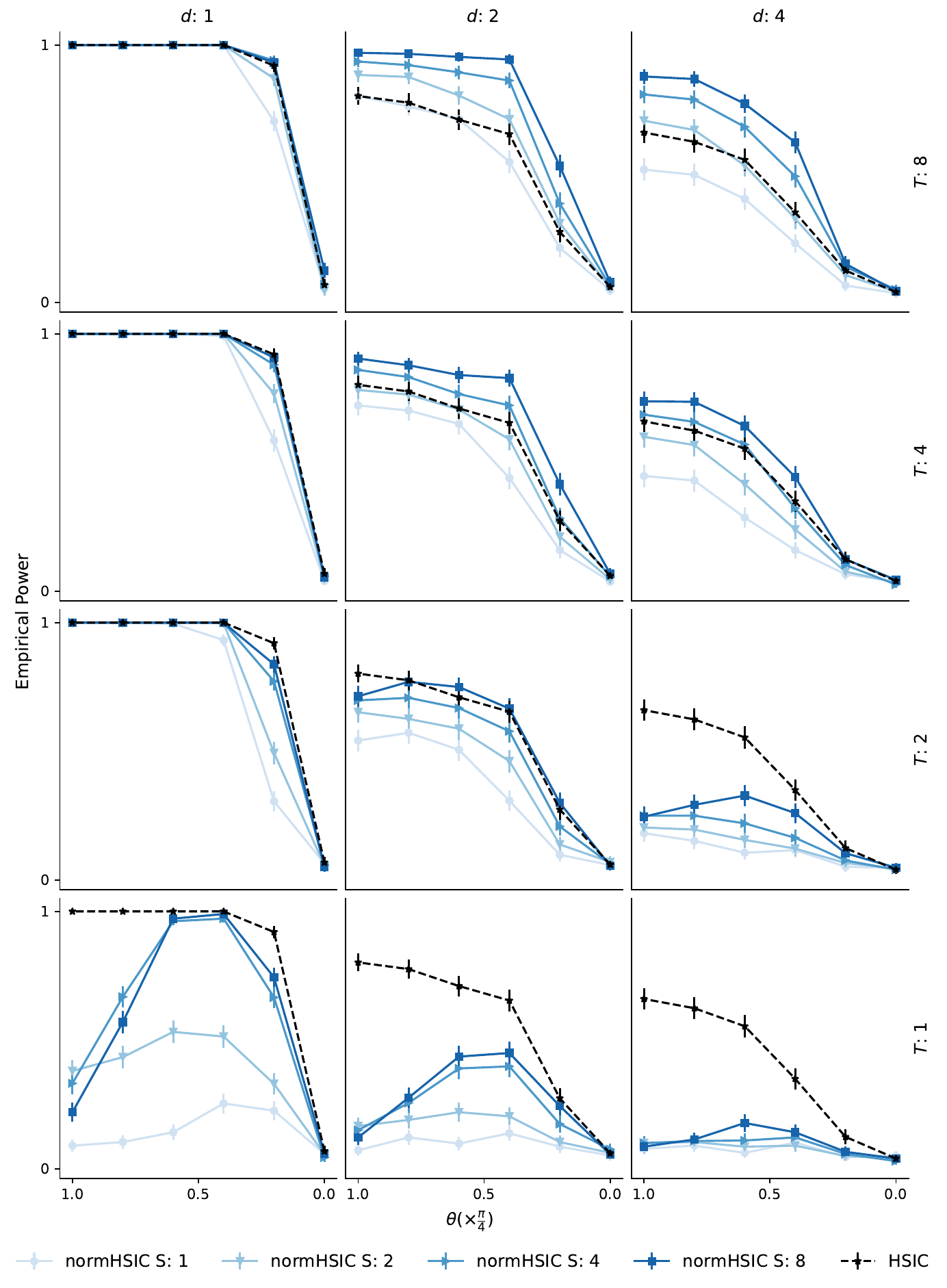}
    \caption{Empirical power against decreasing dependence. For $n = 2048$ ($\widetilde{n} \approx 1440$), $T \in \{8, 4, 2, 1\}$ (rows) and $d \in \{1, 2, 4\}$ (columns). Marginal Distributions are Student T-Distributions with 3 degrees of freedom.}\label{fig: hsic comparision power dist a n 2048}
\end{figure}

We first note that for both normHSIC and HSIC the power of the test decreases as the dimension of the data increases suggesting the difficulty of the problem is controlled by both dimension and the rotation parameter $\theta$ (Figure~\ref{fig: hsic comparision power dist a n 2048}). We observe that taking $\dimsubspHiY = \dimsubspHiX = 4$ is sufficient for normHSIC to achieve the same power as HSIC across dimensions and marginal distributions (Figure~\ref{fig: hsic comparision power dist c n 2048}, Figure~\ref{fig: hsic comparision power dist g n 2048}), given the sample is sufficiently large to be well calibrated (Figure~\ref{fig: hsic comparision power dist a n 2048} taking $n = 2048$). Increasing $\dimsubspHiY$ to $8$, normHSIC is a more powerful test, demonstrating the gain in power due to normalisation and the `Kernel-PLS' type regularisation. We also verified that the impact of the splitting scheme was moderate on power when $\ntrain$, the size of the training sample is moderate (Figure~\ref{fig: proportion train power}).

We observe that normHSIC can suffer from low power for small values of $\dimsubspHiY$, particularly for $\dimsubspHiY = 1$. Taking $\dimsubspHiY$ as such reduces the embedding of $Y$ to a one-dimensional space, which by design of this simulation is not sufficient to capture the dependence between $X$ and $Y$ even if the embedding is non-linear (Figure~\ref{fig: simulation design}). This highlights the possible limitation of regularisation by spectral truncation although admitting $\dimsubspHiY = 1$ is extreme. For this simulation, $\dimsubspHiY = d$ is sufficient to have power competitive with HSIC\@. 

We note that several works have proposed alternatives to HSIC that also achieve improved power, such as methods using aggregation~\citep{schrab_efficient_2023, albert_adaptive_2022} and adaptive kernel learning~\citep{ren2024learning}. This simulation stands to highlight the potential gains in power specifically from the use of a normalised test statistic. Strategies such as aggregation and kernel learning could equally be applied to normHSIC to further improve power. We confirm this for aggregation using the same simulation design (Figures~\ref{fig: hsic comparision quantiles qX power} and~\ref{fig: hsic comparision quantiles qY power}).

\section{Analysing Spatial Transcriptomics Data}\label{sec: real data analysis}

Single-cell transcriptomics has emerged as a powerful framework to measure gene expression at the scale of individual cells. The resulting data consists of count matrices containing thousands of observations (cells) and tens of thousands of features (genes). This approach has already revealed molecular and cellular heterogeneity of tissues. Recent developments have also shown the heterogeneity in gene expression patterns among neighbouring cells, highlighting the importance of the spatial organization of this variability~\citep{Yue_2023}. Spatial transcriptomics now measures gene expression in distinct locations over an original tissue. Fully exploiting these technologies requires computational methods capable of handling high-dimensional, heterogeneous gene expression data while explicitly incorporating spatial information. In particular, identifying spatially variable genes (SVGs), whose expression distribution depends on their spatial location, has become a fundamental statistical challenge in the analysis of spatial transcriptomics data.

\subsection{Benchmarking normHSIC against SVG selection methods}\label{subsec: SVG benchmark}
Many methods have already been proposed to identify spatially variable genes (SVGs), and recent benchmarks have highlighted the consistently strong performance of SPARK-X across different platforms and tissue types~\citep{li_systematic_2025, charitakis_disparities_2023, chen_benchmarking_2025}. Interestingly, SPARK-X is a HSIC-based statistical approach, that tests whether individual gene expression is independent from cell location. For each gene, SPARK-X tests independence between its expression level $Y \in \R$ and the spatial coordinates $X \in \R^2$. The resulting $p$-values are typically used to rank genes according to the significance of their spatial variation. These benchmarks provide a rich framework for investigating whether the proposed normHSIC can improve the detection of SVGs compared with existing approaches.

For biological spatial transcriptomics data, the absence of ground truth makes it difficult to establish which genes are truly spatially variable. Consequently, benchmarks have proposed complementary criteria to assess the performance of SVG detection methods. To ensure reproducibility we used a benchmark involving 14 methods and 96 spatial transcriptomics datasets.

We apply normHSIC to this benchmark choosing both kernels functions $\kerX, \kerY$ to be gaussian and aggregating over 9 combinations of bandwidths using the Bonferroni-based aggregation method. For bandwidths of $\kerX$ we take the $0.01, 0.1$ and $0.5$ quantiles of the strictly positive values of the distance matrix for $X$ and similarly for $\kerY$ the $0.25, 0.5$ and $0.75$ quantiles of the strictly positive values of the distance matrix for $Y$. We take $\dimsubspHiX = 2$ and $\dimsubspHiY = 4$ noting that these choice of hyperparameters have a minimal impact on the performance of normHSIC (Figures~\ref{fig: accuracy_truncation_comparision} and~\ref{fig: accuracy_quantile_comparision}). Note that SPARK-X is an application of an aggregated HSIC statistic taking gaussian and cosine kernels for $\kerX$ and linear kernels for $\kerY$. The aggregation is performed over 11 values of bandwidths taking quantiles of the absolute values of the original dataset $X$.

\begin{figure}[ht]
    \centering
    \includegraphics[width=\linewidth]{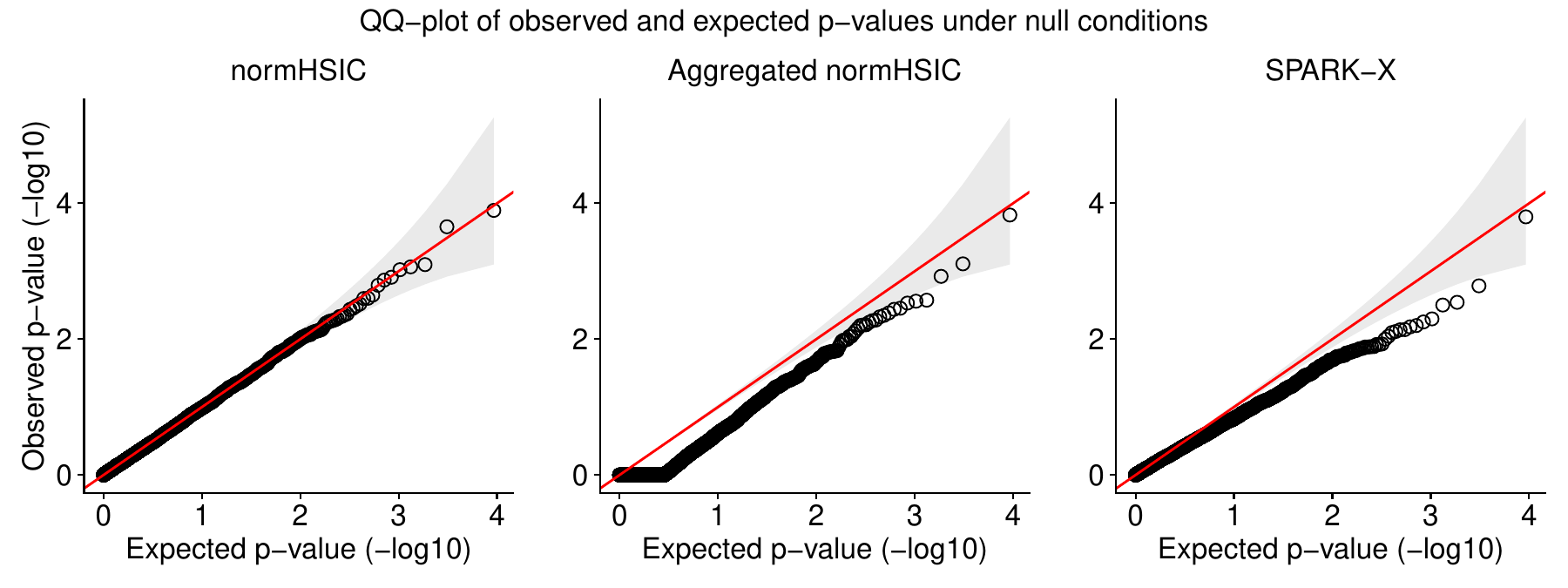}
    \caption{Quantile-quantile plot of observed vs expected $p$-values for normHSIC, aggregated normHSIC and SPARK-X on Visium dataset with randomly permuted locations Non-aggregated normHSIC computed using the medians of respective distance matrices as bandwidths for $\kerX$ and $\kerY$.}\label{fig: calibration knit}
\end{figure}

To evaluate calibration on biological data, the benchmark used datasets in which cell locations are randomly permuted so that the data are generated under the null hypothesis of spatial independence. Each method reports some control on False Discovery Rate, the proportion of genes that are incorrectly identified as spatially variable. For methods based on statistical hypothesis testing, FDR control relies on the calibration of individual $p$-values, further adjusted with a multiple-testing correction. The quality of this calibration can be assessed using quantile-quantile plots comparing the observed distribution of $p$-values with the uniform distribution expected under the null hypothesis. Consistent with the asymptotic $\chi^2$ distribution established in Theorem~\ref{theorem: chi2 of null dist}, normHSIC exhibits good empirical calibration, as illustrated in Figure~\ref{fig: calibration knit}. Interestingly, the original benchmark identified SPARK-X as one of the few methods among the 14 evaluated to exhibit satisfactory empirical calibration, with most competing methods producing either overly conservative or poorly calibrated $p$-values. We observe that aggregation leads to a slightly over conservative procedure for normHSIC\@.

\begin{figure}[ht]
    \centering
    \includegraphics[width=\linewidth]{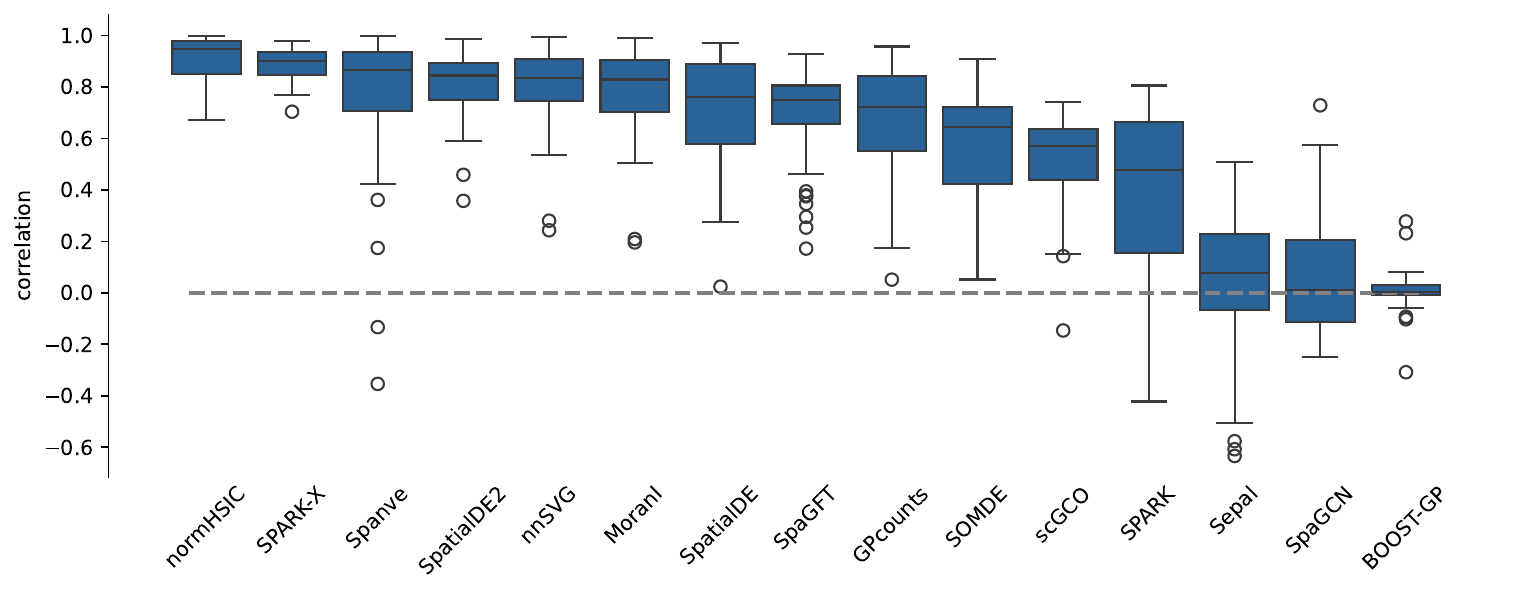}
    \caption{Accuracy of spatially variable gene (SVG) detection methods measured by the correlation between the simulated strength of spatial variation and the spatial variability scores reported by each method, across 50 simulated datasets.}\label{fig: correlation_all}
\end{figure}

To evaluate accuracy the benchmark proposes a simulation which uses biological datasets to generate synthetic data with controlled dependency between gene expression and spatial location. Simulations are performed using scDesign3, a generative framework based on Gaussian processes~\citep{song_scdesign3_2024}. Since the strength of spatial variation is known by construction, accuracy is assessed by measuring the correlation between the simulated strength of spatial dependence and the statistical evidence of spatial variability reported by each SVG detection method, such as $p$-values.~normHSIC achieves the highest overall accuracy across methods and datasets (Figure~\ref{fig: correlation_all}). 

As for computation time normHSIC is a relatively slower method for SVG selection, ranking thirteen out of fifteen for computation time over the 50 simulated datasets (Figure~\ref{fig: svg benchmark computation time}). We note that SPARK-X ranks first, with the linear kernel $\kerY$ and repeated use of the gram matrix for $\kerX$ for each gene greatly reducing computation. Whilst reducing computation time for SVG selection was not  directly addressed in this work it is a very important factor in spatial transcriptomics analysis where the size of datasets are continually increasing. Improving the computation time for normHSIC using typical strategies seen kernel methods, such Nystrom approximations~\citep{zhang2018large}, could be a future direction of this work.

\subsection{Identifying Spatially Variable Genes in Pituitary Gland Tumour}\label{subsec: phillipes data}

We illustrate the application of normHSIC as a tool for spatially variable gene detection on spatial transcriptomics data from pituitary tumours (PiTs), intracranial tumours
for which therapeutic options and predictive tools remain limited~\citep{pmid31883967}. Although predominantly benign, these tumours can exhibit invasive growth, leading to substantial morbidity and an increased risk of recurrence. Recent evidence suggests that components of the tumour microenvironment (TME) contribute to the invasive behaviour of PiTs. However, the cellular and molecular interactions linking the TME to tumour invasiveness remain poorly understood~\citep{Sato2019-zt}.

To characterise the molecular architecture of PiTs, we analysed 12 spatial transcriptomics samples, each comprising approximately 12,500 genes measured across 2,800 spatial locations (spots) using Visium technology. We applied normHSIC and SPARK-X to identify spatially variable genes, focusing on genes consistently detected as significant across the 12 samples. Considering the 8,000 genes expressed in all 12 samples, we focused on the top 500 SVGs identified by each method in each sample. Remarkably, normHSIC consistently ranked 91 genes among the top 500 across all 12 samples, compared with only one gene for SPARK-X, suggesting substantially greater reproducibility in the identification of spatially variable genes across samples. The greater consistency of gene rankings obtained with normHSIC suggests that normalisation by residual covariance effectively reduces the influence of unexplained variability, leading to more robust identification of spatially variable genes across samples.

To further characterise the biological relevance of the detected SVGs, we examined their functional annotations. Interestingly, normHSIC consistently ranked pituitary hormone-encoding genes, including \textit{PRL}, \textit{GH1}, \textit{LHB}, \textit{FSHB}, \textit{POMC}, and \textit{CGA}, among the most spatially variable genes, whereas these genes frequently fell outside the top 2,000 identified by SPARK-X. This finding is consistent with the presence of differentiated hormone-producing pituitary cells and suggests that normHSIC may facilitate the identification of regions of preserved pituitary tissue within tumour samples, including small regions that might otherwise be overlooked.

Their spatial expression patterns illustrates this distinction in a representative tissue section (Figure~\ref{fig: pituitary figures}), showing the spatial distribution of transcript counts for two genes: \textit{LHB}, associated with hormone-producing pituitary cells, and \textit{CLU}, associated with tumour regions in this dataset. Both normHSIC and SPARK-X identify \textit{CLU} as spatially variable, ranking it 23rd and 282nd, respectively. In contrast, SPARK-X fails to identify \textit{LHB} among its top-ranked spatially variable genes, whereas normHSIC detects its spatial variation. This example illustrates the ability of normHSIC to identify spatially restricted expression patterns that may be missed by existing approaches, potentially facilitating the characterisation of heterogeneous tissue compartments.

\subsection{Visualising Nonlinear Dependence through RKHS Projections}\label{sec: projections interpreation on svg application}
Finally, we illustrate the connection between normHSIC and Kernel Partial Least Squares (KPLS), showing how our projection framework can also be used to construct low-dimensional representations of nonlinear dependencies between $Y$ and $X$. By selecting directions that maximize the cross-covariance between the embeddings, our framework identifies components that capture the strongest dependencies between $Y$ and $X$. This provides an additional exploratory interpretation of the test, beyond the global measure of dependence provided by HSIC\@.

To this end, we consider the matrices $\projembY{} \in \mathcal{M}_{n \times \dimsubspHiY}(\R)$ and $\projembX{} \in \mathcal{M}_{n \times \dimsubspHiX}(\R)$, whose entries are defined, for $i \in \{1, \dots, n\}$, $\indexsubspHiY \in \{1, \dots, \dimsubspHiY\}$ and $\indexsubspHiX \in \{1, \dots, \dimsubspHiX\}$, by $\projembY{i \indexsubspHiY} = \Bigl \langle {\big( \centmat{n} \embY (\Ybf) \big)}_i, \efunCovEemp_{\indexsubspHiY} \Bigr \rangle_{\HiY}$ and $\projembX{i \indexsubspHiX} = \Bigl \langle {\big( \centmat{n} \embX (\Xbf) \big)}_i, \efunCovXYempTrain_{\indexsubspHiX} \Bigr \rangle_{\HiX}$. Each column of $\projembY{}$ and $\projembX{}$ gives a one dimensional representation of $\embY(\Ybf) \in \HiY^n$ and $\embY(\Xbf) \in \HiX^n$. Using the formulation of the test statistic in Proposition~\ref{prop: kernel trick on test stat}, the statistic can equivalently be interpreted as a measure of linear dependence between the columns of $\projembY{}$ and the columns of $\projembX{}$ capturing the dependence between $\embY(\Ybf)$ and $\embX(\Xbf)$ on a finite number of directions of the two functional spaces. 

\begin{figure}
    \centering
    \includegraphics[width = .75\linewidth]{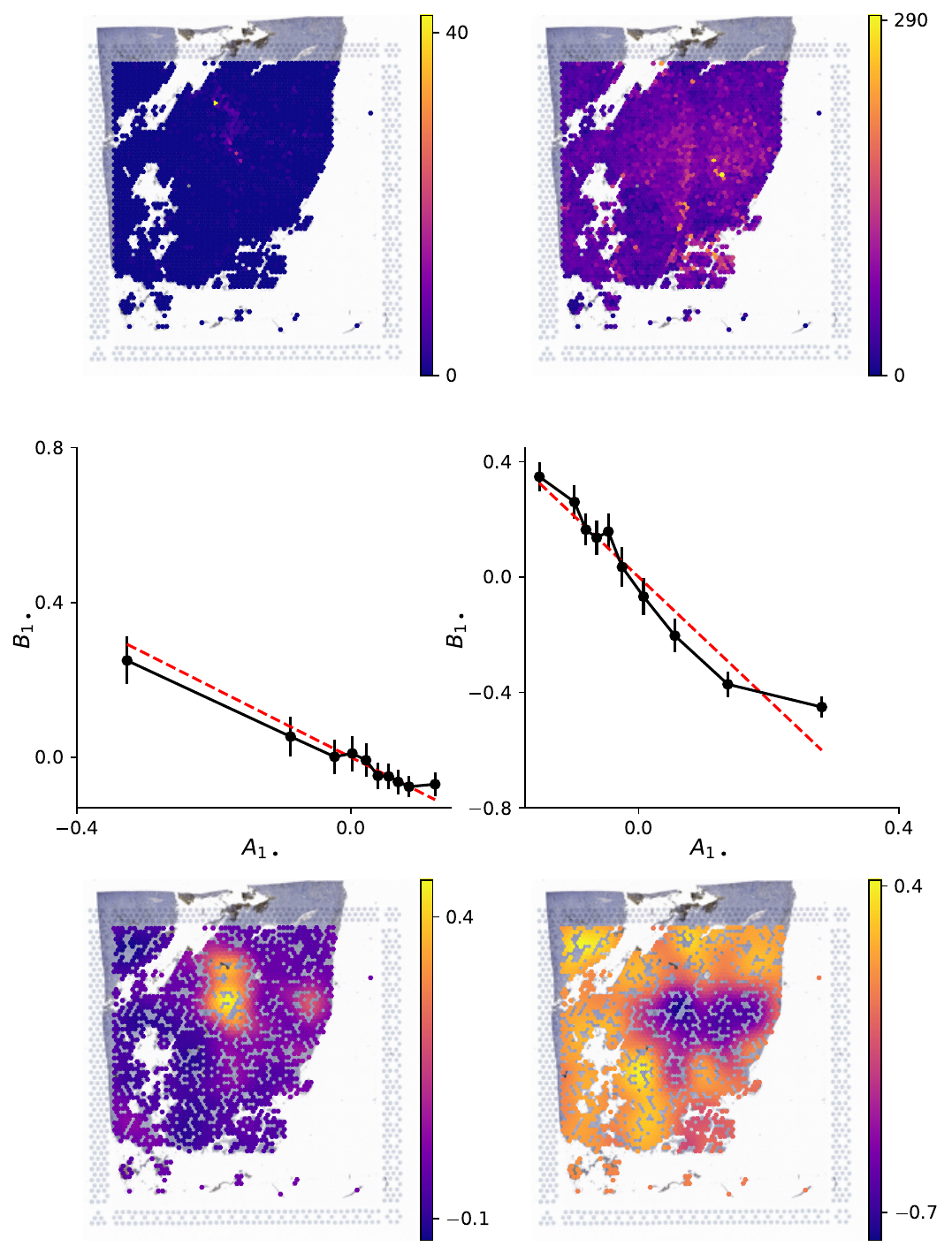}
    \caption{\textit{Top Row:} Pituitary gland tumour slice. Transcript Counts of gene \textit{LHB} (left) associated with healthy tissue and gene \textit{CLU} (right) associated with tumour cells. \textit{LHB} ranked 192 highest spatial variation by normHSIC and 1866 by SPARK-X, \textit{CLU} ranked 23 by normHSIC and 282 by SPARK-X. \textit{Middle Row:} Empirical mean with 95$\%$ confidence interval of $\projembY{\bullet 1}$ conditional to $\projembX{\bullet 1}$ (solid line), estimated by grouping $\projembX{\bullet 1}$ into 10 quantiles. Linear regression line of $\projembY{\bullet 1}$ against $\projembX{\bullet 1}$ (dashed line). \textit{Bottom row:} $\predprojembY{}$ against $X$. $\projembY{\bullet 1}$ and $\projembX{\bullet 1}$ computed for genes \textit{LHB} (left) and \textit{CLU} (right) using normHSIC with $\dimsubspHiX = \dimsubspHiY = 1$ and Gaussian kernels for $\kerX$ and $\kerY$ with bandwidths as $q_X = 2^{-7}$ and $q_Y = 2^{-1}$ quantiles of respective strictly positive distance matrices. $\projembX{}, \projembY{}, \predprojembY{}$ computed on test set of approximately 70\% of sample.
    }\label{fig: pituitary figures}
\end{figure}

The dependence between the projected embeddings can be visualised along each retained direction. We illustrate this using the spatial transcriptomics analysis of the genes \textit{LHB} and \textit{CLU} introduced in Section~\ref{subsec: phillipes data} (Figure~\ref{fig: pituitary figures}). For each gene, we compute $\projembY{}$, $\projembX{}$, $\TstatnormHSIC$, and its corresponding $p$-value with $\dimsubspHiY = \dimsubspHiX = 1$, using Gaussian kernels for $\kerY$ and $\kerX$ with the bandwidth parameters $\bandwidthY$ selected using the median heuristic. The bandwidth $\bandwidthY$ is selected using the median heuristic, while $\bandwidthX$ is selected from a grid of quantiles of the positive pairwise spatial distances. For both genes, the smallest $p$-values are obtained at the $2^{-7}$ quantile.

For both genes, we observe a clear association between the projected coordinates $\projembY{\bullet 1}$ and $\projembX{\bullet 1}$ (Figure~\ref{fig: pituitary figures}), consistent with the strong rejection of the null hypothesis of independence between gene expression and spatial location. For \textit{CLU}, the conditional expectation of $\projembY{\bullet 1}$ given $\projembX{\bullet 1}$ exhibits a more pronounced linear relationship with $\projembX{\bullet 1}$ than for \textit{LHB}. This stronger association in the projected space is consistent with the substantially smaller $p$-value obtained for \textit{CLU} ($2.5 \times 10^{-157}$) compared with \textit{LHB} ($1.7 \times 10^{-51}$). 

To further interpret these representations, we consider the linear prediction of $\projembY{}$ from $\projembX{}$, given by
$\predprojembY{} =\projembX{} {(\projembX{}^\top\projembX{})}^{-1}\projembX{}^\top\projembY{}.
$
This prediction provides a finite-dimensional representation of the fitted relationship between $\embY(\Ybf)$ and $\embX(\Xbf)$. We visualise $\predprojembY{}$ over the spatial coordinates $\Xbf$ and compare the resulting patterns with the original signal $\Ybf$. In this application, $Y\in\R$ and the projected expression coordinates are obtained through a continuous transformation of $Y$. Hence this comparison provides insight into how the spatial organisation of gene expression is captured by the projected regression. For \textit{CLU}, the smaller $p$-value is accompanied by a closer agreement between the spatial patterns of $\predprojembY{}$ and those of $\Ybf$ (Figure~\ref{fig: pituitary figures}).

Furthermore, these representations illustrate the influence of the spatial kernel bandwidth on the dependence captured by the test (Figure~\ref{fig: predB vs X for LHB CLU quantiles X}). For bandwidths corresponding to smaller quantiles of the pairwise spatial distances, $\predprojembY{}$ captures spatially smoothed representations of gene expression, with smaller quantiles providing finer spatial resolution. However, the irregular spatial patterns obtained for the smallest quantile ($2^{-9}$) suggest that, at this resolution, the predictor may capture local noise rather than biologically relevant spatial structures. Conversely, for bandwidths corresponding to the median and larger quantiles, the Gaussian kernel assigns substantial weights to increasingly distant locations, limiting the ability of the predictor to capture local spatial variations. This results in smoother and geometrically simpler predictions, consistent with the limited sensitivity of the $p$-value of normHSIC to bandwidth selection in this range.

A similar analysis could be made for other hyperparameters of $\TstatnormHSIC$ ($\dimsubspHiX$, $\dimsubspHiY$, $\kerX$, $\kerY$, $\bandwidthY$). These visualisations are a useful tool for understanding and justifying a choice of hyperparameters. In particular for SVG selection, studying the impact of a bandwidth parameter in this way could be used to calibrate the bandwidth of a kernel function to detect patterns at a certain resolution of interest. We note that the matrices $\projembY{}$ and $\projembX{}$ are by-products of calculating the test statistic and hence this analysis requires no extra computation time.

\section{Conclusion}
In this work, we revisit kernel independence testing by formulating the independence hypothesis in terms of a regression model between functional embeddings. In the spirit of the multivariate Hotelling-Lawley test, this strategy naturally leads to a covariance-normalised version of HSIC that accounts for both the variability associated with the estimation of the dependence operator and the residual variability of the response embeddings. The resulting statistic requires regularisation, which we achieve through spectral truncation. Spectral regularisation can also be interpreted as a dimension reduction procedure in RKHSs. In particular, we propose to exploit the dependence structure between the embedded variables to construct informative subspaces, thereby providing a framework for visualising and interpreting the nonlinear dependence captured by the test.

We establish that the regularised test statistic has an asymptotic chi-squared distribution under the null hypothesis of independence.  We demonstrate the competitiveness of our approach relative to HSIC on both simulated and biological data. In the context of spatial transcriptomics, we benchmark our test against a wide range of methods for identifying spatially variable genes. 

The question of kernel bandwidth selection remains a central issue in kernel hypothesis testing. As with HSIC, our test involves two kernels whose bandwidths must be calibrated, making this question particularly important in practice. Recent theoretical developments have provided new insights into this problem~\citep{li_yuan_2024, hagrass2026}. Here, we adopt a test aggregation strategy, which has gained increasing attention in recent years and avoids having to select a single bandwidth configuration. The finite dimensional representations of embeddings our method provides thanks to use of spectral regularisation gives a tangible interpretation to the spatial scales at which dependence is captured for each bandwidth. Although aggregation requires additional computational resources, our results demonstrate substantial gains in statistical power on both simulated and experimental data.

\section*{Funding}
This work was funded by Agence Nationale de la Recherche (SpaceTranscriptomiX ANR-23-CE45-0017, AI4scMed ANR-22-PESN-0002).

\section*{Data and code availability}
Biological data are publicly available on the Array Express website (E-MTAB-18039). Independence testing with normHSIC can be implemented using the \textit{knit} package. This package and all code for reproducing experimental  results can be found at \url{https://github.com/latt123}.

\bibliographystyle{plain}
\bibliography{reference.bib}

\begin{appendix}

\renewcommand{\thelemma}{S\arabic{lemma}}
\renewcommand{\thecorollary}{S\arabic{corollary}}
\renewcommand{\theproposition}{S\arabic{proposition}}
\renewcommand{\theassumption}{S\arabic{assumption}}
\renewcommand{\theremark}{S\arabic{remark}}
\renewcommand{\thesection}{S\arabic{section}}
\renewcommand{\thesubsection}{S\arabic{section}.\arabic{subsection}}
\renewcommand{\thesubsubsection}{S\arabic{section}.\arabic{subsection}.\arabic{subsubsection}}

\setcounter{figure}{0}
\renewcommand{\thefigure}{S\arabic{figure}}

\newpage

\section{Rank of Regularised Operators}

Assumption~\ref{assump: rank of CovXtheo} and Assumption~\ref{assump: rank of CovEtheo} are made on the rank of the theoretical covariance operators. For $\TstatnormHSIC$ defined in Section~\ref{sec: normHSIC measure} to be well defined guarantees on the rank of the empirical estimators of these operators are necessary. Here we show such guarantees hold almost surely. 

As introduced in Section~\ref{sec: independence testing}, to ensure a well calibrated test we estimate $\empsubspHiX$ using  ${(\widetilde{Y}_i,\widetilde{X}_i)}_{i \in \{1, \dots, \ntrain\}}$ be $\ntrain$ paired i.i.d observations of the same variables $Y$ and $X$. Let
\[ 
    \CovYXempTrain := \ntrain^{-1} \sum_{i=1}^n {\big( \centmat{n}\embY(\YbfTrain) \big)}_i \otimes {\big( \centmat{n}\embX(\XbfTrain) \big)}_i \in \HSHiXHiY.
\]
an estimator of $\CovYXtheo$ where $\embX(\XbfTrain) = {\big( \embX(\widetilde{X}_1), \dots \embX(\widetilde{X}_{\ntrain}) \big)}' \in \HiX^{\ntrain}$ and $\embY(\YbfTrain) = {\big( \embY(\widetilde{Y}_1) , \dots, \embY(\widetilde{Y}_{\ntrain}) \big)}' \in \HiY^{\ntrain}$. We define $\empsubspHiX := \spans{\efunCovXYempTrain_1 \dots \efunCovXYempTrain_{\dimsubspHiX}}$ for $\efunCovXYempTrain_1 \dots \efunCovXYempTrain_{\dimsubspHiX}$ the $\dimsubspHiX$ principal eigenfunctions of ${\big( \CovYXempTrain \big)}^* \CovYXempTrain$. We suppose without loss of generality that $n > \ntrain$ and introduce the matrix  $\projembX{} \in \mathcal{M}_{n \times \dimsubspHiX}(\R)$ defined by
\begin{equation}
   \label{eq:MatrixA}
    \projembX{is} = \bigl \langle \efunCovXYempTrain_s, {\big( \centmat{n} \embX(\Xbf) \big)}_i \bigr \rangle_{\HiX}
\end{equation}
and the matrix  $C^{\epsilon} \in \matnR$ defined by
\begin{equation}\label{eq: MatrixC^epsilon}
    C^{\epsilon}_{ij} = (\mathcal{I}_n - \Pproj) \centmat{n} \gramYtesttest \centmat{n} (\mathcal{I}_n - \Pproj)
\end{equation}
for $\Pproj \in \matnR$ as such that
\begin{equation}\label{eq: MatrixP}
    \Pproj_{ij} = n^{-1} \Bigl \langle {\big( \centmat{n}\embX(\Xbf) \big)}_i,\CovXempreg {\big( \centmat{n}\embX(\Xbf) \big)}_j.
\end{equation}

\begin{lemma}\label{lem: rank of CovXreg} 
Under Assumption~\ref{assump: embX isnt in sev strict of HiX} the operator $\CovXempreg$ has rank $S$ almost surely. 
\end{lemma}
\begin{proof}
Following Lemma~\ref{lem: spec decomp of Pi_U L Pi_U}, $\CovXempreg = \proj{\empsubspHiX} \CovXemp \proj{\empsubspHiX} $   has rank equal to that of the matrix $\widehat{C}^{\empsubspHiX} \in \mathcal{M}_{\dimsubspHiX}(\R)$ such that $ {\big(\widehat{C}^{\empsubspHiX} \big)}_{rs} = \langle \CovXemp \efunCovXYempTrain_r, \efunCovXYempTrain_s \rangle_{\HiX}$. Moreover,
\begin{align*}
     {\big(\widehat{C}^{\empsubspHiX} \big)}_{rs} &= \langle \CovXemp \efunCovXYempTrain_r, \efunCovXYempTrain_s \rangle_{\HiX} \\
    &= n^{-1} \sum_{i=1}^n \Bigl \langle  {\big( \centmat{n} \embX(\Xbf) \big)}_i \otimes {\big( \centmat{n} \embX(\Xbf) \big)}_i \efunCovXYempTrain_r , \efunCovXYempTrain_s \Bigr \rangle_{\HiX} \\
    &= n^{-1}  \sum_{i=1}^n \bigl \langle \efunCovXYempTrain_r, {\big( \centmat{n} \embX(\Xbf) \big)}_i \bigr \rangle_{\HiX} \bigl \langle \efunCovXYempTrain_s, {\big( \centmat{n} \embX(\Xbf) \big)}_i \bigr \rangle_{\HiX} \\
    &= {\big( n^{-1} \projembX{}^{\top{}} \projembX{}\big)}_{rs}
\end{align*}
Under Assumption~\ref{assump: embX isnt in sev strict of HiX}, Lemma~\ref{lem: rank of projembX} shows that $\projembX{}$ is of rank $\dimsubspHiX$ almost surely, and so it holds that
\[
\text{rank} \big( \CovXempreg \big) = \text{rank} \big( \widehat{C}^{\empsubspHiX} \big) = \text{rank} \big( n^{-1} \projembX{}^{\top{}} \projembX{} \big)  = \text{rank} \big( \projembX{} \big) = \dimsubspHiX \hskip 0.5cm a.s.
\]
\end{proof}
        
\begin{lemma}\label{lem: rank of projembX}
    Under Assumption~\ref{assump: embX isnt in sev strict of HiX} the matrix $\projembX{}$ defined in Equation~\eqref{eq:MatrixA} is almost surely of rank $\dimsubspHiX$.
\end{lemma}
\begin{proof}    
Lemma~\ref{lem: kernel trick for projembX} shows that $\projembX{} = \centmat{n} \gramXtesttrain \centmat{\ntrain} \coeffbasisempsubspHiX{}$ where the columns of the matrices $\coeffbasisempsubspHiX{} \in \mathcal{M}_{\ntrain \times \dimsubspHiX}(\R)$ are the $\dimsubspHiX$ principal eigenvectors of the matrix $\CovMatXYempTrain := \ntrain^{-2} \centmat{\ntrain} \gramXtraintrain \centmat{\ntrain} \gramYtraintrain \centmat{\ntrain} \in \mathcal{M}_{\ntrain}(\R)$ and $\gramXtraintrain, \gramYtraintrain \in \mathcal{M}_{\ntrain}(\R)$ and $\gramXtesttrain \in \mathcal{M}_{n \times \ntrain}(\R)$ are the Gram matrices such that $\gramXtraintrain_{ij} = \kerX ( \widetilde{X}_i, \widetilde{X}_j)$, $\gramYtraintrain_{ij} = \kerY ( \widetilde{Y}_i, \widetilde{Y}_j)$ and $\gramXtesttrain_{ij} = \kerX(X_i, \widetilde{X}_j)$. It is shown in the proof of Lemma~\ref{lem: kernel trick for projembX} that $\coeffbasisempsubspHiX{}$ is such that for all $s \in \{1, \dots, \dimsubspHiX\}$ 
\[
\efunCovXYempTrain_s = \sum_{j=1}^{\ntrain} \coeffbasisempsubspHiX{js} {\big( \centmat{\ntrain} \embX(\XbfTrain) \big)}_j
\]
where $\efunCovXYempTrain_1, \dots \efunCovXYempTrain_{\dimsubspHiX}$ are the $\dimsubspHiX$ principal eigenfunctions of the operator $\CovXYempTrain \CovYXempTrain$. We note that for all $i \in \{1, \dots, n\}$ and $s \in \{1, \dots, \dimsubspHiX\}$, 
${\big( \gramXtesttrain \centmat{\ntrain} \coeffbasisempsubspHiX{} \big)}_{is} = \langle \embX(X_i), \efunCovXYempTrain_s \rangle_{\HiX}$. Suppose $v \in \text{ker} (\gramXtesttrain \centmat{\ntrain} \coeffbasisempsubspHiX{}  )$. Then 
\begin{align*} 
    \gramXtesttrain \centmat{\ntrain} \coeffbasisempsubspHiX{} v &= \textbf{0} \in \R^n \\
    \implies \bigl \langle \embX(X_i), \underbrace{ \sum_{s=1}^{\dimsubspHiX} v_s \efunCovXYempTrain_s}_{:= h \in \HiX} \bigr \rangle &= 0 \quad \text{for all} \quad i \in \{1, \dots, n\} \\
    \implies \embX(X_i) \in {\Big( \spans{h}   \Big)}^{\perp}& \quad \text{for all} \quad i \in \{1, \dots, n\}.
\end{align*}
Conditionally to $(\XbfTrain, \YbfTrain)$, $h$ is a fixed element of $\HiX$ and so under Assumption\ref{assump: embX isnt in sev strict of HiX}, ${\Big( \spans{h}   \Big)}^{\perp}$ cannot be a strict subspace of $\HiX$ which implies $\text{dim}(\spans{h}) = 0$ and hence $h = 0$. As $\efunCovXYempTrain_1, \dots \efunCovXYempTrain_{\dimsubspHiX}$ are orthogonal it follows that $v = 0$. Therefore $\text{dim}\big(\text{ker} (\gramXtesttrain \centmat{\ntrain} \coeffbasisempsubspHiX{})\big) = 0 $ and the rank-nullity theorem gives that $\text{rank}(\gramXtesttrain \centmat{\ntrain} \coeffbasisempsubspHiX{}) = \dimsubspHiX$. Using Sylvester’s rank inequality
\begin{align*}
    \text{rank} \big( \projembX{}  \big)     &= \text{rank} \big(  \centmat{n} \gramXtesttrain \centmat{\ntrain} \coeffbasisempsubspHiX{} \big) \\
    &= \text{rank} \big(  \gramXtesttrain \centmat{\ntrain} \coeffbasisempsubspHiX{}   \big) - \text{dim} \big( \text{Im}(\gramXtesttrain \centmat{\ntrain} \coeffbasisempsubspHiX{}) \cap \text{ker}(\centmat{n} ) \big).
\end{align*}
It holds that $\text{ker}(\centmat{n} )  = \{ x \in \R^n : x^{\top} \mathbf{1}_{n} = 0 \}$ and therefore 
\[
    \text{rank} \big( \projembX{}\big) =
\begin{cases}
    \dimsubspHiX   - 1& \text{if } \mathbf{1}_{n} \in \text{Im}(\gramXtesttrain \centmat{\ntrain} \coeffbasisempsubspHiX{})\\
    \dimsubspHiX   & \text{otherwise}
\end{cases}.
\]
By definition
\begin{align*}
    \text{Im}(\gramXtesttrain \centmat{\ntrain} \coeffbasisempsubspHiX{}) &= \Bigl\{ \gramXtesttrain \centmat{\ntrain} \coeffbasisempsubspHiX{} v : v \in \R^{\dimsubspHiX} \Bigr\} \\
    &= \Bigl\{ {\Big( \langle \embX(X_1), \sum_{s=1}^S v_s \efunCovXYempTrain_s \rangle_{\HiX}, \dots, \langle \embX(X_n), \sum_{s=1}^S v_s \efunCovXYempTrain_s \rangle_{\HiX} \Big)}^{\top}  : v \in \R^{\dimsubspHiX} \Bigr\} \\
    &= \Bigl\{ {\Big( \langle \embX(X_1), h \rangle_{\HiX}, \dots, \langle \embX(X_n), h \rangle_{\HiX} \Big)}^{\top}  : h \in \spans{\efunCovXYempTrain_1, \dots, \efunCovXYempTrain_{\dimsubspHiX}} \Bigr\},
\end{align*}
therefore $\mathbf{1}_{n} \in \text{Im}(\gramXtesttrain \centmat{\ntrain} \coeffbasisempsubspHiX{})$ implies there exists a $h \in \spans{\efunCovXYempTrain_1, \dots, \efunCovXYempTrain_{\dimsubspHiX}}$ such that
\begin{align*}
    \langle \embX(X_i), h \rangle_{\HiX} &= 1 \quad \forall i \in \{1,\dots,n\} \\
    \implies \langle \embX(x), h \rangle_{\HiX} &= 1 \quad \forall x \in \suppX.
\end{align*}
However for all $s \in \{1, \dots, \dimsubspHiX \}$ 
\begin{align*}
    \langle \efunCovXYempTrain_s, h \rangle_{\HiX} &= \sum_{j=1}^{\ntrain} {\big( \centmat{\ntrain}\coeffbasisempsubspHiX{}\big)}_{js} \langle \embX(X_j), h \rangle_{\HiX} \\ 
    &= \sum_{j=1}^{\ntrain} {\big( \centmat{\ntrain}\coeffbasisempsubspHiX{}\big)}_{js} 1 \\
    &= 0
\end{align*}
following Lemma~\ref{lem: sum over Hh = 0}. But this implies $h \in {\Big( \spans{\efunCovXYempTrain_1, \dots, \efunCovXYempTrain_{\dimsubspHiX}} \Big)}^{\perp}$ contradicting that \\
$h \in \spans{\efunCovXYempTrain_1, \dots, \efunCovXYempTrain_{\dimsubspHiX}}$. Therefore $\mathbf{1}_{n} \notin \text{Im}(\gramXtesttrain \centmat{\ntrain} \coeffbasisempsubspHiX{})$ and the rank of $\projembX{}$ is $\dimsubspHiX$.

\end{proof}

\begin{lemma}\label{lem: rank of CovEreg}
    Under Assumptions~\ref{assump: embX isnt in sev strict of HiX} and~\ref{assump: embY isnt in sev strict of HiY} the rank of $\CovEempreg$ is almost surely $\dimsubspHiY$ if \\
     $\dimsubspHiY + 2\dimsubspHiX + 1 \leq \text{min} \big( n, \text{dim}(\HiY) \big)$.
\end{lemma}
\begin{proof}
    By definition $\CovEempreg$ has rank $\dimsubspHiY$ if the rank of $\CovEemp$ is at least $\dimsubspHiY$. Following Lemma~\ref{lem: operator and matrix share spectrum} as $\CovEemp = n{-1} \sum_{i=1}^{n} \eemp_i \otimes \eemp_i$ for $\eemp_i = {\big( \centmat{n}\embY(\Ybf) \big)}_i  -  \CovYXemp \CovXempreginv {\big( \centmat{n}\embX(\Xbf) \big)}_i$ then $\CovEemp$ shares a spectrum with the matrix $C^{\eemp} \in \matnR$ such that
    \[
        {\big( C^{\eemp}\big)}_{ij} = \langle \eemp_i, \eemp_j \rangle_{\HiX}.
    \]
    It holds that
    \begin{align*}
        \eemp_i &= {\big( \centmat{n}\embY(\Ybf) \big)}_i  -  \CovYXemp \CovXempreginv {\big( \centmat{n}\embX(\Xbf) \big)}_i \\
        &= {\big( \centmat{n}\embY(\Ybf) \big)}_i  -  n^{-1} \sum_{j=1}^n {\big( \centmat{n}\embY(\Ybf) \big)}_j \otimes {\big( \centmat{n}\embX(\Xbf) \big)}_j \CovXempreg {\big( \centmat{n}\embX(\Xbf) \big)}_i \\
        &= {\big( \centmat{n}\embY(\Ybf) \big)}_i  -  \sum_{j=1}^n \underbrace{n^{-1} \Bigl \langle {\big( \centmat{n}\embX(\Xbf) \big)}_i,\CovXempreg {\big( \centmat{n}\embX(\Xbf) \big)}_j}_{P_{ij}} \Bigr \rangle_{\HiX} {\big( \centmat{n}\embY(\Ybf) \big)}_j \\
        &=  {\big( (\mathcal{I}_n - P) \centmat{n}\embY(\Ybf) \big)}_i
    \end{align*}
    for $P \in \matnR$ as defined above. Lemma\ref{lem: P orthogonal projection matrix} shows that $P = P^T$. Therefore
    \begin{align*}
         {\big( C^{\eemp}\big)}_{ij} = \Bigl \langle  {\big( (\mathcal{I}_n - P) \centmat{n}\embY(\Ybf) \big)}_i,  {\big( (\mathcal{I}_n - P) \centmat{n}\embY(\Ybf) \big)}_j \Bigr \rangle_{\HiY} =  (\mathcal{I}_n - P) \centmat{n} \gramYtesttest \centmat{n} (\mathcal{I}_n - P).
    \end{align*}    
    Lemma~\ref{lem: rank of C^epsilon} shows that almost surely under Assumptions~\ref{assump: embX isnt in sev strict of HiX} and~\ref{assump: embY isnt in sev strict of HiY}
    \[
    \text{rank}\big(C^{\eemp} \big) \geq \text{min} \big( n, \text{dim}(\HiY) \big) - 2\dimsubspHiX - 1.
    \]
    Therefore taking $\dimsubspHiY + 2\dimsubspHiX + 1 \leq \text{min} \big( n, \text{dim}(\HiY) \big)$ implies that the rank of $C^{\eemp}$ is almost surely $\dimsubspHiY$.
\end{proof}

\begin{lemma}\label{lem: rank of C^epsilon}
    Under Assumptions~\ref{assump: embX isnt in sev strict of HiX} and~\ref{assump: embY isnt in sev strict of HiY}, the matrix $C^{\eemp} \in \matnR$ defined in Equation~\eqref{eq: MatrixC^epsilon} is almost surely of rank at least $\text{min} \big( n, \text{dim}(\HiY) \big) - 2S - 1$.
\end{lemma}
\begin{proof}     
    Lemma~\ref{lem: kernel trick for P_empsubspHiX} shows that     
    \[
        \Pproj = \projembX{}{ (\projembX{}^{\top} \projembX{})}^{-1} \projembX{}^{\top}
    \]
    where the matrix $\projembX{}$ is defined in Equation~\eqref{eq:MatrixA}. Under Assumption~\ref{assump: embX isnt in sev strict of HiX} it follows from Lemma~\ref{lem: rank of projembX} that $\Pproj$ is of rank $\dimsubspHiX$. Using Sylvester’s rank inequality
        \begin{align*}
            \text{rank} \big( (\mathcal{I}_n - P)  \centmat{n} \gramYtesttest \centmat{n} (\mathcal{I}_n - P) \big) &\geq 2 \text{rank} \big( (\mathcal{I}_n - P)\big) + \text{rank} \big(\centmat{n} \gramYtesttest \centmat{n}  \big) - 2n \\
            &= 2 (n - \dimsubspHiX ) + \text{rank} \big(\centmat{n} \gramYtesttest \centmat{n}  \big) - 2n \\
            &= \text{rank} \big(\centmat{n} \gramYtesttest \centmat{n}  \big) - 2 \dimsubspHiX\\
            &= \text{rank} \big( \gramYtesttest \big) - 2 \dimsubspHiX - 1.
        \end{align*}
    It follows directly from Assumption~\ref{assump: embY isnt in sev strict of HiY} that $\gramYtesttest$ has rank almost surely $\text{min} \big( n, \text{dim}(\HiY) \big)$ and hence 
    \[
    \text{rank} \big( C^{\eemp} \big) \geq \text{min} \big( n, \text{dim}(\HiY) \big) - 2 \dimsubspHiX -  1
    \]
    almost surely.
\end{proof}

\section{Proof of Theorem~\ref{theorem: chi2 of null dist}}\label{appendix: proof of null dist}
Throughout Appendix~\ref{appendix: proof of null dist},~\ref{appendix: kernel trick} and~\ref{appendix: additional results} the inverse of the operators $\CovXempreg$ and $\CovEempreg$, as defined in Section~\ref{subsec: empricial estimators} are used without justifying their existence at each instance. As shown in Lemmas~\ref{lem: rank of CovXreg},~\ref{lem: rank of CovEreg} the inverse of these operators, $\CovXempreginv$ and $\CovEempreginv$, are almost surely well defined  under Assumptions~\ref{assump: embX isnt in sev strict of HiX} and~\ref{assump: embY isnt in sev strict of HiY}. 

The operators $\CovXtheoreg$ and $\CovEtheoreg$ are introduced in the following proof and the existence of their inverse follows directly from Assumptions~\ref{assump: rank of CovXtheo},~\ref{assump: rank of CovEtheo},~\ref{assump: embX isnt in sev strict of HiX} and~\ref{assump: embY isnt in sev strict of HiY}. Again, this existence, as with that of $\CovXempreg$ and $\CovEempreg$, is not reiterated at each mention of the operator in the following results.

\begin{proof}
    Let $\etheo_i = \embY(Y_i) - \condmeanembYXi$ for each $i = 1, \dots, n$. Under Assumption~\ref{assump: CME in HiY} $\etheo_i \in \HiY$. Then $\E_{Y \mid X} \big[ \etheo_i \mid  X_i \big] = 0$ and a covariance operator for $\etheo_i$ conditional to $X_i$ can be defined as $\CovEtheok{i} := \E_{Y \mid X}  \big[ \etheo_i \otimes \etheo_i \mid X_i \big]$.  Let $\efunCovEtheoi_1, \dots ,\efunCovEtheoi_{\dimsubspHiY}$ be the eigenfunctions of $\CovEtheok{i}$ associated to it's $\dimsubspHiY$ largest eigenvalues and let $\theosubspHiY := \spans{\efunCovEtheoi_1, \dots,\efunCovEtheoi_{\dimsubspHiY}}$.
    Under Assumption~\ref{assump: rank of CovEtheo}, $\CovEtheok{i}$ is of rank at least $\dimsubspHiY$ and furthermore under Assumption~\ref{assump: homoscedastity of CovEtheo} $\proj{\theosubspHiY} \CovEtheok{i} \proj{\theosubspHiY} = \CovEtheoreg$ for all $i \in \{1, \dots, n\}$. It follows directly from Assumption~\ref{assump: rank of CovEtheo} that the inverse of $\CovEtheoreg$ is well defined on $\theosubspHiY$. Let $\CovXtheoreg := \proj{\empsubspHiX} \CovXtheo \proj{\empsubspHiX}$
    be a regularisation of operator $\CovXtheo$. It follows directly from Assumptions~\ref{assump: rank of CovXtheo} and~\ref{assump: embX isnt in sev strict of HiX} that $\CovXtheoreg$ has a well defined inverse and therefore the test statistic
    \[
        \TstatnormHSICtheo :=  n \tr \Big( {\big( \CovEtheoreg \big)}^{-1} \CovYXemp {\big( \CovXempreg\big)}^{-1} {\big( \CovXtheoreg \big)}^{-1} {\big( \CovXempreg\big)}^{-1} \CovXYemp \Big).
        \]
    is well defined. Proposition~\ref{prop: part theoretical test stat converges to chi2} shows that under Assumptions~\ref{assump: bound kernels},~\ref{assump: rank of CovXtheo},~\ref{assump: rank of CovEtheo},~\ref{assump: homoscedastity of CovEtheo},~\ref{assump: embX isnt in sev strict of HiX} and~\ref{assump: embY isnt in sev strict of HiY} if $\hypnull: X \indep Y$ is true then
    \begin{equation}\label{equ: TstatnormHSICtheo dist}
        \TstatnormHSICtheo  \underset{n \2 \infty}{\overset{\mathcal{D}}{\longrightarrow}} \chi^2_{\dimsubspHiX \dimsubspHiY}.
    \end{equation}
    Proposition~\ref{prop: part theoretical and empirical test stats converge} shows that under Assumptions~\ref{assump: bound kernels},~\ref{assump: rank of CovXtheo},~\ref{assump: rank of CovEtheo},~\ref{assump: homoscedastity of CovEtheo},~\ref{assump: embX isnt in sev strict of HiX} and~\ref{assump: embY isnt in sev strict of HiY}, if $\hypnull: X \indep Y$ is true
    \begin{equation}\label{equ: convergence TstatnormHSIC to TstatnormHSICtheo}
        \Big(  \TstatnormHSIC -   \TstatnormHSICtheo \Big) \underset{n \2 \infty}{\overset{\mathcal{P}}{\longrightarrow}} 0.
    \end{equation}
    Therefore if $\hypnull: X \indep Y$ holds it follows from (\ref{equ: TstatnormHSICtheo dist}) and (\ref{equ: convergence TstatnormHSIC to TstatnormHSICtheo}) that
    \[
     \TstatnormHSIC  \underset{n \2 \infty}{\overset{\mathcal{D}}{\longrightarrow}} \chi^2_{\dimsubspHiX \dimsubspHiY}.
    \]
\end{proof}

As introduced in Section~\ref{sec: independence testing}, to ensure a well calibrated test we estimate $\empsubspHiX$ using  ${(\widetilde{Y}_i,\widetilde{X}_i)}_{i \in \{1, \dots, \ntrain\}}$ be $\ntrain$ paired i.i.d observations of the same variables $Y$ and $X$. Let
\[ 
    \CovYXempTrain := \ntrain^{-1} \sum_{i=1}^n {\big( \centmat{n}\embY(\YbfTrain) \big)}_i \otimes {\big( \centmat{n}\embX(\XbfTrain) \big)}_i \in \HSHiXHiY.
\]
an estimator of $\CovYXtheo$ where $\embX(\XbfTrain) = {\big( \embX(\widetilde{X}_1), \dots \embX(\widetilde{X}_{\ntrain}) \big)}' \in \HiX^{\ntrain}$ and $\embY(\YbfTrain) = {\big( \embY(\widetilde{Y}_1) , \dots, \embY(\widetilde{Y}_{\ntrain}) \big)}' \in \HiY^{\ntrain}$. We define $\empsubspHiX := \spans{\efunCovXYempTrain_1 \dots \efunCovXYempTrain_{\dimsubspHiX}}$ for $\efunCovXYempTrain_1 \dots \efunCovXYempTrain_{\dimsubspHiX}$ the $\dimsubspHiX$ principal eigenfunctions of ${\big( \CovYXempTrain \big)}^* \CovYXempTrain$.
\subsection{Propositions for Proof of Theorem~\ref{theorem: chi2 of null dist}}

\begin{proposition}\label{prop: part theoretical test stat converges to chi2}
    Under Assumptions~\ref{assump: bound kernels},~\ref{assump: rank of CovXtheo},~\ref{assump: rank of CovEtheo},~\ref{assump: homoscedastity of CovEtheo},~\ref{assump: embX isnt in sev strict of HiX} and~\ref{assump: embY isnt in sev strict of HiY}, if $\hypnull: X \indep Y$ is true then
    \[
     \TstatnormHSICtheo  \underset{n \2 \infty}{\overset{\mathcal{D}}{\longrightarrow}} \chi^2_{\dimsubspHiX \dimsubspHiY}.
    \]
\end{proposition}
\begin{proof}
For all $i \in \{1, \dots n\}$ let $\XUi \in \R^{\dimsubspHiX}$ be such that for all $\indexsubspHiX \in \{1, \dots, \dimsubspHiX\}$, ${\big( \XUi \big)}_{\indexsubspHiX} = \langle \embX(X_i), \efunCovXYempTrain_{\indexsubspHiX} \rangle_{\HiX}$ for $\efunCovXYempTrain_1, \dots \efunCovXYempTrain_{\dimsubspHiX}$ the principal eigenfunctions of $\CovXYempTrain \CovYXempTrain$ as defined in Section~\ref{sec: independence testing}. For all $i \in \{1, \dots , n \}$ under Assumption~\ref{assump: bound kernels}
\begin{align*}
\E \big[ \| \XUi \|^2   \big]  &= \E \biggl[  \sum_{s=1}^{\dimsubspHiX} \langle \embX(X_i), \efunCovXYempTrain_{\indexsubspHiX} \rangle_{\HiX}^2  \biggr] \\
&\leq \E \big[  {\| \embX(X_i) \|}_{\HiX}^2 \big] \\
&\leq \E \big[ \boundKX \big] \\
&\leq \boundKX.
\end{align*}
Furthermore, ${\big( \XUi \big) }_{i \in \{1, \dots, n\}}$ is an i.i.d sample and letting $K_X \in \mathcal{M}_{\dimsubspHiX}(\R)$ be the covariance  matrix of $\XUi$ it holds that for all $r, s \in \{1, \dots, \dimsubspHiX\}$
   \begin{align*}
        {\big( K_X \big)}_{rs} &= {\Big( \E_{X} \big[ \XUi \XUiT \big] - \E_{X} \big[ \XUi \big]\E_{X} \big[ \XUiT \big]  \Big)}_{rs} \\
        &= \E_{X} \big[  \langle \embX(X_i), \efunCovXYempTrain_{r} \rangle_{\HiX} \langle \embX(X_i), \efunCovXYempTrain_{s} \rangle_{\HiX} \big] - \E_{X} \big[  \langle \embX(X_i), \efunCovXYempTrain_{r} \rangle_{\HiX}  \big] \E_{X} \big[ \langle \embX(X_i), \efunCovXYempTrain_{s} \rangle_{\HiX} \big] \\
        &= \bigl \langle \E_X \big[ \embX(X_i) \otimes \embX(X_i) \big] \efunCovXYempTrain_{r}, \efunCovXYempTrain_{s} \bigr \rangle_{\HiX} - \bigl \langle \meanembX \otimes \meanembX \efunCovXYempTrain_{r}, \efunCovXYempTrain_{s} \bigr \rangle_{\HiX} \\
        &= \langle \CovXtheo \efunCovXYempTrain_r, \efunCovXYempTrain_\indexsubspHiX \rangle_{\HiX}.  
    \end{align*}
    The basis $\spans{\efunCovXYempTrain_1, \dots, \efunCovXYempTrain_{\dimsubspHiX}}$ is orthonormal and therefore it follows from Lemma~\ref{lem: spec decomp of Pi_U L Pi_U} that $\CovXtheoreg = \proj{\empsubspHiX} \CovXtheo \proj{\empsubspHiX}$ shares a spectrum with the matrix $K_X \in \mathcal{M}_{\dimsubspHiX}(\R)$. Under Assumptions~\ref{assump: rank of CovXtheo} and~\ref{assump: embX isnt in sev strict of HiX} $\CovXtheoreg$ has almost surely rank $\dimsubspHiX$ and so $K_X$ is almost surely positive definite. For all $i \in \{1, \dots n\}$ let $\Yei \in \R^{\dimsubspHiY}$ be such that for all $\indexsubspHiY \in \{1, \dots, \dimsubspHiY\}$
    \[
        {\big( \Yei \big)}_{\indexsubspHiY} = \langle \embY(Y_i), \efunCovEtheo_{\indexsubspHiY} \rangle_{\HiY} = \efunCovEtheo_{\indexsubspHiY}(Y_i)
    \]
    Note that ${\big( \Yei \big) }_{i \in \{1, \dots, n\}}$ is an i.i.d sample. Let $\Ybfe \in \mathcal{M}_{n \times \dimsubspHiY}$ with $\Ybfe = \big( \Ye_1, \dots, \Ye_n \big)'$. Let $\epsei \in \R^{\dimsubspHiY}$ be the random vector such that   
    \[
    {\big(\epsei\big)}_{\indexsubspHiY} ={\big( \Yei \big)}_{\indexsubspHiY} - \E_{Y \mid X} \big[ {\big( \Yei \big)}_{\indexsubspHiY} \mid \XUi \big] = \langle \etheo_i, \efunCovEtheo_{\indexsubspHiY} \rangle_{\HiY}.
    \] 
    Then for all $i \in \{1, \dots, n\}$
    \begin{align*}
        \E_{Y \mid X} \big[ \epsei \mid \XUi \big] &= \E_{Y \mid X} \big[ \Yei  \mid \XUi \big] - \E_{Y \mid X} \big[ \Yei \mid \XUi \big] \\
        &= \textbf{0} \in \R^{\dimsubspHiY}
    \end{align*}
    and furthermore letting $K_{\epsilon} \in \mathcal{M}_{\dimsubspHiY}(\R)$ be the conditional covariance matrix of $\epsei$. Under Assumption~\ref{assump: homoscedastity of CovEtheo} it holds that for all $m,t \in \{1, \dots, \dimsubspHiY\}$ and all $i \in \{1, \dots, n\}$
    \begin{align*}
        {\big( K_{\epsilon}  \big)}_{mt} &= {\Big( \E_{Y \mid X} \big[ \epsei \epseiT  \mid \XUi  \big]  \Big)}_{mt} \\
        &= \E_{Y \mid X} \Big[  {\big( \epsei \big)}_{m} {\big( \epsei \big)}_{t}  \mid \XUi \Big] \\
        &= \E_{Y \mid X} \Big[  \langle \etheo_i, \efunCovEtheo_{m} \rangle_{\HiY} \langle \etheo_i, \efunCovEtheo_{t} \rangle_{\HiY}  \mid \XUi \Big] \\
        &= \Bigl \langle \E \big[ \etheo_i \otimes \etheo_i \mid X_i \big]   \efunCovEtheo_{m}, \efunCovEtheo_{t} \Bigr \rangle_{\HiY} \\
        &= \Bigl \langle \CovEtheoreg  \efunCovEtheo_{m}, \efunCovEtheo_{t}f \Bigr \rangle_{\HiY} \\
        &= \evalCovEtheo_{m} \mathbbm{1}_{t = m}.
    \end{align*}
    Here $\evalCovEtheo_1, \dots, \evalCovEtheo_{\dimsubspHiY} $ are the eigenvalues of $\CovEtheoreg$ and $\efunCovEtheo_1, \dots, \efunCovEtheo_{\dimsubspHiY}$ are their corresponding eigenfunctions. Under Assumption~\ref{assump: rank of CovEtheo} $\evalCovEtheo_{m} > 0$ for all $m \leq \dimsubspHiY$ and hence $K_{\epsilon}$ is positive definite. 

    If $X \indep Y$ it holds that $\Yei = \E[\Yei] + \epsei $ and so letting $\widetilde{\beta} \in \mathcal{M}_{\dimsubspHiX \times \dimsubspHiY} (\R)$ such that $\widetilde{\beta} = \textbf{0}$ it holds that for all $i \in \{1, \dots ,n\}$
    \[
    \Yei = \E[\Yei] +  \widetilde{\beta}^{\top} \XUi + \epsei.
    \]    
    Therefore following Theorem~\ref{prop: convergence of HL stat for multi random LM}, 
    \begin{equation}\label{equ: asymptotic trace}
        n \trace \Big( {\big( K_{\epsilon} \big)}^{ -1} \betaHUeT  K_X \betaHUe   \Big) \underset{}{\overset{\mathcal{D}}{\longrightarrow}} \chi^2_{\dimsubspHiX \dimsubspHiY}
    \end{equation}
    for 
    \[
    \betaHUe = {\big(\XbfUT \centmat{n} \XbfU  \big)}^{-1} \XbfUT \centmat{n} \Ybfe.
    \]

    As $\efunCovXYempTrain_1, \dots, \efunCovXYempTrain_{\dimsubspHiX}$ are an orthonormal basis and
    \[
    {\big(\XbfUT \centmat{n} \XbfU  \big)}_{rs} = \langle \CovXempreg \efunCovXYempTrain_r , \efunCovXYempTrain_\indexsubspHiX \rangle_{\HiX},
    \] 
    Lemma~\ref{lem: defining inverse of operator} gives that
    \[
    {\big(\CovXempreg \big)}^{-1} = \sum_{r,s}^{\dimsubspHiX} {\Big({\big(\XbfUT \centmat{n} \XbfU  \big)}^{-1} \Big)}_{rs} \efunCovXYempTrain_r \otimes \efunCovXYempTrain_\indexsubspHiX.
    \]
    Then for all $\indexsubspHiX \in \{1, \dots, \dimsubspHiX\}$ and $\indexsubspHiY \in \{1, \dots, \dimsubspHiY\}$
    \begin{align*}
        {\big( \betaHUe \big)}_{\indexsubspHiX \indexsubspHiY} &={\Big( {\big(\XbfUT \centmat{n} \XbfU \big)}^{-1}  \XbfUT \centmat{n} \Ybfe \Big)}_{st}\\
         &= \sum_{r = 1}^{\dimsubspHiX} \sum_{j=1}^n {\Big({\big(\XbfUT \centmat{n} \XbfU \big)}^{-1} \Big)}_{rs} {\big( \centmat{n} \XbfU  \big)}_{jr} {\big( \centmat{n} \Ybfe  \big)}_{jt} \\
        &= \sum_{r, s' = 1}^{\dimsubspHiX} \sum_{j=1}^n {\Big({\big(\XbfUT \centmat{n} \XbfU  \big)}^{-1} \Big)}_{rs} \langle  {\big( \centmat{n} \embX(\Xbf) \big)}_{j},  \efunCovXYempTrain_r \rangle_{\HiX} \langle \efunCovXYempTrain_{s'}, \efunCovXYempTrain_{\indexsubspHiX} \rangle_{\HiX} \langle {\big( \centmat{n} \embY(\Ybf) \big)}_{j}, \efunCovEtheo_{\indexsubspHiY}  \rangle_{\HiY} \\
         &= \Bigl \langle \sum_{j=1}^n  {\big( \centmat{n} \embY(\Ybf) \big)}_{j} \otimes {\big( \centmat{n} \embX(\Xbf) \big)}_{j} \sum_{r, s' = 1}^{\dimsubspHiX}  {\Big({\big(\XbfUT \centmat{n} \XbfU  \big)}^{-1} \Big)}_{rs}   \efunCovXYempTrain_r \otimes \efunCovXYempTrain_{s'} \efunCovXYempTrain_{\indexsubspHiX}, \efunCovEtheo_{\indexsubspHiY} \Bigr \rangle_{\HiY} \\
         &= \langle \CovYXemp {\big( \CovXempreg\big)}^{-1} \efunCovXYempTrain_{\indexsubspHiX}, \efunCovEtheo_{\indexsubspHiY} \rangle_{\HiY},
    \end{align*}
    and
    \begin{align*}
        &  \trace \Big( {\big( K_{\epsilon} \big)}^{ -1} \betaHUeT  K_X \betaHUe   \Big)\\
         &= \sum_{m,t = 1}^{\dimsubspHiY} \sum_{r,\indexsubspHiX=1}^{\dimsubspHiX} {\big( K_{\epsilon}^{-1} \big)}_{mt} {\big( \betaHUe \big)}_{rt} {\big(K_X \big)}_{rs} {\big( \betaHUe \big)}_{sm} \\
        &= \sum_{m,t = 1}^{\dimsubspHiY} \sum_{r,\indexsubspHiX=1}^{\dimsubspHiX} {\big( \evalCovEtheo_{m}\big)}^{-1} \mathbbm{1}_{t = m} \Bigl \langle \CovYXemp {\big( \CovXempreg\big)}^{-1} \efunCovXYempTrain_{r}, \efunCovEtheo_{t}  \Bigr \rangle_{\HiY} \Bigl \langle \CovXtheo \efunCovXYempTrain_r, \efunCovXYempTrain_\indexsubspHiX \Bigr \rangle_{\HiX} \Bigl \langle \CovYXemp {\big( \CovXempreg\big)}^{-1} \efunCovXYempTrain_{s}, \efunCovEtheo_{m}  \Bigr \rangle_{\HiY} \\
        &= \sum_{r,\indexsubspHiX=1}^{\dimsubspHiX}  \Bigl \langle \CovXtheo \efunCovXYempTrain_r, \efunCovXYempTrain_\indexsubspHiX \Bigr \rangle_{\HiX} \Bigl \langle \CovYXemp {\big( \CovXempreg\big)}^{-1} \efunCovXYempTrain_{s}, \sum_{m,t = 1}^{\dimsubspHiY}  {\big( \evalCovEtheo_{m}\big)}^{-1} \mathbbm{1}_{t = m} \efunCovEtheo_{m} \otimes \efunCovEtheo_{t} \CovYXemp {\big( \CovXempreg\big)}^{-1} \efunCovXYempTrain_{r} \Bigr \rangle_{\HiY} \\
        &=  \Bigl \langle  \sum_{\indexsubspHiX=1}^{\dimsubspHiX}  \efunCovXYempTrain_\indexsubspHiX \otimes \efunCovXYempTrain_{s} \CovXtheo \sum_{r = 1}^{\dimsubspHiX} \efunCovXYempTrain_r \otimes \efunCovXYempTrain_{r}, {\big( \CovXempreg\big)}^{-1} \CovXYemp {\big(\CovEtheoreg \big)}^{-1} \CovYXemp {\big( \CovXempreg\big)}^{-1} \Bigr \rangle_{\HSHiX} \\
        &= \Bigl \langle  \proj{\empsubspHiX} \CovXtheo \proj{\empsubspHiX}, {\big( \CovXempreg\big)}^{-1} \CovXYemp {\big(\CovEtheoreg \big)}^{-1} \CovYXemp {\big( \CovXempreg\big)}^{-1} \Bigr \rangle_{\HSHiX} \\
        &= \tr \Big( {\big(\CovEtheoreg \big)}^{-1}    \CovYXemp {\big( \CovXempreg\big)}^{-1} \CovXtheoreg   {\big( \CovXempreg\big)}^{-1} \CovXYemp  \Big).
    \end{align*}
    So following (\ref{equ: asymptotic trace}) as 
    \[
 \trace \Big( {\big( K_{\epsilon} \big)}^{ -1} \betaHUeT  K_X \betaHUe   \Big) = n^{-1} \TstatnormHSICtheo
    \]
    if $\hypnull: X \indep Y$ is true then 
    \[
    n^{-1} \TstatnormHSICtheo \underset{}{\overset{\mathcal{D}}{\longrightarrow}} \chi^2_{\dimsubspHiX \dimsubspHiY}.
    \]
\end{proof}

\begin{proposition}\label{prop: part theoretical and empirical test stats converge}
    Under Assumptions~\ref{assump: bound kernels},~\ref{assump: rank of CovXtheo},~\ref{assump: rank of CovEtheo},~\ref{assump: homoscedastity of CovEtheo},~\ref{assump: embX isnt in sev strict of HiX} and~\ref{assump: embY isnt in sev strict of HiY}, if $\hypnull$ is true then
    \[
        \Big(  \TstatnormHSIC -   \TstatnormHSICtheo \Big) \underset{n \2 \infty}{\overset{\mathcal{P}}{\longrightarrow}} 0.
        \]
\end{proposition}
\begin{proof}
        It holds that
        \begin{align*}
            \Big|  \TstatnormHSIC -   \TstatnormHSICtheo  \Big|        &\leq n \Big \| {\big( \CovEempreg \big)}^{-1}  - {\big(\CovEtheoreg \big)}^{-1} \Big \|_{\HSHiY} \Big\| \CovYXemp {\big( \CovXempreg\big)}^{-1} \CovXYemp \Big\|_{\HSHiY} \\
            &+ n \Big \|{\big( \CovXempreg\big)}^{-1} -  {\big( \CovXempreg\big)}^{-1} \CovXtheoreg  {\big( \CovXempreg\big)}^{-1}  \Big\|_{\HSHiX} \Big\| \CovXYemp  {\big( \CovEtheoreg \big)}^{-1} \CovYXemp \Big\|_{\HSHiX}
    \end{align*}    
    Under Assumption~\ref{assump: bound kernels}, Proposition~\ref{prop: bound on expectation CovYXemp CovXemp_inv CovXYemp} shows that if $\hypnull$ is true then $\E_{XY} \Big[  \tr \big(  n \CovYXemp {\big( \CovXempreg\big)}^{-1} \CovXYemp \big)  \Big]$ is uniformly upper bounded. Under Assumptions~\ref{assump: bound kernels} and~\ref{assump: homoscedastity of CovEtheo}, Proposition~\ref{prop: bound on expectation CovXYemp CovEtho_inv CovYXemp} shows that  if $\hypnull$ is true then$\E_{XY} \Big[  \tr \big(  n \CovXYemp  {\big( \CovEtheoreg \big)}^{-1} \CovYXemp \big) \Big]$ is uniformly upper bounded. Using Markov inequality, $ n \CovYXemp {\big( \CovXempreg\big)}^{-1} \CovXYemp$ and $ n \CovXYemp  {\big( \CovEtheoreg \big)}^{-1} \CovYXemp $ are therefore bounded in probability for the trace norms, and therefore inequalities between Schatten norms give that $n \Big\| \CovYXemp {\big( \CovXempreg\big)}^{-1} \CovXYemp \Big\|_{\HSHiY}$ and \\
    $n \Big\| \CovXYemp  {\big( \CovEtheoreg \big)}^{-1} \CovYXemp \Big\|_{\HSHiX}$ are bounded in probability. Under Assumptions~\ref{assump: bound kernels},~\ref{assump: rank of CovEtheo},~\ref{assump: homoscedastity of CovEtheo},~\ref{assump: embX isnt in sev strict of HiX} and~\ref{assump: embY isnt in sev strict of HiY}, if $\hypnull$ is true, then Proposition~\ref{prop: bound on CovEtheo - CovEemp} gives an exponential bound on $\Big \| {\big( \CovEempreg \big)}^{-1}  - {\big(\CovEtheoreg \big)}^{-1} \Big \|_{\HSHiY}$. Under Assumptions~\ref{assump: bound kernels},~\ref{assump: rank of CovXtheo},~\ref{assump: embX isnt in sev strict of HiX} and~\ref{assump: embY isnt in sev strict of HiY}, Proposition~\ref{prop: bound on CovXemp- CovXemp_inv CovXtheo CovXemp_inv} gives an exponential bound on\\
     $\Big \|{\big( \CovXempreg\big)}^{-1} -  {\big( \CovXempreg\big)}^{-1} \CovXtheoreg  {\big( \CovXempreg\big)}^{-1}  \Big\|_{\HSHiX}$ and therefore 
    \[
    \Big(  \TstatnormHSIC -   \TstatnormHSICtheo \Big) \underset{n \2 \infty}{\overset{\mathcal{P}}{\longrightarrow}} 0.
    \]
\end{proof}

The necessary results for the proof of Proposition~\ref{prop: part theoretical and empirical test stats converge} are organised as follows. First bounds on the expectation of the trace of the operators (Propositions~\ref{prop: bound on expectation CovYXemp CovXemp_inv CovXYemp} and~\ref{prop: bound on expectation CovXYemp CovEtho_inv CovYXemp}) are determined in Section~\ref{subsec: bounds on cond exp of trace operators}. The exponential bound between the inverses of the theoretical and empirical residual operators (Proposition~\ref{prop: bound on CovEtheo - CovEemp}) is constructed in Section~\ref{subsec: bound between CovEtheoinv and CovEreginv}. Finally the bound on the norm of the difference between the empirical and theoretical covariance operators for $\embX(X)$ is detailed in Proposition~\ref{prop: bound on CovXemp- CovXemp_inv CovXtheo CovXemp_inv} of Section~\ref{subsec: bound on CovXemp- CovXemp_inv CovXtheo CovXemp_inv}.

\subsection{Bounds on Conditional Expectation of Trace of Operators}\label{subsec: bounds on cond exp of trace operators}

\begin{proposition}\label{prop: bound on expectation CovYXemp CovXemp_inv CovXYemp}
    Under Assumption~\ref{assump: bound kernels}, if $\hypnull: X \indep Y$ is true then
    \[
    \E_{XY} \Big[  \tr \big(  n \CovYXemp {\big( \CovXempreg\big)}^{-1} \CovXYemp \big) \Big] \leq \boundKY \dimsubspHiX 
    \]
    for $\dimsubspHiX = \dim(\empsubspHiX)$ and $\boundKY$ as defined in Assumption~\ref{assump: bound kernels}.
\end{proposition}
\begin{proof}
    It holds that
    \begin{align*}
        &\quad \tr \big(  n \CovYXemp {\big( \CovXempreg\big)}^{-1} \CovXYemp \big)  \\
        &= n^{-1}  \sum_{i,j =1}^n  \tr \Big(  {\big( \centmat{n} \embY( \Ybf)\big)}_{i} \otimes {\big( \centmat{n} \embX( \Xbf)\big)}_{i} {\big( \CovXempreg\big)}^{-1} {\big( \centmat{n} \embX( \Xbf)\big)}_{j} \otimes  {\big( \centmat{n} \embY( \Ybf)\big)}_{j}   \Big) \\
        &= \sum_{i,j = 1}^n  n^{-1} \Bigl \langle {\big( \CovXempreg\big)}^{-1}  {\big( \centmat{n} \embX( \Xbf)\big)}_{i},   {\big( \centmat{n} \embX( \Xbf)\big)}_{j} \Bigr \rangle_{\HiX} \tr \Big( {\big( \centmat{n} \embY( \Ybf)\big)}_{i} \otimes  {\big( \centmat{n} \embY( \Ybf)\big)}_{j} \Big) \\
        &= \sum_{i,j = 1}^n  n^{-1} \Bigl \langle {\big( \CovXempreg\big)}^{-1}  {\big( \centmat{n} \embX( \Xbf)\big)}_{i},   {\big( \centmat{n} \embX( \Xbf)\big)}_{j} \Bigr \rangle_{\HiX}   \Bigl \langle {\big( \centmat{n} \embY( \Ybf)\big)}_{i}, {\big( \centmat{n} \embY( \Ybf)\big)}_{j} \Bigr \rangle_{\HiY}.
    \end{align*}
    Lemma~\ref{lem: equivalence of hyp} shows that under $\hypnull: X \indep Y$, $\condmeanembYXi = \meanembY$ and $\E_{Y \mid X} \big[ \langle \embY(Y_i), \embY(Y_i) \rangle_{\HiY} \mid X_i \big] = \E_{Y} \big[ \langle \embY(Y_i), \embY(Y_i) \rangle_{\HiY}\big]$ for all $i \in \{1, \dots, n\}$ and therefore
    \begin{eqnarray*}
        && \E_{Y\mid X} \biggl[ \Bigl \langle {\big( \centmat{n} \embY( \Ybf)\big)}_{i}, {\big( \centmat{n} \embY( \Ybf)\big)}_{j} \Bigr \rangle_{\HiY} \mid \Xbf \biggr]  \\
        &=&  \E_{Y\mid X} \biggl[  \sum_{k,l = 1}^n {(\centmat{n})}_{ik} {(\centmat{n})}_{jl} \langle \embY(Y_k), \embY(Y_l) \rangle_{\HiY} \mid \Xbf \biggr] \\
         &=& \sum_{k=1}^n {(\centmat{n})}_{ik} {(\centmat{n})}_{jk} \E_{Y \mid X} \Big[  \langle \embY(Y_k), \embY(Y_k) \rangle_{\HiY} \mid X_k \Big] \\
       \quad  && + \sum_{k=1}^n \sum_{l \neq k}^n {(\centmat{n})}_{ik} {(\centmat{n})}_{jk} \Bigl  \langle \E_{Y \mid X} \big[ \embY(Y_k) \mid X_k \big], \E_{Y \mid X} \big[  \embY(Y_l)  \mid X_l \big] \Bigr \rangle_{\HiY}  \\
        &=& \sum_{k=1}^n {(\centmat{n})}_{ik} {(\centmat{n})}_{jk} \biggl( \E_{Y} \Big[ \bigl \langle \embY(Y_k), \embY(Y_k) \bigr \rangle_{\HiY} \Big] - \langle \meanembY , \meanembY  \rangle_{\HiY}\biggr) \\
        \quad  && + \sum_{k=1}^n \sum_{l = 1}^n {(\centmat{n})}_{ik} {(\centmat{n})}_{jk} \langle \meanembY, \meanembY  \rangle_{\HiY} \\
        &=& \biggl( \E_{Y} \Big[ {\big \| \embY(Y_1)\big\|}_{\HiX}^2 \Big] -{\big \| \meanembY \Big\|}_{\HiX}^2 \biggr){(\centmat{n})}_{ij} \\
       \quad  && + {\big \| \meanembY\Big\|}_{\HiX}^2 \underbrace{\sum_{k=1}^n {(\centmat{n})}_{ik}}_{0} \underbrace{\sum_{l=1}^n {(\centmat{n})}_{jl}}_{0} \\
        &=&  \biggl( \E_{Y} \Big[ {\big \| \embY(Y_1)\big\|}_{\HiX}^2 \Big] -{\big \| \meanembY\Big\|}_{\HiX}^2 \biggr){(\centmat{n})}_{ij}. 
    \end{eqnarray*}
    Therefore under $\hypnull: X \indep Y$ and Assumption~\ref{assump: bound kernels} and using that $\centmat{n}$ is an orthogonal projection matrix
    \begin{align*}
        &\quad \E_{Y \mid X} \Big[  \tr \big(  n \CovYXemp {\big( \CovXempreg\big)}^{-1} \CovXYemp \big) \mid \Xbf \Big] \\
        &=  \sum_{i,j = 1}^n  n^{-1} \Bigl \langle {\big( \CovXempreg\big)}^{-1}  {\big( \centmat{n} \embX( \Xbf)\big)}_{i},   {\big( \centmat{n} \embX( \Xbf)\big)}_{j} \Bigr \rangle_{\HiX} \E_{Y\mid X} \biggl[  \sum_{k,l = 1}^n {(\centmat{n})}_{ik} {(\centmat{n})}_{jl} \langle \embY(Y_k), \embY(Y_l) \rangle_{\HiY} \mid \Xbf \biggr] \\
        &= \biggl( \E_{Y} \Big[ {\big \| \embY(Y_1)\big\|}_{\HiX}^2 \Big] -{\big \| \meanembY\Big\|}_{\HiX}^2 \biggr)\sum_{i= 1}^n  n^{-1} \Bigl \langle {\big( \CovXempreg\big)}^{-1}  {\big( \centmat{n} \embX( \Xbf)\big)}_{i},  \sum_{j= 1}^n   {(\centmat{n})}_{ij}  {\big( \centmat{n} \embX( \Xbf)\big)}_{j} \Bigr \rangle_{\HiX} \\
        &= \biggl( \E_{Y} \Big[ {\big \| \embY(Y_1)\big\|}_{\HiX}^2 \Big] - \underbrace{{\big \| \meanembY\Big\|}_{\HiX}^2}_{\geq 0 } \biggr) \underbrace{\sum_{i = 1}^n  n^{-1} \Bigl \langle {\big( \CovXempreg\big)}^{-\frac{1}{2}}  {\big( \centmat{n} \embX( \Xbf)\big)}_{i},  {\big( \CovXempreg\big)}^{-\frac{1}{2}} {\big( \centmat{n} \embX( \Xbf)\big)}_{i} \Bigr \rangle_{\HiX}}_{ \geq 0}  \\
        &\leq \E_{Y} \Big[ {\big \| \embY(Y_1)\big\|}_{\HiX}^2 \Big] n^{-1} \sum_{i=1}^n \Bigl \langle {\big( \CovXempreg\big)}^{-\frac{1}{2}}  {\big( \centmat{n} \embX( \Xbf)\big)}_{i},  {\big( \CovXempreg\big)}^{-\frac{1}{2}} {\big( \centmat{n} \embX( \Xbf)\big)}_{i} \Bigr \rangle_{\HiX} \\
        &\leq \E_Y [ \boundKY] \Bigl \langle {\big( \CovXempreg\big)}^{-1}, n^{-1} \sum_{i=1}^n {\big( \centmat{n} \embX( \Xbf)\big)}_{i} \otimes {\big( \centmat{n} \embX( \Xbf)\big)}_{i} \Bigr \rangle_{\HSHiX} \\ 
        &= \boundKY \Bigl \langle {\big( \CovXempreg\big)}^{-1}, \CovXemp \Bigr \rangle_{\HSHiX} \\
        &=\boundKY \tr \Big( {\big( \CovXempreg\big)}^{-1} \CovXemp \Big) \\
        &= \boundKY \tr \Big( \proj{\empsubspHiX}\Big) \\
        &= \boundKY \dimsubspHiX.
    \end{align*}
    Finally taking the expectation over $X$
    \begin{align*}
        \E_{XY} \Big[  \tr \big(  n \CovYXemp {\big( \CovXempreg\big)}^{-1} \CovXYemp \big) \Big] &= \E_{X} \biggl[ \E_{Y\mid X}\Big[  \tr \big(  n \CovYXemp {\big( \CovXempreg\big)}^{-1} \CovXYemp \big) \mid \Xbf \Big] \biggr]   \\
        &\leq \E_{X} \biggl[ \boundKY \dimsubspHiX \biggr] \\
        &= \boundKY \dimsubspHiX.     
    \end{align*}

\end{proof}

\begin{proposition}\label{prop: bound on expectation CovXYemp CovEtho_inv CovYXemp}
    Under Assumptions~\ref{assump: bound kernels} and~\ref{assump: homoscedastity of CovEtheo}, if $\hypnull: X \indep Y$ holds
    \[
            \E_{XY} \Big[  \tr \big(  n \CovXYemp  {\big( \CovEtheoreg \big)}^{-1} \CovYXemp \big) \Big] \leq  4    \boundKX \dimsubspHiY
    \]
    for $\dimsubspHiY = \dim(\theosubspHiY)$ and $\boundKX$ as defined in Assumption.
\end{proposition}
\begin{proof}    
    Lemma~\ref{lem: Expectation of CovYXemp CovXYemp} shows that under $\hypnull$, 
    \[
     \E_{Y \mid X} \Big[  \CovYXemp \CovXYemp \mid \Xbf \Big] =  n^{-2} \sum_{a=1}^n \Bigl \langle { \big( \centmat{n} \embX( \Xbf)\big)}_a, { \big( \centmat{n} \embX( \Xbf)\big)}_a \Bigr \rangle_{\HiX} \CovEtheok{a}.
    \]
    Therefore, as under Assumption~\ref{assump: homoscedastity of CovEtheo} $\CovEtheoreg$ doesn't depend on $\Xbf$, it gives
    \begin{align*}
        \E_{Y \mid X} \Big[  \tr \big(  n \CovXYemp  {\big( \CovEtheoreg \big)}^{-1} \CovYXemp \big) \mid \Xbf \Big] &= n \biggl \langle {\big( \CovEtheoreg \big)}^{-1}  , \E_{Y \mid X} \Big[   \CovYXemp \CovXYemp \mid \Xbf \Big] \biggr \rangle_{\HSHiY} \\
        &= n^{-1} \sum_{a=1}^n \Big \langle { \big( \centmat{n} \embX( \Xbf)\big)}_a, { \big( \centmat{n} \embX( \Xbf)\big)}_a \Big \rangle_{\HiX} \Big \langle {\big( \CovEtheoreg \big)}^{-1}  ,  \CovEtheok{a} \Big \rangle_{\HSHiY}. 
    \end{align*}
    Using that under Assumption~\ref{assump: homoscedastity of CovEtheo}, $\CovEtheoreg$ doesn't depend on $\Xbf$, it follows under Assumption~\ref{assump: bound kernels} and Corollary~\ref{cor: bound on centmat emb} that
    \begin{align*}
        \E_{XY} \Big[  \tr \big(  n \CovXYemp  {\big( \CovEtheoreg \big)}^{-1} \CovYXemp \big) \Big] &= \E_X \biggl[ \E_{Y \mid X} \Big[  \tr \big(  n \CovXYemp  {\big( \CovEtheoreg \big)}^{-1} \CovYXemp \big) \mid \Xbf \Big] \biggr] \\
        &= n^{-1} \sum_{a=1}^n  \E_X \biggl[  \Big \langle { \big( \centmat{n} \embX( \Xbf)\big)}_a, { \big( \centmat{n} \embX( \Xbf)\big)}_a \Big \rangle_{\HiX} \biggr] \Big \langle {\big( \CovEtheoreg \big)}^{-1}  ,  \CovEtheok{a} \Big \rangle_{\HSHiY}  \\
        &\leq n^{-1} \sum_{a = 1}^n \E_X [ 4 \boundKX] \tr \big( \proj{\theosubspHiY} \big) \\
        &\leq 4 \boundKX \dimsubspHiY .
    \end{align*}
\end{proof}

\begin{lemma}\label{lem: Expectation of CovYXemp CovXYemp}
    Under $\hypnull$ we have 
    \[
     \E_{Y \mid X} \Big[  \CovYXemp \CovXYemp \mid \Xbf \Big] = n^{-2} \sum_{a=1}^n \Bigl \langle { \big( \centmat{n} \embX( \Xbf)\big)}_a, { \big( \centmat{n} \embX( \Xbf)\big)}_a \Bigr \rangle_{\HiX} \CovEtheok{a}.
    \]
\end{lemma}
\begin{proof}
    Using that by definition $ \embY(Y_k) = \condmeanembYXk{k} + \etheo_k$, we obtain 
    \begin{align*}
        &\quad \E_{Y \mid X} \Big[  \CovYXemp \CovXYemp \mid \Xbf \Big]\\
         &= n^{-2} \sum_{i,j=1} \E_{Y \mid X} \Big[ { \big(  \centmat{n} \embY(\Ybf) \big)}_i \otimes { \big( \centmat{n} \embX( \Xbf)\big)}_i { \big( \centmat{n} \embX( \Xbf)\big)}_j \otimes { \big( \centmat{n} \embY( \Ybf)\big)}_j \mid \Xbf \Big] \\
        &= n^{-2} \sum_{i,j=1}^n \sum_{a, b, c, d}^n {(\centmat{n})}_{ia} {(\centmat{n})}_{ib} {(\centmat{n})}_{jc} {(\centmat{n})}_{jd} \E_{Y \mid X} \Big[ 
        \embY(Y_a) \otimes \embX(X_b) \embX(X_c) \otimes \embY(Y_d)  \mid \Xbf \Big] \\
        &= n^{-2} \sum_{a, b, c, d}^n {(\centmat{n})}_{ac} {(\centmat{n})}_{bd} \E_{Y \mid X} \Big[ \big( \condmeanembYXk{a} + \etheo_a \big) \otimes \embX(X_b) \embX(X_c) \otimes  \big( \condmeanembYXk{d} + \etheo_d \big)  \mid \Xbf \Big] \\
        &= n^{-2} \sum_{a, b, c, d}^n {(\centmat{n})}_{ac} {(\centmat{n})}_{bd} \E_{Y \mid X} \Big[ \condmeanembYXk{a}  \otimes \embX(X_b)  \embX(X_c) \otimes \condmeanembYXk{d}  \mid \Xbf \Big] \\
        &+ n^{-2} \sum_{a, b, c, d}^n {(\centmat{n})}_{ac} {(\centmat{n})}_{bd} \E_{Y \mid X} \Big[ \etheo_a   \otimes \embX(X_b)  \embX(X_c) \otimes \condmeanembYXk{d}  \mid \Xbf \Big] \\
        &+ n^{-2} \sum_{a, b, c, d}^n {(\centmat{n})}_{ac} {(\centmat{n})}_{bd} \E_{Y \mid X} \Big[ \condmeanembYXk{a}   \otimes \embX(X_b)\embX(X_c) \otimes \etheo_d  \mid \Xbf \Big] \\
        &+ n^{-2} \sum_{a, b, c, d}^n {(\centmat{n})}_{ac} {(\centmat{n})}_{bd} \E_{Y \mid X} \Big[ \etheo_a \otimes \embX(X_b) \embX(X_c) \otimes \etheo_d  \mid \Xbf \Big] \\
        &= n^{-2} \sum_{a, b, c, d}^n {(\centmat{n})}_{ac} {(\centmat{n})}_{bd} \condmeanembYXk{a}  \otimes \embX(X_b) \embX(X_c) \otimes \condmeanembYXk{d}  \\
        &+ n^{-2} \sum_{a, b, c, d}^n {(\centmat{n})}_{ac} {(\centmat{n})}_{bd} \underbrace{\E_{Y \mid X}[ \etheo_a   \mid X_a ]}_{\textbf{0} \in \HiY}  \otimes \embX(X_b) \embX(X_c) \otimes \condmeanembYXk{d} \\
        &+ n^{-2} \sum_{a, b, c, d}^n {(\centmat{n})}_{ac} {(\centmat{n})}_{bd} \condmeanembYXk{a}  \otimes \embX(X_b) \embX(X_c) \otimes \underbrace{\E_{Y \mid X}  [\etheo_d  \mid X_d ]}_{\textbf{0} \in \HiY} \\
        &+ n^{-2} \sum_{a, b, c, d}^n {(\centmat{n})}_{ac} {(\centmat{n})}_{bd} \langle \embX(X_b), \embX(X_c) \rangle_{\HiX} \E_{Y \mid X} \Big[ \etheo_a \otimes \etheo_d  \mid \Xbf \Big] \\
        &= n^{-2} \sum_{a, d}^n \condmeanembYXk{a}  \otimes { \big( \centmat{n} \embX( \Xbf)\big)}_{a} { \big( \centmat{n} \embX( \Xbf)\big)}_{d} \otimes \condmeanembYXk{d}  \\
        &+ n^{-2} \sum_{a=1}^n \Bigl \langle { \big( \centmat{n} \embX( \Xbf)\big)}_a, { \big( \centmat{n} \embX( \Xbf)\big)}_a \Bigr \rangle_{\HiX} \CovEtheok{a}.
    \end{align*}
    Lemma~\ref{lem: equivalence of hyp} shows that under $\hypnull: X \indep Y$, $\condmeanembYXi = \meanembY$ for all $i \in \{1, \dots, n\}$. Therefore under $\hypnull$,
    \begin{align*}
        &\quad n^{-2} \sum_{a, d}^n \condmeanembYXk{a}  \otimes { \big( \centmat{n} \embX( \Xbf)\big)}_{a} { \big( \centmat{n} \embX( \Xbf)\big)}_{d} \otimes \condmeanembYXk{d}  \\
        &= n^{-2}   \meanembY  \otimes \underbrace{\sum_{a = 1}^n { \big( \centmat{n} \embX( \Xbf)\big)}_{a}}_{0} \underbrace{ \sum_{d=1}^n { \big( \centmat{n} \embX( \Xbf)\big)}_{d}}_{0} \otimes \meanembY  \\
        &= \textbf{0}
    \end{align*}
    following Lemma~\ref{lem: sum over Hh = 0}. 
\end{proof}

\subsection{Bounds on Covariance Operators of the Residual}\label{subsec: bound between CovEtheoinv and CovEreginv}
We denote $\boundE$ the positive constant such that
\[
\| \etheo_i \|_{\HiY} < \boundE
\]
for all $i \in \{1, \dots, n\}$ under Assumption~\ref{assump: bound kernels} (Corollary~\ref{cor: bound on norm epsilon}). We also introduce the orthogonal projection matrix $\Pproj \in \matnR$ (Lemma~\ref{lem: P orthogonal projection matrix}) such that for all $i, j \in \{1, \dots , n \}$
\[
\Pproj_{ij} = \Bigl \langle  {\big( \centmat{n} \embX(\Xbf ) \big)}_i, {\big( \CovXempreg \big) }^{-1} {\big( \centmat{n} \embX(\Xbf ) \big)}_j \Bigr \rangle_{\HiX}.
\]
and let $\Pproj^{\perp} = \mathcal{I}_n - \Pproj \in \matnR$. Throughout this section the constant $a$ is used in several results. Note that this is a strictly positive integer but to ease notation it is not necessarily the same constant at each instance.

\begin{proposition}\label{prop: bound on CovEtheo - CovEemp}
   If $\hypnull : X \indep Y$ is true, under Assumptions~\ref{assump: bound kernels},~\ref{assump: rank of CovEtheo},~\ref{assump: homoscedastity of CovEtheo},~\ref{assump: embX isnt in sev strict of HiX} and~\ref{assump: embY isnt in sev strict of HiY} there exists  $N \in \N$ such that for all $n \geq N$ and for any $\xi > 0$, the event
    \[
        \Big \| {\big( \CovEempreg \big)}^{-1}  - {\big(\CovEtheoreg \big)}^{-1} \Big \|_{\HSHiY} \leq \frac{\boundCovEsreg}{   {\big(\evalCovEtheo_{\dimsubspHiY}  \big)}^{-1}  - \boundCovEsreg} \Biggl( \sum_{\indexsubspHiY = 1}^{\dimsubspHiY} \frac{2}{\eigengapCovEtheoreg{\indexsubspHiY}} + \frac{\dimsubspHiX}{\evalCovEtheo_{\dimsubspHiY}} \Biggr)
    \]
    occurs with  probability at least $1 - e^{-a\xi}$, where $\boundCovEsreg$ is defined in Lemma~\ref{lem: bound on CovEempreg -  CovEtheoreg}.
\end{proposition}
\begin{proof}
    Let $\evalCovEtheo_1, \dots, \evalCovEtheo_{\dimsubspHiY} $ be the $\dimsubspHiY$ largest decreasing eigenvalues of $\CovEtheoreg$ which under Assumption~\ref{assump: rank of CovEtheo} are strictly positive and simple. Let $\efunCovEtheo_1, \dots, \efunCovEtheo_{\dimsubspHiY}$ be their corresponding eigenfunctions. Let $\evalCovEemp_1, \dots, \evalCovEemp_{\dimsubspHiY}$ be the $\dimsubspHiY$ largest decreasing eigenvalues of $\CovEempreg$. Under Assumptions~\ref{assump: embX isnt in sev strict of HiX} and~\ref{assump: embY isnt in sev strict of HiY}, Lemma~\ref{lem: rank of CovEreg} shows that $\CovEempreg$ has rank $\dimsubspHiY$ almost surely and thus these eigenvalues are strictly positive. Let $\efunCovEemp_1, \dots, \efunCovEemp_{\dimsubspHiY}$ be their corresponding eigenfunctions. It holds that
    \begin{align*}
        \Big \| {\big( \CovEempreg \big)}^{-1}  - {\big(\CovEtheoreg \big)}^{-1} \Big \|_{\HSHiY} &\leq \sum_{\indexsubspHiY = 1}^{\dimsubspHiY} \Big\| {\big(\evalCovEemp_{\indexsubspHiY} \big)}^{-1} \efunCovEemp_{\indexsubspHiY} \otimes \efunCovEemp_{\indexsubspHiY} - 
        {\big(\evalCovEtheo_{\indexsubspHiY} \big)}^{-1} \efunCovEtheo_{\indexsubspHiY} \otimes \efunCovEtheo_{\indexsubspHiY}  \Big\|_{\HiY} \\
        &\leq  \sum_{\indexsubspHiY = 1}^{\dimsubspHiY} {\big(\evalCovEemp_{\indexsubspHiY} \big)}^{-1}  \Big\| \efunCovEemp_{\indexsubspHiY} \otimes \efunCovEemp_{\indexsubspHiY} - 
       \efunCovEtheo_{\indexsubspHiY} \otimes \efunCovEtheo_{\indexsubspHiY}  \Big\|_{\HiY} \\
       &+ \sum_{\indexsubspHiY = 1}^{\dimsubspHiY} \Big|  {\big(\evalCovEemp_{\indexsubspHiY} \big)}^{-1}  - {\big(\evalCovEtheo_{\indexsubspHiY} \big)}^{-1}  \Big| \underbrace{{\Big\| 
       \efunCovEemp_{\indexsubspHiY} \otimes \efunCovEemp_{\indexsubspHiY}  \Big\|}_{\HiY}}_{1} \\
       &\leq  {\big(\evalCovEemp_{\dimsubspHiY} \big)}^{-1} \sum_{\indexsubspHiY = 1}^{\dimsubspHiY}  \Big\| \efunCovEemp_{\indexsubspHiY} \otimes \efunCovEemp_{\indexsubspHiY} - 
       \efunCovEtheo_{\indexsubspHiY} \otimes \efunCovEtheo_{\indexsubspHiY}  \Big\|_{\HiY}  \\
       &+ {\big(\evalCovEemp_{\dimsubspHiY} \big)}^{-1} {\big(\evalCovEtheo_{\dimsubspHiY} \big)}^{-1} \sum_{\indexsubspHiY=1}^{\dimsubspHiY} \Big|  \evalCovEemp_{\indexsubspHiY} - \evalCovEtheo_{\indexsubspHiY}\Big|.
    \end{align*}
    Letting $\lambda(A)$ denote the sequence of decreasing eigenvalues of $A \in \HSHiY$, the Hoffmann-Wiedlandt inequality in infinite dimensional setting (as in Proof of Theorem 3~\citep{zwald_convergence_2005}) yields that
    \[
    {\Big\| \lambda \big( \CovEempreg \big)  - \lambda \big( \CovEtheo \big)   \Big\|}_{l_2} \leq {\Big\|   \CovEempreg -  \CovEtheoreg     \Big\|}_{\HSHiY}.
    \]
    Therefore for all $\indexsubspHiY \in \{1, \ldots, \dimsubspHiY\}$
    \[
     \Big|  \evalCovEemp_{\indexsubspHiY} - \evalCovEtheo_{\indexsubspHiY}\Big| \leq {\Big\|   \CovEempreg -  \CovEtheoreg     \Big\|}_{\HSHiY}
    \]
    and furthermore
    \[
    {\big(\evalCovEemp_{\dimsubspHiY} \big)}^{-1} \leq {\biggl(  {\big(\evalCovEtheo_{\dimsubspHiY}  \big)}^{-1} -  {\Big\|   \CovEempreg -  \CovEtheoreg     \Big\|}_{\HSHiY} \biggr)}^{-1}.
    \]
    If $\hypnull : X \indep Y$ is true, under Assumptions~\ref{assump: bound kernels},~\ref{assump: rank of CovEtheo} and~\ref{assump: homoscedastity of CovEtheo}, Lemma~\ref{lem: bound on CovEempreg -  CovEtheoreg} shows that there exists an $N \in \N$ such that for all $n \geq N$ for $\xi > 0$ with probability at least $1 - e^{-a\xi}$,
    \[
    {\Big\|   \CovEempreg -  \CovEtheoreg     \Big\|}_{\HSHiY} \leq \boundCovEsreg
    \]
    for $\boundCovEsreg$ as defined in Lemma~\ref{lem: bound on CovEempreg -  CovEtheoreg}. For all $\indexsubspHiY \leq \dimsubspHiY$, let 
    \[
    \eigengapCovEtheoreg{\indexsubspHiY} =  \frac{\evalCovEtheo_{\indexsubspHiY} - \evalCovEtheo_{\indexsubspHiY - 1}}{2}  \wedge \frac{\evalCovEtheo_{\indexsubspHiY + 1} - \evalCovEtheo_{\indexsubspHiY}}{2}
    \]
    which again under Assumption~\ref{assump: rank of CovEtheo} is strictly positive as the eigenvalues of $\CovEtheoreg$ are supposed simple and strictly positive. Then, there exists some $N \in \N$ such that with high probability for all $n \geq N$ and for all $\indexsubspHiY \leq \dimsubspHiY$,
    \[
        {\Big\|   \CovEempreg -  \CovEtheoreg     \Big\|}_{\HSHiY} \leq \boundCovEsreg \leq \eigengapCovEtheoreg{\indexsubspHiY}.
    \]
    Using the operator perturbations theory with high probability (Theorem 2 from~\citep{zwald_convergence_2005} and Lemma 5.2 from Koltchinskii and Giné~\citep{koltchinskii_random_2000}), it gives that for all $\indexsubspHiY \leq \dimsubspHiY$,
    \[
        \Big\| \efunCovEemp_{\indexsubspHiY} \otimes \efunCovEemp_{\indexsubspHiY} - 
       \efunCovEtheo_{\indexsubspHiY} \otimes \efunCovEtheo_{\indexsubspHiY}  \Big\|_{\HiY} \leq \frac{2 {\Big\|   \CovEempreg -  \CovEtheoreg     \Big\|}_{\HSHiY}  }{\eigengapCovEtheoreg{\indexsubspHiY} }
    \]
    and hence 
    \[
        \Big \| {\big( \CovEempreg \big)}^{-1}  - {\big(\CovEtheoreg \big)}^{-1} \Big \|_{\HSHiY} \leq \frac{{\Big\|   \CovEempreg -  \CovEtheoreg     \Big\|}_{\HSHiY}}{   {\big(\evalCovEtheo_{\dimsubspHiY}  \big)}^{-1}  - {\Big\|   \CovEempreg -  \CovEtheoreg     \Big\|}_{\HSHiY}} \Biggl( \sum_{\indexsubspHiY = 1}^{\dimsubspHiY} \frac{2}{\eigengapCovEtheoreg{\indexsubspHiY}} + \frac{\dimsubspHiX}{\evalCovEtheo_{\dimsubspHiY}} \Biggr).
    \]
    Therefore if $\hypnull : X \indep Y$ is true, there exists  $N \in \N$ such that for all $n \geq N$ for $\xi > 0$ with probability at least $1 - e^{-a\xi}$,
    \[
        \Big \| {\big( \CovEempreg \big)}^{-1}  - {\big(\CovEtheoreg \big)}^{-1} \Big \|_{\HSHiY} \leq \frac{\boundCovEsreg}{   {\big(\evalCovEtheo_{\dimsubspHiY}  \big)}^{-1}  - \boundCovEsreg} \Biggl( \sum_{\indexsubspHiY = 1}^{\dimsubspHiY} \frac{2}{\eigengapCovEtheoreg{\indexsubspHiY}} + \frac{\dimsubspHiX}{\evalCovEtheo_{\dimsubspHiY}} \Biggr).
    \]

\end{proof}

\begin{lemma}\label{lem: bound on CovEempreg -  CovEtheoreg}
    If $\hypnull : X \indep Y$ is true, under Assumptions~\ref{assump: bound kernels},~\ref{assump: rank of CovEtheo} and~\ref{assump: homoscedastity of CovEtheo}, there exists  $N \in \N$ such that for all $n \geq N$ and for every $\xi > 0$, the event 
    \[
        {\Big\|   \CovEempreg -  \CovEtheoreg     \Big\|}_{\HSHiY} \leq  \boundCovEs \biggl( \dimsubspHiY + \sum_{\indexsubspHiY = 1}^{\dimsubspHiY} \frac{2 \sqrt{\dimsubspHiY} }{\eigengapCovEtheoreg{\indexsubspHiY}}  \biggr) := \boundCovEsreg
    \]
    occurs  with probability at least $1 - e^{-a\xi}$, where $\boundCovEs$ is defined in Lemma~\ref{lem: bound on CovEemp - CovEtheosumn}.
\end{lemma}
\begin{proof}
    Let $\CovEtheosumn := n^{-1} \sum_{i=1}^n \CovEtheok{i}$ and note that under Assumption~\ref{assump: homoscedastity of CovEtheo} 
    \[
    \proj{\theosubspHiY} \CovEtheosumn \proj{\theosubspHiY} = n^{-1} \sum_{i=1}^n \proj{\theosubspHiY} \CovEtheok{i} \proj{\theosubspHiY} =  n^{-1} \sum_{i=1}^n \CovEtheoreg = \CovEtheoreg.
    \]
    First, note that  
    \begin{align*}
        {\Big\|  \proj{\empsubspHiY} \Big\|}_{\HSHiY}^2 &= \sum_{t, m = 1}^{\dimsubspHiY} \langle \efunCovEemp_t \otimes \efunCovEemp_t, \efunCovEemp_m \otimes \efunCovEemp_m \rangle_{\HSHiY} \\
        &= \sum_{t=1}^{\dimsubspHiY} \langle \efunCovEemp_t, \efunCovEemp \rangle_{\HiY} \\
        &= \dimsubspHiY,
    \end{align*}
    and, similarly we have ${\|  \proj{\theosubspHiY} \|}_{\HSHiY}^2 = T$. We thus obtain    
    \begin{align*}
        {\Big\|   \CovEempreg -  \CovEtheoreg     \Big\|}_{\HSHiY} &= {\Big\|  \proj{\empsubspHiY} \CovEemp \proj{\empsubspHiY}  -  \proj{\theosubspHiY} \CovEtheosumn \proj{\theosubspHiY}     \Big\|}_{\HSHiY} \\
        &\leq {\Big\|  \proj{\empsubspHiY} \Big\|}_{\HSHiY}^2  {\Big\|  \CovEemp - \CovEtheosumn    \Big\|}_{\HSHiY} \\
        &+ {\Big\|  \proj{\empsubspHiY} - \proj{\theosubspHiY}   \Big\|}_{\HSHiY} {\Big\|  \CovEtheosumn    \Big\|}_{\HSHiY} \biggl( {\Big\|  \proj{\empsubspHiY} \Big\|}_{\HSHiY}  + {\Big\| \proj{\theosubspHiY} \Big\|}_{\HSHiY} \biggr) \\
        & \leq \dimsubspHiY {\Big\|  \CovEemp - \CovEtheosumn    \Big\|}_{\HSHiY} + 2 \sqrt{\dimsubspHiY} {\Big\|  \CovEtheosumn    \Big\|}_{\HSHiY} \sum_{\indexsubspHiY = 1}^{\dimsubspHiY} {\Big\|\efunCovEemp_{\indexsubspHiY} \otimes \efunCovEemp_{\indexsubspHiY} - \efunCovEtheo_{\indexsubspHiY} \otimes \efunCovEtheo_{\indexsubspHiY} \Big\|}_{\HSHiY}. 
    \end{align*}
Next, applying Jensen's inequality and Corollary~\ref{cor: bound on norm epsilon} under Assumption~\ref{assump: bound kernels}, we obtain
    \begin{align*}
        {\Big\|  \CovEtheosumn    \Big\|}_{\HSHiY} &\leq n^{-1} \sum_{i=1}^n {\Big\|  \CovEtheok{i}    \Big\|}_{\HSHiY} \\
        &\leq n^{-1} \sum_{i=1}^n {\Big\|  \E \big[ \etheo_i \otimes \etheo_i \mid X_i \big]   \Big\|}_{\HSHiY} \\
        &\leq n^{-1} \sum_{i=1}^n  \E \Big[ \| \etheo_i \|_{\HiY}^2 \mid X_i \Big]   \\
        &\leq \boundE^2.
    \end{align*}
    If $\hypnull : X \indep Y$ is true, under Assumptions~\ref{assump: bound kernels}, Lemma~\ref{lem: bound on CovEemp - CovEtheosumn} shows that there exists  $N \in \N$ such that for all $n \geq N$ and all $\xi > 0$, the event
    \[
    {\Big\|  \CovEemp - \CovEtheosumn    \Big\|}_{\HSHiY} \leq \boundCovEs
    \]
    occurs with probability at least $1 - e^{-a\xi}$, for $\boundCovEs$ as defined in the Lemma. As the first $\dimsubspHiY$ eigenfunctions and eigenvalues of $\CovEtheosumn$ are equal to that of $\CovEtheoreg$. For all $\indexsubspHiY \leq \dimsubspHiY$, let 
    \[
    \eigengapCovEtheoreg{\indexsubspHiY} =  \frac{\evalCovEtheo_{\indexsubspHiY} - \evalCovEtheo_{\indexsubspHiY - 1}}{2}  \wedge \frac{\evalCovEtheo_{\indexsubspHiY + 1} - \evalCovEtheo_{\indexsubspHiY}}{2},
    \]
    which under Assumption~\ref{assump: rank of CovEtheo} is strictly positive as the eigenvalues of $\CovEtheoreg$ are supposed simple and strictly positive. Then there exists some $N \in \N$ such that for all $n \geq N$ and for all $\indexsubspHiY \leq \dimsubspHiY$, the event
    \[
        {\Big\|    \CovEemp - \CovEtheosumn  \Big\|}_{\HSHiY} \leq \boundCovEs \leq \eigengapCovEtheoreg{\indexsubspHiY} 
    \]
    occurs with high probability. Hence, using the operator perturbations theory  (Theorem 2 from~\citep{zwald_convergence_2005} and Lemma 5.2 from Koltchinskii and Giné~\citep{koltchinskii_random_2000}), for all $\indexsubspHiY \leq \dimsubspHiY$, the event
    \[
        \Big\| \efunCovEemp_{\indexsubspHiY} \otimes \efunCovEemp_{\indexsubspHiY} - 
       \efunCovEtheo_{\indexsubspHiY} \otimes \efunCovEtheo_{\indexsubspHiY}  \Big\|_{\HiY} \leq \frac{2 {\Big\|   \CovEemp-  \CovEtheosumn    \Big\|}_{\HSHiY}  }{\eigengapCovEtheoreg{\indexsubspHiY}} 
    \]
    also occurs with high probability. Therefore, there exists  $N \in \N$ such that for all $n \geq N$  and all $\xi > 0$ 
    \begin{align*}
        {\Big\|   \CovEempreg -  \CovEtheoreg     \Big\|}_{\HSHiY} &\leq \dimsubspHiY {\Big\|  \CovEemp - \CovEtheosumn    \Big\|}_{\HSHiY} + 2 \sqrt{\dimsubspHiY} \sum_{\indexsubspHiY = 1}^{\dimsubspHiY}  \frac{2 {\Big\|   \CovEemp-  \CovEtheosumn    \Big\|}_{\HSHiY}  }{\eigengapCovEtheoreg{\indexsubspHiY}} \\
        &\leq  \boundCovEs \biggl( \dimsubspHiY + \sum_{\indexsubspHiY = 1}^{\dimsubspHiY} \frac{2 \sqrt{\dimsubspHiY} }{\eigengapCovEtheoreg{\indexsubspHiY}}  \biggr).
    \end{align*}
    with probability at least $1 - e^{-a\xi}$.

\end{proof}

\begin{lemma}\label{lem: bound on CovEemp - CovEtheosumn}
    If $\hypnull : X \indep Y$ is true, under Assumption~\ref{assump: bound kernels} there exists  $N \in \N$ such that for all $n \geq N$ and for all $\xi > 0$ the event
    \[
    {\Big\|  \CovEemp - \CovEtheosumn    \Big\|}_{\HSHiY} \leq  \frac{\sqrt{2} \boundE^2}{\sqrt{n}} \Big( 1 + 2 \sqrt{3 \xi} \Big) +  \boundE^2 \frac{\dimsubspHiX + 1}{n} := \boundCovEs
    \]
    occurs with probability at least $1 - e^{-a\xi}$.
\end{lemma}
\begin{proof}
    It holds that 
    \begin{align*}
        \eemp_i  &= {\big( \centmat{n} \embY(\Ybf ) \big)}_i -  \CovYXemp {\big( \CovXempreg \big)}^{-1} {\big( \centmat{n} \embX(\Xbf ) \big)}_i \\
        &= {\big( \centmat{n} \embY(\Ybf ) \big)}_i - n^{-1}\sum_{k = 1}^n {\big( \centmat{n} \embY(\Ybf ) \big)}_k \otimes  {\big( \centmat{n} \embX(\Xbf ) \big)}_k {\big( \CovXempreg \big)}^{-1} {\big( \centmat{n} \embX(\Xbf ) \big)}_i \\
        &= {\big( \centmat{n} \embY(\Ybf ) \big)}_i -  \sum_{k = 1}^n  n^{-1} \Bigl \langle {\big( \centmat{n} \embX(\Xbf ) \big)}_k,  {\big( \CovXempreg \big)}^{-1} {\big( \centmat{n} \embX(\Xbf ) \big)}_i \Bigr \rangle_{\HiX} {\big( \centmat{n} \embY(\Ybf ) \big)}_k \\
        &= {\big( \Pproj^{\perp} \centmat{n} \embY(\Ybf ) \big)}_i.
    \end{align*}
    If $\hypnull : X \indep Y$ is true then Lemma~\ref{lem: equivalence of hyp} shows that $\condmeanembYXi = \meanembY$ for all  $i \in \{1, \dots, n\}$. Therefore following Lemma~\ref{lem: sum over Hh = 0}
    \begin{align*}
        \CovEemp &= n^{-1} \sum_{i = 1}^n \eemp_i \otimes \eemp_i \\
        &=n^{-1} \sum_{i=1}^n  {\big( \Pproj^{\perp} \centmat{n} \embY(\Ybf ) \big)}_i \otimes  {\big( \Pproj^{\perp} \centmat{n} \embY(\Ybf ) \big)}_i \\
        &=  n^{-1} \sum_{i,j,k=1}^n   {\big( \Pproj^{\perp} \centmat{n} \big)}_{ij} {\big( \Pproj^{\perp} \centmat{n} \big)}_{ik} \embY(Y_j) \otimes \embY(Y_k) \\
        &= n^{-1} \sum_{i,j,k=1}^n   {\big( \Pproj^{\perp} \centmat{n} \big)}_{ij} {\big( \Pproj^{\perp} \centmat{n} \big)}_{ik} {\big( \etheo_j - \condmeanembYXk{j} \big)} \otimes {\big( \etheo_k - \condmeanembYXk{k} \big)} \\
        &= \underbrace{n^{-1} \sum_{i=1}^n {\big(\Pproj^{\perp} \centmat{n}  \Ebf  \big)}_i \otimes {\big(\Pproj^{\perp} \centmat{n}  \Ebf  \big)}_i}_{:= \CovELem}  - \meanembY \otimes  n^{-1} \sum_{i,j,k=1}^n   {\big( \Pproj^{\perp} \centmat{n} \big)}_{ij} {\big( \Pproj^{\perp} \centmat{n} \big)}_{ik} \etheo_k \\
       \ &- n^{-1} \sum_{i,j,k=1}^n   {\big( \Pproj^{\perp} \centmat{n} \big)}_{ij} {\big( \Pproj^{\perp} \centmat{n} \big)}_{ik} \etheo_j \otimes \meanembY  + \meanembY  \otimes \meanembY n^{-1} \sum_{i,j,k=1}^n   {\big( \Pproj^{\perp} \centmat{n} \big)}_{ij} {\big( \Pproj^{\perp} \centmat{n} \big)}_{ik} \\
        &= \CovELem - \meanembY \otimes \underbrace{n^{-1} \sum_{j=1}^n {\big( \centmat{n} \Pproj^{\perp} \Pproj^{\perp} \centmat{n} \Ebf \big)}_j}_{0} \\
           &- \underbrace{n^{-1} \sum_{k=1}^n {\big( \centmat{n} \Pproj^{\perp} \Pproj^{\perp} \centmat{n} \Ebf \big)}_k}_{0} \otimes \meanembY  + \meanembY  \otimes \meanembY \underbrace{n^{-1} \sum_{j,k=1}^n   {\big( \centmat{n} \Pproj^{\perp} \centmat{n} \Pproj^{\perp} \centmat{n} \big)}_{jk}}_{0} \\
        &= \CovELem
    \end{align*}
    for $\CovELem \in \HSHiY$ as defined above. Under $\hypnull$ it therefore holds that
    \begin{align*}
        {\Big\|  \CovEemp - \CovEtheosumn    \Big\|}_{\HSHiY}&= {\Big\|  \CovELem  - \E \big[\CovELem   \mid \Xbf \big] +  \E \big[\CovELem   \mid \Xbf \big]  - \CovEtheosumn    \Big\|}_{\HSHiY} \\
        &\leq  {\Big\| \CovELem  - \E \big[\CovELem   \mid \Xbf \big]   \Big\|}_{\HSHiY} +  {\Big\|  \E \big[\CovELem  \mid \Xbf \big]  - \CovEtheosumn    \Big\|}_{\HSHiY}. \\
    \end{align*}
    Under Assumption~\ref{assump: bound kernels}, Lemma~\ref{lem: bound on exp CovEemp  - CovEtheosumn} shows that
    \[
    {\Big\|  \E \big[\CovELem   \mid \Xbf \big]  - \CovEtheosumn    \Big\|}_{\HSHiY} \leq \boundE^2 \frac{\dimsubspHiX + 1}{n}.
    \]
    Under Assumption~\ref{assump: bound kernels}, Lemma~\ref{lem: bound on CovEemp - exp CovEemp} shows that there exists  $N \in \N$ such that for all $n \geq N$ for $\xi > 0$ with probability at least $1 - e^{-a\xi}$,
    \[
    {\Big\|  \CovELem  - \E \big[\CovELem   \mid \Xbf \big]   \Big\|}_{\HSHiY} \leq \frac{\sqrt{2} \boundE^2}{\sqrt{n}} \Big( 1 + 2 \sqrt{3 \xi} \Big).
    \]

\end{proof}

\begin{lemma}\label{lem: bound on exp CovEemp  - CovEtheosumn}
    Under Assumption~\ref{assump: bound kernels}
    \[
    {\Big\|  \E \big[\CovELem   \mid \Xbf \big]  - \CovEtheosumn    \Big\|}_{\HSHiY} \leq \boundE^2 \frac{\dimsubspHiX + 1}{n}.
    \]  
\end{lemma}
\begin{proof}
    By definition 
    \[
    \CovELem  = n^{-1} \sum_{i=1}^n  {\big(\Pproj^{\perp} \centmat{n}  \Ebf  \big)}_i \otimes {\big(\Pproj^{\perp} \centmat{n}  \Ebf  \big)}_i.
    \]
    Lemma~\ref{lem: P orthogonal projection matrix} shows that $\Pproj^{\perp}$ is an orthogonal projection matrix from which it follows that
    \begin{align*}
         \E \big[\CovELem  \mid \Xbf \big] &=  n^{-1} \sum_{i=1}^n \E \big[ {\big(\Pproj^{\perp} \centmat{n}  \Ebf  \big)}_i \otimes {\big(\Pproj^{\perp} \centmat{n}  \Ebf  \big)}_i \mid \Xbf \big] \\
         &=  n^{-1} \sum_{i,j,k=1}^n {\big(\Pproj^{\perp} \centmat{n}\big)}_{ij} {\big(\Pproj^{\perp} \centmat{n}\big)}_{ik}  \E \big[  \etheo_j   \otimes \etheo_k \mid \Xbf \big] \\
         &=  n^{-1} \sum_{i,j}^n {\big(\Pproj^{\perp} \centmat{n}\big)}_{ij} {\big(\Pproj^{\perp} \centmat{n}\big)}_{ij} \E \big[  \etheo_j   \otimes \etheo_j \mid \Xbf \big] \\
        &= n^{-1} \sum_{j=1}^n { \big( \centmat{n}  \Pproj^{\perp} \centmat{n} \big)}_{jj} \CovEtheok{j}
    \end{align*}
    and hence 
    \begin{align*}
        {\Big\|  \E \big[\CovELem   \mid \Xbf \big]  - \CovEtheosumn    \Big\|}_{\HSHiY} &= {\Big\| n^{-1} \sum_{j=1}^n { \big( \centmat{n}  \Pproj^{\perp} \centmat{n} \big)}_{jj} \CovEtheok{j} - n^{-1} \sum_{j=1}^n \CovEtheok{j} \Big\|}_{\HSHiY} \\
        &\leq n^{-1} \sum_{j=1}^n | { \big( \centmat{n}  \Pproj^{\perp} \centmat{n} \big)}_{jj} - 1  | {\| \CovEtheok{j}\|}_{\HSHiY} \\
        &\leq n^{-1}  \boundE^2 \sum_{j=1}^n | { \big( \centmat{n}  \big)}_{jj} - { \big( \centmat{n}  \Pproj \centmat{n} \big)}_{jj} - 1  | \\
        &\leq n^{-1}  \boundE^2 \sum_{j=1}^n |  - n^{-1} -  { \big( \centmat{n}  \Pproj \centmat{n} \big)}_{jj} | \\
        &\leq  n^{-1}  \boundE^2 \biggl( \sum_{j=1}^n { \big( \centmat{n}  \Pproj \centmat{n} \big)}_{jj} + \sum_{j=1}^n n^{-1} \biggr) \\
        &\leq  \boundE^2 \frac{\dimsubspHiX + 1}{n}.
    \end{align*}
    Here have used that 
    \begin{align*}
        \Big|  { \big( \centmat{n}   \Pproj \centmat{n} \big)}_{jj} \Big| &= n^{-1}  \biggl| \Bigl \langle {\big( \centmat{n} \embX(\Xbf ) \big)}_j,  {\big( \CovXempreg \big)}^{-1} {\big( \centmat{n} \embX(\Xbf ) \big)}_j \Bigr \rangle_{\HiX} \biggr| \\
        &= \biggl| {\Big \| {\big( \CovXempreg \big)}^{-\frac{1}{2}}  {\big( \centmat{n} \embX(\Xbf ) \big)}_j \Big\|}_{\HiX}^2 \biggr| \\
        &= {\Big \| {\big( \CovXempreg \big)}^{-\frac{1}{2}}  {\big( \centmat{n} \embX(\Xbf ) \big)}_j \Big\|}_{\HiX}^2 \\
        &=   { \big( \centmat{n}  \Pproj \centmat{n} \big)}_{jj},
    \end{align*}
    that
    \begin{align*}
        \sum_{j=1}^n  { \big( \centmat{n}  \Pproj \centmat{n} \big)}_{jj} &= n^{-1} \sum_{j,i,k = 1}^n {( \centmat{n})}_{ji} {( \centmat{n})}_{jk}  \Bigl \langle {\big( \centmat{n} \embX(\Xbf ) \big)}_i,  {\big( \CovXempreg \big)}^{-1} {\big( \centmat{n} \embX(\Xbf ) \big)}_k \Bigr \rangle_{\HiX} \\
        &= \Bigl \langle {\big( \CovXempreg \big)}^{-1} , n^{-1} \sum_{j = 1}^n   {\big( \centmat{n} \embX(\Xbf ) \big)}_j \otimes {\big( \centmat{n} \embX(\Xbf ) \big)}_j \Bigr \rangle_{\HSHiX} \\
        &= \tr \Big({\big( \CovXempreg \big)}^{-1} \CovXempreg \Big ) \\
        &= \dimsubspHiX,
    \end{align*}
    and that using the bound in Corollary~\ref{cor: bound on norm epsilon} under Assumption~\ref{assump: bound kernels} and Jensen's Inequality
    \begin{align*}
         {\| \CovEtheok{j}\|}_{\HSHiY}  &= {\Big\|  \E \big[ \etheo_j \otimes \etheo_j \mid X_j \big]   \Big\|}_{\HSHiY} \\
         &\leq \E \Big[   {\big\| \etheo_j \otimes \etheo_j \big\|}_{\HSHiY}   \mid X_j \Big] \\
         &= \E \Big[   {\big\| \etheo_j  \big\|}_{\HiY}^2   \mid X_j \Big] \\
         &\leq \E \Big[   \boundE^2  \mid X_j \Big] \\
         &\leq \boundE^2.
    \end{align*}

\end{proof}

\begin{lemma}\label{lem: bound on CovEemp - exp CovEemp}
    Under Assumption~\ref{assump: bound kernels}, there exists  $N \in \N$ such that for all $n \geq N$ for all $\xi > 0$, the event 
    \[
    {\Big\|  \CovELem  - \E \big[\CovELem  \mid \Xbf \big]   \Big\|}_{\HSHiY} \leq \frac{\sqrt{2} \boundE^2}{\sqrt{n}} \Big( 1 + 2 \sqrt{3 \xi} \Big).
    \]
     occurs with probability at least $1 - e^{-a\xi}$ conditionally to $\Xbf$.
\end{lemma}
\begin{proof}
Let $\Ebf  = \big( \etheo_1, \dots, \etheo_n \big)'$ and define $f : \textbf{E} \2 \R$ as 
\begin{align*}
f(\textbf{E}) &= \| n^{-1} \sum_{i=1}^n {\big( \Pproj^{\perp} \centmat{n}\Ebf \big)}_i \otimes {\big( \Pproj^{\perp} \centmat{n}\Ebf \big)}_i - \E [ \CovELem \mid \Xbf ] \|_{\HSHiY} \\
&= \| \CovELem - \E [ \CovELem \mid \Xbf ] \|_{\HSHiY}.
\end{align*}
using that by definition
\[
    \CovELem =  n^{-1}\sum_{i=1}^n {\big( \Pproj^{\perp} \centmat{n}\Ebf \big)}_i \otimes {\big( \Pproj^{\perp} \centmat{n}\Ebf \big)}_i.
\]
Let $\Ebf^1_{i_0} = \big( \epsilon^1_1, \dots, \epsilon^1_{i_0} \dots, \epsilon^1_n \big) $ where $\etheo_i = \epsilon^1_i$ for all $i \in \{1, \dots, n \}$ not equal to $i_0$ and $\etheo_{i_0} \neq \epsilon^1_{i_0}$. Then 

\[
| f(\textbf{E}) - f(\Ebf^1_{i_0})| \leq  \| n^{-1}\sum_{i=1}^n {\big( \Pproj^{\perp} \centmat{n}\Ebf \big)}_i \otimes {\big( \Pproj^{\perp} \centmat{n}\Ebf \big)}_i - n^{-1}\sum_{i=1}^n {\big( \Pproj^{\perp} \centmat{n}\Ebf^1_{i_0} \big)}_i \otimes {\big( \Pproj^{\perp} \centmat{n}\Ebf^1_{i_0} \big)}_i \|_{\HSHiY}.
\]
Define $\widetilde{P} = n^{-1} 1_n 1_n^{\top} + P$ noting that $\widetilde{P} = \widetilde{P}'$ and that using Lemma~\ref{lem: P orthogonal projection matrix}
\[
\widetilde{P}\widetilde{P} = \frac{1}{n^2} 1_n \underbrace{1_n^{\top} 1_n}_{ = n} 1_n^{\top} + \underbrace{n^{-1}1_n 1_n^{\top} P}_{ = 0} + \underbrace{Pn^{-1}1_n 1_n^{\top} }_{ = 0} + \underbrace{\Pproj \Pproj}_{ = \Pproj} =   n^{-1}1_n 1_n^{\top} + \Pproj = \widetilde{P}
\]
making $\widetilde{P}$ an orthogonal projection matrix. Therefore it holds that
\begin{align*}
    n^{-1}\sum_{i=1}^n {\big( \Pproj^{\perp} \centmat{n}\Ebf \big)}_i \otimes {\big( \Pproj^{\perp} \centmat{n}\Ebf \big)}_i &= n^{-1}\sum_{i=1}^n \sum_{j=1}^n {\big( \Pproj^{\perp} \centmat{n}\big)}_{ij} \etheo_j \otimes {\big( \Pproj^{\perp} \centmat{n}\Ebf \big)}_i \\
    &= n^{-1}\sum_{j=1}^n \etheo_j \otimes {\big(  \centmat{n}\Pproj^{\perp} \centmat{n}\Ebf \big)}_j \\
    &= n^{-1}\sum_{j=1}^n \etheo_j \otimes {\big( ( \centmat{n} - \Pproj )\Ebf \big)}_j \\
    &= n^{-1}\sum_{j=1}^n \etheo_j \otimes {\big( ( I_n - \widetilde{P} )\Ebf \big)}_j \\
    &= n^{-1}\sum_{j=1}^n \etheo_j \otimes \etheo_j - n^{-1}\sum_{j=1}^n {\big( \widetilde{P} \Ebf \big)}_j
\end{align*}
and so
\begin{align*} 
&\quad | f(\textbf{E}) - f(\Ebf^1_{i_0})|  \\
&\leq \| n^{-1} \sum_{i=1}^n \etheo_i \otimes \etheo_i - n^{-1} \sum_{i=1}^n \epsilon^1_i \otimes \epsilon^1_i - n^{-1}\sum_{i=1}^n  \etheo_i \otimes {\big( \widetilde{P} \Ebf \big)}_i + n^{-1}\sum_{i=1}^n  \epsilon^1_i \otimes {\big( \widetilde{P} \Ebf^1_{i_0} \big)}_i  \|_{\HSHiY}  \\
&\leq \| n^{-1} \sum_{i=1}^n \etheo_i \otimes \etheo_i - n^{-1} \sum_{i=1}^n \epsilon^1_i \otimes \epsilon^1_i \|_{\HSHiY}  \\
&+ \underbrace{\| n^{-1}\sum_{i=1}^n  \etheo_i \otimes {\big( \widetilde{P} \Ebf \big)}_i - n^{-1}\sum_{i=1}^n  \epsilon^1_i \otimes {\big( \widetilde{P} \Ebf^1_{i_0} \big)}_i  \|_{\HSHiY}  }_{A}.
\end{align*}
Under Assumption~\ref{assump: bound kernels} using Corollary~\ref{cor: bound on norm epsilon}
\begin{align*}
    \| n^{-1} \sum_{i=1}^n \etheo_i \otimes \etheo_i - n^{-1} \sum_{i=1}^n \epsilon^1_i \otimes \epsilon^1_i \|_{\HSHiY} &= \| n^{-1}\etheo_{i_0}\otimes \etheo_{i_0} - n^{-1}\epsilon^1_{i_0} \otimes \epsilon^1_{i_0} \|_{\HSHiY} \\
    &\leq n^{-1}\| \etheo_{i_0}\otimes \etheo_{i_0} \|_{\HSHiY} + n^{-1}\| \epsilon^1_{i_0} \otimes \epsilon^1_{i_0} \|_{\HSHiY} \\
    &\leq \frac{2\boundE^2}{n}.
\end{align*}
The variable $A$ is such that,
\begin{align*}
    A &\leq n^{-1}\| \sum_{i=1, i \neq i_0}^n \etheo_i \otimes {\big( \widetilde{P} (\Ebf - \Ebf^1_{i_0}) \big)}_{i} + \etheo_{i_0}^\dimsubspHiX {\big( \widetilde{P} \Ebf)}_{i_0} - \widetilde{\epsilon}_{i_0}^\dimsubspHiX \otimes {\big( \widetilde{P} \Ebf^1_{i_0} \big)}_{i_0} \|_{\HSHiY} \\ 
    &\leq n^{-1}\| \sum_{i=1}^n \etheo_i^\dimsubspHiX \otimes {\big( \widetilde{P} (\Ebf - \Ebf^1_{i_0}) \big)}_{i} \|_{\HSHiY} + n^{-1}\| \big( \etheo_{i_0}^\dimsubspHiX - \widetilde{\epsilon}_{i_0}^\dimsubspHiX \big) \otimes {\big( \widetilde{P} \Ebf^1_{i_0} \big)}_{i_0} \|_{\HSHiY} \\ 
    &\leq n^{-1}\| \sum_{i=1}^n \sum_{j=1}^n \etheo_i^\dimsubspHiX \otimes \Big(  {\big(\widetilde{P}\big)}_{ij}(\etheo_j - \epsilon^1_j ) \Big) \|_{\HSHiY} + n^{-1}\| {\big( \widetilde{P} \Ebf^1_{i_0} \big)}_{i_0} \|_{\HiY} \Big( \| \etheo_{i_0}  \|_{\HiY} +  \|\epsilon^1_{i_0}  \|_{\HiY}  \Big) \\
    &\leq n^{-1}\| \sum_{i=1}^n \etheo_i^\dimsubspHiX \otimes \Big(  {\big(\widetilde{P}\big)}_{i i_0}(\etheo_{i_0} - \epsilon^1_{i_0}) \Big) \|_{\HSHiY} + \frac{2 \boundE}{n} \| {\big( \widetilde{P} \Ebf^1_{i_0} \big)}_{i_0} \|_{\HiY} \\
    &\leq n^{-1}\| {\big(\widetilde{P} \Ebf\big)}_{i_0} \otimes \big(  \etheo_{i_0} - \epsilon^1_{i_0} \big) \|_{\HSHiY} + \frac{2 \boundE}{n} \| {\big( \widetilde{P} \Ebf^1_{i_0} \big)}_{i_0} \|_{\HiY} \\
    &\leq n^{-1}\| {\big(\widetilde{P} \Ebf\big)}_{i_0} \|_{\HiY} \Big( \| \etheo_{i_0}  \|_{\HiY} +  \|\epsilon^1_{i_0}  \|_{\HiY}  \Big) + \frac{2 \boundE}{n} \| {\big( \widetilde{P} \Ebf^1_{i_0} \big)}_{i_0} \|_{\HiY} \\
    &\leq \frac{2 \boundE}{n} \Big( \| {\big(\widetilde{P} \Ebf\big)}_{i_0} \|_{\HiY} + \| {\big( \widetilde{P} \Ebf^1_{i_0} \big)}_{i_0} \|_{\HiY} \Big).
\end{align*}
Therefore
\[
| f(\textbf{E}) - f(\Ebf^1_{i_0})| \leq \frac{2 \boundE}{n} \Big( \boundE +  \| {\big(\widetilde{P} \Ebf\big)}_{i_0} \|_{\HiY} + \| {\big( \widetilde{P} \Ebf^1_{i_0} \big)}_{i_0} \|_{\HiY} \Big) := c_{i_0}.
\]
Using that $\widetilde{P}$ is an orthogonal projection and then applying Lemma 1 of~\citep{Linear_KT_Antony} gives
\begin{align*}
\sum_{i_0 = 1}^n c_{i_0}^2 &\leq \sum_{i_0 = 1}^n 4 \Biggl( {\Big( \frac{2 \boundE^2}{n} \Big)}^2 + {\Big( \frac{2 \boundE}{n} \| {\big(\widetilde{P}\Ebf\big)}_{i_0} \|_{\HiY} \Big)}^2 + {\Big( \frac{2 \boundE}{n} \| {\big( \widetilde{P} \Ebf^1_{i_0} \big)}_{i_0} \|_{\HiY} \Big)}^2 \Biggr) \\
&\leq \frac{16 \boundE^4}{n} +  \frac{16 \boundE^2}{n^2} \Big( \sum_{i_0 = 1}^n  \| {\big(\widetilde{P} \Ebf\big)}_{i_0} \|_{\HiY}^2 + \sum_{i_0 = 1}^n  \| {\big(\widetilde{P} \Ebf^1_{i_0} \big)}_{i_0} \|_{\HiY}^2  \Big) \\
&\leq \frac{16 \boundE^4}{n} +  \frac{16 \boundE^2}{n^2} \Big( \sum_{i_0 = 1}^n  \| {\big(\Ebf\big)}_{i_0} \|_{\HiY}^2 + \sum_{i_0 = 1}^n  \| {\big(\Ebf^1_{i_0} \big)}_{i_0} \|_{\HiY}^2  \Big) \\
&\leq \frac{16 \boundE^4}{n} +  \frac{16 \boundE^2}{n^2} \Big( 2n\boundE^2 \Big) \\
&\leq \frac{48 \boundE^4}{n}.
\end{align*}
Therefore applying McDiarmid Inequality~\citep{mcdiarmid_method_1989} conditionally to $\Xbf$, for $\xi > 0$, with probability $1 - e^{-a\xi}$
\[
f(\textbf{E}) \leq \E [f(\textbf{E}) \mid \Xbf ] + 4 \boundE^2 \sqrt{\frac{3 \xi}{2n}}.
\]
Under Assumption~\ref{assump: bound kernels}, Lemma~\ref{lem: Bound on E[f(E) | X]} shows 
\[
\E [f(\textbf{E}) \mid X ] = \E \Big[ \| \CovELem  - \E [ \CovELem \mid \Xbf ] \|_{\HSHiY}  \mid \Xbf \Big] \leq \frac{\sqrt{2}\boundE^2}{\sqrt{n}}
\]
therefore 
\begin{align*}
    \| \CovELem - \E [ \CovELem \mid \Xbf] \|_{\HSHiY} &\leq  \frac{\sqrt{2}\boundE^2}{\sqrt{n}} + 4 \boundE^2 \sqrt{\frac{3 \xi}{2n}} \\
    &\leq \frac{\sqrt{2} \boundE^2}{\sqrt{n}} \Big( 1 + 2 \sqrt{3 \xi} \Big).
\end{align*}

\end{proof}
    
\begin{lemma}\label{lem: Bound on E[f(E) | X]}
    Under Assumption~\ref{assump: bound kernels}
    \[
       \E \Big[ \| \CovELem  - \E [ \CovELem \mid \Xbf ] \|_{\HSHiY}  \mid \Xbf \Big] \leq \frac{\sqrt{2}\boundE^2}{\sqrt{n}}.
    \]
\end{lemma}
\begin{proof}
    Using Jensen's Inequality
    \begin{align*}
        \E \Big[ \| \CovELem  - \E [ \CovELem \mid \Xbf] \|_{\HSHiY}  \mid \Xbf \Big] &\leq {\Biggl( \E \Big[  \| \CovELem  - \E [ \CovELem \mid \Xbf] \|_{\HSHiY}^2 \mid \Xbf \Big] \Biggr)}^\frac{1}{2} \\
        &\leq {\Biggl( \E \Big[ \| \CovELem \|_{\HSHiY}^2 \mid \Xbf \Big] - \| - \E [ \CovELem \mid \Xbf] \|_{\HSHiY}^2 \Biggr)}^\frac{1}{2} . 
    \end{align*}
    Letting $\widetilde{P} = n^{-1}1_n 1_n^{\top} + P$ then it holds that $ \centmat{n}- \Pproj = I_n - \widetilde{P}$ and
    \begin{align*}
        \CovELem &= n^{-1}\sum_{i=1}^n {\big( \Pproj^{\perp} \centmat{n}\Ebf \big)}_i \otimes {\big( \Pproj^{\perp} \centmat{n}\Ebf \big)}_i \\
        &= n^{-1}\sum_{i=1}^n {\big( \centmat{n}\Pproj^{\perp} \centmat{n}\Ebf \big)}_i \otimes \etheo_i \\
        &= n^{-1}\sum_{i=1}^n {\big( (H - P) \Ebf \big)}_i \otimes \etheo_i \\
        &= n^{-1}\sum_{i=1}^n {\big( (I_n - \widetilde{P}) \Ebf \big)}_i \otimes \etheo_i \\
        &= \underbrace{n^{-1}\sum_{i=1}^n \big( 1 - {\widetilde{P}}_{ii} \big) \etheo_i \otimes \etheo_i}_{A}+ \underbrace{n^{-1}\sum_{i=1}^n \sum_{j=1, j\neq i}^n \widetilde{P}_{ij} \etheo_j \otimes \etheo_i}_{B}.
    \end{align*}
    The expectation of each of these variables can be developed as follows
    \begin{align*}
        \E \Big[ \| A \|_{\HSHiY}^2  \mid \Xbf \Big] &= \frac{1}{n^2} \sum_{i,j = 1}^n   \big( 1 - \widetilde{P}_{ii} \big)  \big( 1 - \widetilde{P}_{jj} \big) \E \Big[ \Bigl \langle \etheo_i \otimes \etheo_i , \etheo_j \otimes \etheo_j \Bigr \rangle_{\HSHiY}  \mid X_i, X_j \Big] \\
        &= \frac{1}{n^2} \sum_{i= 1}^n   { \big( 1 - \widetilde{P}_{ii} \big)}^2 \E \Big[ \| \etheo_i \|_{\HSHiY}^4  \mid X_i \Big] \\
        &+ \frac{1}{n^2} \sum_{i= 1}^n \sum_{j=1, j\neq i}^n \big( 1 -\widetilde{P}_{ii} \big)  \big( 1 - \widetilde{P}_{jj} \big) \Bigl \langle \CovEtheo, \CovEtheo \Bigr \rangle_{\HSHiY} \\
         &= \frac{1}{n^2} \sum_{i= 1}^n   { \big( 1 - \widetilde{P}_{ii} \big)}^2 \E \Big[ \| \etheo_i \|_{\HSHiY}^4  \mid X_i \Big] \\
         &+ \| \CovEtheo \|^2_{\HSHiY} \frac{1}{n^2} \sum_{i= 1}^n \sum_{j=1, j\neq i}^n \big( 1 - \widetilde{P}_{ii} \big)  \big( 1 - \widetilde{P}_{jj} \big),\\
        \E \Big[ \| B \|_{\HSHiY}^2  \mid \Xbf \Big] &= \frac{1}{n^2} \sum_{i=1}^n \sum_{j=1 j\neq i}^n \sum_{k=1}^n \sum_{l=1, l\neq k}^n \widetilde{P}_{ij} \widetilde{P}_{kj} \E \Big[ \Bigl \langle \etheo_i \otimes \etheo_j, \etheo_k \otimes \etheo_l \Bigr \rangle_{\HSHiY}  \mid \Xbf \Big] \\
        &= \frac{1}{n^2} \sum_{i=1}^n \sum_{j=1 j\neq i}^n \widetilde{P}_{ij}^2 \Biggl( \E \Big[ \Bigl \langle \etheo_i \otimes \etheo_j, \etheo_i \otimes \etheo_j \Bigr \rangle_{\HSHiY} \mid X_i, X_j \Big] \\
        &+ \E \Big[ \Bigl \langle \etheo_i \otimes \etheo_j, \etheo_j \otimes \etheo_i  \Bigr \rangle_{\HSHiY} \mid X_i, X_j \Big]  \Biggr) \\
        &= \frac{2}{n^2} \sum_{i=1}^n \sum_{j=1 j\neq i}^n \widetilde{P}_{ij}^2 \E \Big[ \|\etheo_i\|^2_{\HiY} \mid  X_i \Big]\E \Big[ \|\etheo_j\|^2_{\HiY} \mid X_j \Big], \\
        \E \Big[ \Bigl \langle A, B \Bigr \rangle_{\HSHiY} \mid \Xbf \Big] &= \frac{1}{n^2} \sum_{i=1}^n \sum_{j=1}^n \sum_{k=1, k \neq j}^n \big( 1 - \widetilde{P}_{ii} \big) \widetilde{P}_{jk} \E \Big[ \Bigl \langle \etheo_i \otimes \etheo_i, \etheo_j \otimes \etheo_k \Bigr \rangle_{\HSHiY} \mid X_i, X_j, X_k \Big] \\
        &= 0.
    \end{align*} 
    It also holds that
    \begin{align*}
        \| \E [ \CovELem \mid \Xbf] \|_{\HSHiY}^2 &= \| n^{-1}\sum_{i=1}^n \big( 1 - \widetilde{P}_{ii} \big) \CovEtheo \|_{\HSHiY}^2 \\
        &= \| \CovEtheo \|_{\HSHiY}^2 \frac{1}{n^2} \sum_{i=1}^n \sum_{j=1}^n \big( 1 - \widetilde{P}_{ii} \big) \big( 1 - \widetilde{P}_{jj} \big) \\
        &= \| \CovEtheo \|_{\HSHiY}^2 \frac{1}{n^2} \sum_{i=1}^n { \big( 1 - \widetilde{P}_{ii} \big)}^2 + \| \CovEtheo \|_{\HSHiY}^2 \frac{1}{n^2} \sum_{i=1}^n \sum_{j=1, j \neq i}^n \big( 1 - \widetilde{P}_{ii} \big) \big( 1 - \widetilde{P}_{jj} \big)
    \end{align*}
    and under Assumption~\ref{assump: bound kernels} Corollary~\ref{cor: bound on norm epsilon} gives
    \begin{align*}
    &\quad \E \Big[ \| \CovELem \|_{\HSHiY}^2 \mid \Xbf \Big] - \| - \E [ \CovELem \mid \Xbf] \|_{\HSHiY}^2 \\
     &=  \frac{1}{n^2} \sum_{i=1}^n { \big( 1 - \widetilde{P}_{ii} \big)}^2  \Big( \E \Big[ \| \etheo_i \|_{\HSHiY}^4  \mid X_i \Big] -  \| \CovEtheo \|_{\HSHiY}^2 \Big) \\
    &+ \frac{2}{n^2} \sum_{i=1}^n \sum_{j=1 j\neq i}^n \widetilde{P}_{ij}^2 \E \Big[ \|\etheo_i\|^2_{\HiY} \mid X_i \Big]\E \Big[ \|\etheo_j\|^2_{\HiY} \mid X_j \Big] \\
    &\leq  \frac{1}{n^2} \sum_{i=1}^n { \big( 1 - \widetilde{P}_{ii} \big)}^2  \boundE^4 + \frac{2}{n^2} \sum_{i=1}^n \sum_{j=1 j\neq i}^n \widetilde{P}_{ij}^2 \boundE^4 \\
    &\leq  \frac{2\boundE^4}{n^2}  \sum_{i=1}^n \sum_{j=1}^n {(I_n - \widetilde{P})}_{ij}^2  \\
    &\leq  \frac{2\boundE^4}{n^2} \text{trace}\big( \centmat{n}- \Pproj\big) \\
    &\leq \frac{2\boundE^4}{n^2} \Big( n - 1 - S \Big) \\
    &\leq \frac{2\boundE^4}{n}.
    \end{align*}
    This implies
    \[
          \E \Big[ \| \CovELem  - \E [ \CovELem \mid \Xbf] \|_{\HSHiY}  \mid \Xbf \Big] \leq \frac{\sqrt{2}\boundE^2}{\sqrt{n}}.
    \]
\end{proof}

\subsection{Bounds on Covariance Operators of the Explanatory Variable}\label{subsec: bound on CovXemp- CovXemp_inv CovXtheo CovXemp_inv}
Throughout this section, the constant $a$ appears in several results. We emphasize that $a$ is a strictly positive integer, whose value may vary from one occurrence to another, to simplify the notation.

\begin{proposition}\label{prop: bound on CovXemp- CovXemp_inv CovXtheo CovXemp_inv}
Under Assumptions~\ref{assump: rank of CovXtheo},~\ref{assump: bound kernels} there exists $N \in \N$ such that for all $n \geq N$ and  for any $\xi > 0$, the event
\[
 \Big \|{\big( \CovXempreg\big)}^{-1} -  {\big( \CovXempreg\big)}^{-1} \CovXtheoreg  {\big( \CovXempreg\big)}^{-1}  \Big\|_{\HSHiX} \leq {\biggl(  \Big \| {\big(\evalCovXtheoreg_{\dimsubspHiX}\big)}^{-1} \dimsubspHiX -  \boundCovXtheoempreginv  \biggr)}^{2} \boundCovXtheoemp
\]
occurs with probability $1 - e^{-a\xi}$, where $\boundCovXtheoempreginv$ and $\boundCovXtheoemp$ are defined in Lemma~\ref{lem: bound on CovXempregreginv - CovXtheoprojtrainempreginv} and~\ref{lem: bound on CovXemp - CovXtheo}.
\end{proposition}
\begin{proof}
    It holds that 
    \begin{align*}
         \Big \|{\big( \CovXempreg\big)}^{-1} -  {\big( \CovXempreg\big)}^{-1} \CovXtheoreg  {\big( \CovXempreg\big)}^{-1}  \Big\|_{\HSHiX} &= \Big \|  {\big( \CovXempreg\big)}^{-1}  \CovXemp {\big( \CovXempreg\big)}^{-1}  -  {\big( \CovXempreg\big)}^{-1} \CovXtheo {\big( \CovXempreg\big)}^{-1}  \Big\|_{\HSHiX} \\
         &= \Big \|  {\big( \CovXempreg\big)}^{-1} \big(  \CovXemp -   \CovXtheo  \big) {\big( \CovXempreg \big)}^{-1}  \Big\|_{\HSHiX} \\
         &\leq \Big \| {\big( \CovXempreg \big)}^{-1}  \Big\|_{\HSHiX}^2 \Big\|  \CovXemp -   \CovXtheo  \Big\|_{\HSHiX}
        \end{align*}
Under Assumption~\ref{assump: bound kernels}, Lemma~\ref{lem: bound on  CovXemp - CovXtheo} shows that for $\xi > 0$ with probability $1 - e^{-a\xi}$
\[
{\| \CovXemp - \CovXtheo \|}_{\HSHiX} \leq \frac{\boundKX}{\sqrt{n}} \Big( 3\sqrt{2 \xi}+ \sqrt{21} \Big)  := \boundCovXtheoemp.
\]
for $\boundKX$ as defined in Assumption~\ref{assump: bound kernels}. It holds that
\begin{align*}
    \Big \| {\big( \CovXempreg \big)}^{-1}  \Big\|_{\HSHiX}^2 &= \Big \| {\big( \CovXempreg \big)}^{-1} -  {\big( \CovXtheoreg \big)}^{-1} + {\big( \CovXtheoreg \big)}^{-1} \Big \|_{\HSHiX}^2 \\
    &\leq {\biggl(  \Big \| {\big( \CovXempreg \big)}^{-1} -  {\big( \CovXtheoreg \big)}^{-1} \Big \|_{\HSHiX} +   \Big \| {\big( \CovXtheoreg \big)}^{-1} \Big \|_{\HSHiX}   \biggr)}^{2}.
\end{align*}
Let $\efunCovXtheoreg_1, \dots, \efunCovXtheoreg_{\dimsubspHiX}$ be the unit eigenfunctions of  $\CovXtheoreg $ corresponding to it's $\dimsubspHiX$ largest decreasing eigenvalues $\evalCovXtheoreg_1, \dots, \evalCovXtheoreg_{\dimsubspHiX}$ which under Assumption~\ref{assump: rank of CovXtheo} are strictly positive. Then
\begin{align*}
    \Big \| {\big( \CovXtheoreg \big)}^{-1}  \Big\|_{\HSHiX} &\leq \sum_{\indexsubspHiX= 1}^{\dimsubspHiX} {\big(\evalCovXtheoreg_{\indexsubspHiX}\big)}^{-1} \Big \|  \efunCovXtheoreg_{\indexsubspHiX} \otimes \efunCovXtheoreg_{\indexsubspHiX}  \Big\|_{\HSHiX} \\
    &\leq  {\big(\evalCovXtheoreg_{\dimsubspHiX}\big)}^{-1} \dimsubspHiX.
\end{align*}
Under Assumptions~\ref{assump: bound kernels},~\ref{assump: rank of CovXtheo},~\ref{assump: embX isnt in sev strict of HiX} and~\ref{assump: embY isnt in sev strict of HiY} Lemma~\ref{lem: bound on CovXempregreginv - CovXtheoprojtrainempreginv} shows that there exists $N \in \N$ such that for all $n \geq N$ for $\xi > 0$ with probability $1 - e^{-a\xi}$
\[
    \Big \| {\big( \CovXempreg \big)}^{-1} -  {\big( \CovXtheoreg \big)}^{-1} \Big \|_{\HSHiX}  \leq  \boundCovXtheoempreginv
\]
for $\boundCovXtheoempreginv$ as defined in Lemma. Therefore there exists $N \in \N$ such that for all $n \geq N$ for $\xi > 0$ with probability $1 - e^{-a\xi}$
\[
 \Big \|{\big( \CovXempreg\big)}^{-1} -  {\big( \CovXempreg\big)}^{-1} \CovXtheoreg  {\big( \CovXempreg\big)}^{-1}  \Big\|_{\HSHiX} \leq {\biggl(  \Big \| {\big(\evalCovXtheoreg_{\dimsubspHiX}\big)}^{-1} \dimsubspHiX -  \boundCovXtheoempreginv  \biggr)}^{2} \boundCovXtheoemp. 
\]

\end{proof}

\begin{lemma}\label{lem: bound on CovXempregreginv - CovXtheoprojtrainempreginv}
    Under Assumptions~\ref{assump: bound kernels},~\ref{assump: rank of CovXtheo},~\ref{assump: embX isnt in sev strict of HiX} and~\ref{assump: embY isnt in sev strict of HiY} there exists an $N \in \N$ such that for all $n \geq N$ and any $\xi > 0$, the event
    \[
    \Big \| {\big( \CovXempreg \big)}^{-1} -  {\big( \CovXtheoreg \big)}^{-1} \Big \|_{\HSHiX}  \leq \frac{ S\boundCovXtheoemp    }{\evalCovXtheoreg_S -  S\boundCovXtheoemp  } \Biggl( \sum_{s=1}^S \frac{2}{\eigengapCovXtheoreg{\indexsubspHiX}} + \frac{S}{\evalCovXtheoreg_S} \Biggr) := \boundCovXtheoempreginv
    \]
    occurs with probability $1 - e^{-a\xi}$,  where $\boundKX$ is defined in Assumption~\ref{assump: bound kernels} and where $\eigengapCovXtheoreg{\indexsubspHiX} = \frac{\evalCovXtheoreg_{\indexsubspHiX} - \evalCovXtheoreg_{\indexsubspHiX-1}}{2} \wedge \frac{\evalCovXtheoreg_{\indexsubspHiX+1} - \evalCovXtheoreg_{\indexsubspHiX}}{2}$.
\end{lemma}
\begin{proof}
Under Assumptions~\ref{assump: rank of CovXtheo} and~\ref{assump: embX isnt in sev strict of HiX} it follows that $\evalCovXtheoreg_1, \dots, \evalCovXtheoreg_{\dimsubspHiX}$ the $\dimsubspHiX$ largest decreasing eigenvalues of $\CovXtheoreg$ are strictly positive and simple almost surely. Let $\efunCovXtheoreg_1, \dots, \efunCovXtheoreg_{\dimsubspHiX}$ be their corresponding eigenfunctions. Under Assumption~\ref{assump: embX isnt in sev strict of HiX}, Lemma~\ref{lem: rank of CovXreg} shows that $\CovXemp$ has rank $\dimsubspHiX$ almost surely. Therefore $\evalCovXempreg_1, \dots, \evalCovXempreg_{\dimsubspHiX}$ the $\dimsubspHiX$ largest decreasing eigenvalues of $\CovXempreg$ are strictly positive almost surely. Let $\efunCovXempreg_1, \dots, \efunCovXempreg_{\dimsubspHiX}$ be their corresponding unit eigenfunctions. Then 
\begin{align*}
    \| {\big( \CovXempreg \big)}^{-1} -  {\big( \CovXtheoreg \big)}^{-1}   \|_{\HSHiX} &= \| \sum_{\indexsubspHiX=1}^\dimsubspHiX \frac{1}{\evalCovXempreg_\indexsubspHiX} {\efunCovXempreg_\indexsubspHiX} \otimes {\efunCovXempreg_\indexsubspHiX} - \frac{1}{\evalCovXtheoreg_{\indexsubspHiX}} \efunCovXtheoreg_{\indexsubspHiX} \otimes \efunCovXtheoreg_{\indexsubspHiX}  \|_{\HSHiX} \\
    &\leq \sum_{\indexsubspHiX=1}^\dimsubspHiX \frac{1}{\evalCovXempreg_\indexsubspHiX} \|  {\efunCovXempreg_\indexsubspHiX} \otimes {\efunCovXempreg_\indexsubspHiX} - \efunCovXtheoreg_{\indexsubspHiX} \otimes \efunCovXtheoreg_{\indexsubspHiX} 
    \|_{\HSHiX} \\ 
    &+  \sum_{\indexsubspHiX=1}^\dimsubspHiX |\frac{1}{\evalCovXempreg_\indexsubspHiX} - \frac{1}{\evalCovXtheoreg_{\indexsubspHiX}}  | \underbrace{\|  \efunCovXtheoreg_{\indexsubspHiX} \otimes \efunCovXtheoreg_{\indexsubspHiX}  \|_{\HSHiX} }_{1} \\
    &\leq\frac{1}{\evalCovXempreg_{\dimsubspHiX}} \sum_{\indexsubspHiX=1}^\dimsubspHiX  \|  {\efunCovXempreg_\indexsubspHiX} \otimes {\efunCovXempreg_\indexsubspHiX} - \efunCovXtheoreg_{\indexsubspHiX} \otimes \efunCovXtheoreg_{\indexsubspHiX}  \|_{\HSHiX}\\
    &+ \frac{1}{\evalCovXempreg_{\dimsubspHiX} \evalCovXtheoreg_{\dimsubspHiX}} \sum_{\indexsubspHiX=1}^\dimsubspHiX | {\evalCovXempreg_\indexsubspHiX} - {\evalCovXtheoreg_{\indexsubspHiX}}|.
\end{align*}
Letting $\lambda(A)$ denote the sequence of decreasing eigenvalue of $A \in \HSHiX$, the Hoffman-Wiedlandt inequality in infinite dimensional setting (as in Proof of theorem 3 in~\citep{zwald_convergence_2005}) yields that
\[
    \| \lambda(\CovXempreg) - \lambda(\CovXtheoreg) \|_{l_2} \leq \| \CovXempreg - \CovXtheoreg \|_{\HSHiX}.
\]
Therefore for all $\indexsubspHiX \leq \dimsubspHiX$
\[
 | {\evalCovXempreg_\indexsubspHiX} - {\evalCovXtheoreg_{\indexsubspHiX}} | \leq  \| \CovXempreg - \CovXtheoreg \|_{\HSHiX} \leq  \| \proj{\empsubspHiX} \|_{\HSHiX}^2 \| \CovXemp - \CovXtheo \|_{\HSHiX} \leq S \| \CovXemp - \CovXtheo \|_{\HSHiX}.
 \]
This also implies 
\[
\frac{1}{\evalCovXempreg_{\dimsubspHiX}} \leq \frac{1}{{\evalCovXtheoreg_{\dimsubspHiX}}- S \| \CovXemp - \CovXtheo \|_{\HSHiX}}.
\]
For all $\indexsubspHiX \leq \dimsubspHiX$, let $\eigengapCovXtheoreg{\indexsubspHiX} = \frac{\evalCovXtheoreg_{\indexsubspHiX} - \evalCovXtheoreg_{\indexsubspHiX-1}}{2} \wedge \frac{\evalCovXtheoreg_{\indexsubspHiX+1} - \evalCovXtheoreg_{\indexsubspHiX}}{2}$ which, as the eigen values are supposed simple, is strictly positive for all $\indexsubspHiX \leq \dimsubspHiX$. Under Assumption~\ref{assump: bound kernels} Lemma~\ref{lem: bound on  CovXemp - CovXtheo} shows that for $\xi > 0$, with probability $1 - e^{-a\xi}$ there exists some $N \in \N$ such that for all $n \geq N$ and all $\indexsubspHiX \leq \dimsubspHiX$
\[
\| \CovXempreg - \CovXtheoreg \|_{\HSHiX} \leq \| \proj{\empsubspHiX} \|_{\HSHiX}^2 \| \CovXemp - \CovXtheo \|_{\HSHiX} \leq S \boundCovXtheoemp \leq \frac{\eigengapCovXtheoreg{\indexsubspHiX}}{2}
\]
for $\boundCovXtheoemp$ as defined in Lemma. Therefore using results from operator perturbations theory (Theorem 2 from\citep{zwald_convergence_2005}), Lemma 5.2 from\citep{koltchinskii_random_2000}, for all $\indexsubspHiX \leq \dimsubspHiX$
\[
\|   \efunCovXempreg_{\indexsubspHiX} \otimes \efunCovXempreg_{\indexsubspHiX} - \efunCovXtheoreg_{\indexsubspHiX} \otimes \efunCovXtheoreg_{\indexsubspHiX} \|_{\HSHiX} \leq \frac{2 \| \CovXempreg - \CovXtheoreg \|_{\HSHiX}   }{\eigengapCovXtheoreg{\indexsubspHiX}} \leq \frac{2 S\| \CovXemp - \CovXtheo \|_{\HSHiX}     }{\eigengapCovXtheoreg{\indexsubspHiX}}
\]
and hence
\[
\| {\big( \CovXempreg \big)}^{-1} - {\big( \CovXtheoreg \big)}^{-1}\|_{\HSHiX} \leq \frac{S \| \CovXemp - \CovXtheo \|_{\HSHiX}    }{\evalCovXtheoreg_{\indexsubspHiX} -  S\| \CovXemp - \CovXtheo    \|_{\HSHiX}  } \Biggl( \sum_{s=1}^S \frac{2}{\eigengapCovXtheoreg{\indexsubspHiX}} + \frac{S}{\evalCovXtheoreg_S} \Biggr).
\]
Therefore, using Lemma~\ref{lem: bound on CovXemp - CovXtheo}, there exists some $N \in \N$ such that for all $n \geq N$ and any $\xi >0$, with probability $1 - e^{- a\xi}$
\[
\| {\big( \CovXempreg \big)}^{-1} - {\big( \CovXtheoreg \big)}^{-1}\|_{\HSHiX} \leq \frac{ S\boundCovXtheoemp    }{\evalCovXtheoreg_S -  S\boundCovXtheoemp  } \Biggl( \sum_{s=1}^S \frac{2}{\eigengapCovXtheoreg{\indexsubspHiX}} + \frac{S}{\evalCovXtheoreg_S} \Biggr).
\]
\end{proof}

\begin{lemma}\label{lem: bound on  CovXemp - CovXtheo}
Under Assumption~\ref{assump: bound kernels}, for $\xi > 0$ with probability $1 - e^{-a\xi}$
\[
{\| \CovXemp - \CovXtheo \|}_{\HSHiX} \leq \frac{\boundKX}{\sqrt{n}} \Big( 3\sqrt{2 \xi}+ \sqrt{21} \Big)  := \boundCovXtheoemp.
\]
for $\boundKX$ as defined in Assumption~\ref{assump: bound kernels}.
\end{lemma}
\begin{proof}
Let the function $f$ be defined as
\[
f : \big( X_1, \dots, X_n \big) \longrightarrow \biggl \| \frac{1}{n} \sum_{i=1}^n {\big( \centmat{n} \embX(\Xbf) \big)}_i \otimes {\big( \centmat{n} \embX(\Xbf) \big)}_i - \CovXtheo \biggr \|_{\HSHiX}.
\]
Let $\centmatT{n} = \mathcal{I}_n - \centmat{n} \in \matnR$. Then 
\begin{align*}
    f : \big( X_1, \dots, X_n \big) &= \| \frac{1}{n} \sum_{i=1}^n {\big( \centmat{n} \embX(\Xbf) \big)}_i \otimes {\big( \centmat{n} \embX(\Xbf) \big)}_i - \CovXtheo \|_{\HSHiX}  \\
    &= \| \frac{1}{n} \sum_{i=1}^n {\big( \centmat{n} \embX(\Xbf) \big)}_i \otimes  \embX(X_i) - \CovXtheo \|_{\HSHiX}  \\
    &= \| \frac{1}{n} \sum_{i=1}^n {\big( (\mathcal{I}_n - \centmatT{n}) \embX(\Xbf) \big)}_i \otimes  \embX(X_i) - \CovXtheo \|_{\HSHiX}  \\
    &=\| \frac{1}{n} \sum_{i=1}^n {\big( \embX(\Xbf) \big)}_i \otimes {\big( \embX(\Xbf) \big)}_i - \frac{1}{n} \sum_{i=1}^n {\big( \centmatT{n} \embX(\Xbf) \big)}_i \otimes {\big( \embX(\Xbf) \big)}_i -  \CovXtheo \|_{\HSHiX}.
\end{align*}
Let $\textbf{X} = \big( X_1, \dots, X_i, \dots X_n \big)$ and $\widetilde{\textbf{X}} = \big( X_1, \dots, X_{i'}, \dots X_n \big)$, two vectors that are the same except for element $i$. Then using the reverse triangle inequality and under Assumption~\ref{assump: bound kernels}
\begin{align*}
    | f(\textbf{X}) - f(\widetilde{\textbf{X}}) | &\leq \biggl  \| \frac{1}{n} \sum_{i=1}^n {\big( \embX(\Xbf) \big)}_i \otimes {\big( \embX(\Xbf) \big)}_i - \frac{1}{n} \sum_{i=1}^n {\big( \centmatT{n} \embX(\Xbf) \big)}_i \otimes {\big( \embX(\Xbf) \big)}_i -  \CovXtheo  \\
    &\quad - \frac{1}{n} \sum_{i=1}^n {\big( \embX(\widetilde{\Xbf}) \big)}_i \otimes {\big( \embX(\widetilde{\Xbf}) \big)}_i + \frac{1}{n} \sum_{i=1}^n {\big( \centmatT{n} \embX(\widetilde{\Xbf}) \big)}_i \otimes {\big( \embX(\widetilde{\Xbf}) \big)}_i +  \CovXtheo \biggr  \|_{\HSHiX}  \\
    &\leq \frac{1}{n}\| \embX(X_i) \otimes \embX(X_i) - \embX(X_{i'}) \otimes \embX(X_{i'}) \|_{\HSHiX}\\
    &\quad + \| \frac{1}{n} \sum_{i=1}^n {\big( \centmatT{n} \embX(\widetilde{\Xbf}) \big)}_i \otimes {\big( \embX(\widetilde{\Xbf}) \big)}_i - \frac{1}{n} \sum_{i=1}^n {\big( \centmatT{n} \embX(\Xbf) \big)}_i \otimes {\big( \embX(\Xbf) \big)}_i \|_{\HSHiX} \\
    &\leq \frac{1}{n} \biggl( \| \embX(X_i) \|_{\HiX}^2 +  \| \embX(X_{i'}) \|_{\HiX}^2  \biggr) +  \frac{4 \boundKX}{n}  \\
    &\leq \frac{2 \boundKX}{n} +  \frac{4 \boundKX}{n}  \\
    &\leq  \frac{6 \boundKX}{n}. 
\end{align*}
Here have used that
\begin{align*}
    &\quad \Big \| \frac{1}{n} \sum_{i=1}^n {\big( \centmatT{n} \embX(\widetilde{\Xbf}) \big)}_i \otimes {\big( \embX(\widetilde{\Xbf}) \big)}_i - \frac{1}{n} \sum_{i=1}^n {\big( \centmatT{n} \embX(\Xbf) \big)}_i \otimes {\big( \embX(\Xbf) \big)}_i \Big \|_{\HSHiX} \\
    &= \Big \|\frac{1}{n} \sum_{i=1, i \neq i'}^n {\Big( \centmatT{n} \big( \embX(\widetilde{\Xbf}) - \embX(\Xbf) \big) \Big)}_i \otimes \embX(X_i)  \\
    &+ \frac{1}{n}{\big( \centmatT{n} \embX(\widetilde{\Xbf}) \big)}_{i'} \otimes \embX(\widetilde{X}_{i'}) - {\frac{1}{n}\big( \centmatT{n} \embX(\Xbf) \big)}_{i'} \otimes \embX(X_{i'}) \Big \|_{\HSHiX} \\
    &= \Big \|\frac{1}{n} \sum_{i=1, i \neq i'}^n {\Big( \centmatT{n} \big( \embX(\widetilde{\Xbf}) - \embX(\Xbf) \big) \Big)}_i \otimes \embX(X_i)  \\
    &+ \frac{1}{n}{\big( \centmatT{n} \embX(\widetilde{\Xbf}) \big)}_{i'} \otimes \embX(\widetilde{X}_{i'}) - {\frac{1}{n}\big( \centmatT{n} \embX(\Xbf) \big)}_{i'} \otimes \embX(X_{i'}) \\
    &+ \frac{1}{n}{\big( \centmatT{n} \embX(\widetilde{\Xbf}) \big)}_{i'} \otimes \embX(X_{i'}) - \frac{1}{n}{\big( \centmatT{n} \embX(\widetilde{\Xbf}) \big)}_{i'} \otimes \embX(X_{i'})\Big \|_{\HSHiX} \\
    &= \Big \|\frac{1}{n} \sum_{i=1}^n {\Big( \centmatT{n} \big(  \embX(\widetilde{\Xbf}) - \embX(\Xbf) \big) \Big)}_i \otimes \embX(X_i) +  \frac{1}{n} {\big( \centmatT{n} \embX( \widetilde{\Xbf} ) \big)}_{i'} \otimes \big( \embX(\widetilde{X}_{i'}) - \embX(X_{i'})  \big) \Big \|_{\HSHiX} \\
    &\leq \Big \|\frac{1}{n} \sum_{i=1}^n {(\centmatT{n})}_{i i'} \big( \embX(\widetilde{X}_{i'}) - \embX(X_{i'})  \big) \otimes \embX(X_i)  \Big \|_{\HSHiX} \\
    &+ \frac{1}{n} \Big \|  {\big( \centmatT{n} \embX( \widetilde{\Xbf} ) \big)}_{i'} \otimes \big( \embX(X_{i'}) - \embX(\widetilde{X}_{i'}) \big) \Big \|_{\HSHiX} \\
    &\leq \Big \|\frac{1}{n} \big(\embX(\widetilde{X}_{i'}) - \embX(X_{i'}) \big) \otimes {\big( \centmatT{n} \embX(\Xbf) \big)}_{i'}  \Big \|_{\HSHiX} \\
    &+ \frac{1}{n} \Big \|  {\big( \centmatT{n} \embX( \widetilde{\Xbf} ) \big)}_{i'} \otimes \big( \embX(X_{i'}) - \embX(\widetilde{X}_{i'}) \big) \Big \|_{\HSHiX} \\
    &\leq  \frac{1}{n} \|  {\big( \centmatT{n} \embX(\Xbf) \big)}_{i'}  \|_{\HiX} \Big( \| \embX(\widetilde{X}_{i'}) \|_{\HiX} +  \| \embX(X_{i'}) \|_{\HiX} \Big) \\
    &+ \frac{1}{n} \|  {\big( \centmatT{n} \embX( \widetilde{\Xbf} ) \big)}_{i'} \|_{\HiX} \Big( \| \embX(X_{i'}) \|_{\HiX} +  \| \embX(\widetilde{X}_{i'}) \|_{\HiX}  \Big)  \\
    &\leq \frac{2 \sqrt{\boundKX}}{n} \Big( \|  {\big( \centmatT{n} \embX(\Xbf) \big)}_{i'}  \|_{\HiX} + \|  {\big( \centmatT{n} \embX( \widetilde{\Xbf} ) \big)}_{i'} \|_{\HiX} \Big) \\
    &\leq \frac{4 \boundKX}{n}
\end{align*}
and that for all $i \in \{1, \dots n \}$, $ \| {\big( \centmatT{n} \embX(\Xbf) \big)}_{i} \|_{\HiX} = \| \frac{1}{n} \sum_{j=1}^n \embX(X_j) \|_{\HiX} < \sqrt{\boundKX}$. Applying McDiarmid Inequality~\citep{mcdiarmid_method_1989}, then for $\xi >0$ with probability $1 - e^{-a\xi}$
\begin{align*}
\| \CovXemp - \CovXtheo \|_{\HSHiX} - \E \Big[ \| \CovXemp - \CovXtheo \|_{\HSHiX} \Big] &\leq {\biggl( \frac{\xi}{2}  n {\Big(\frac{6 \boundKX}{n}  \Big)}^2 \biggr)}^{\frac{1}{2}} \\
&= \frac{3\sqrt{2 \xi} \boundKX}{ \sqrt{n}}. 
\end{align*}
Under Assumption~\ref{assump: bound kernels}, Lemma~\ref{lem: bound on expectation norm of CovXemp - CovXtheo} gives that 
\[
\E \Big[ \| \CovXemp - \CovXtheo \|_{\HSHiX} \Big] \leq \frac{ \sqrt{21} \boundKX}{\sqrt{n}} 
\]
therefore for $\xi > 0$, with probability  $1 - e^{-a\xi}$
\[
\| \CovXemp - \CovXtheo \|_{\HSHiX} \leq \frac{\boundKX}{\sqrt{n}} \Big( 3\sqrt{2 \xi}+ \sqrt{21} \Big) .
\]
\end{proof}

\begin{lemma}\label{lem: bound on expectation norm of CovXemp - CovXtheo}
Under Assumption~\ref{assump: bound kernels}
\[
    \E \Big[ \| \CovXemp - \CovXtheo \|_{\HSHiX} \Big] \leq \frac{\sqrt{21} \boundKX}{\sqrt{n}}
\]
where $\boundKX$ is as defined in Assumption.
\end{lemma}
\begin{proof}
As
\begin{align*}
    \CovXemp &= \frac{1}{n}  \sum_{i=1}^n {\big( \centmat{n} \embX(\Xbf) \big)}_i \otimes  {\big( \centmat{n} \embX(\Xbf) \big)}_i \\
     &= \frac{1}{n}  \sum_{j=1}^n \embX (X_j) \otimes  {\big( \centmat{n}  \embX(\Xbf) \big)}_j  
\end{align*}
then under Assumption~\ref{assump: bound kernels} using the bounds in Corollary~\ref{cor: bound on centmat emb} and Lemma~\ref{lem: Expectation bound CovXtheo - CovXemp, i not j} 
\begin{align*}
    \E \Big[ \| \CovXemp \|_{\HSHiX}^2 \Big] &= \E \biggl[ \frac{1}{n^2} \sum_{i=1}^n \sum_{j=1}^n \Bigl \langle \embX (X_i) \otimes  {\big( \centmat{n} \embX(\Xbf) \big)}_i , \embX (X_j) \otimes  {\big( \centmat{n}  \embX(\Xbf) \big)}_j \Bigr \rangle_{\HSHiX} \biggr ] \\
    &\leq   \frac{1}{n^2} \sum_{i=1}^n  \E \biggl[  \Bigl \langle \embX (X_i) \otimes  {\big( \centmat{n} \embX(\Xbf) \big)}_i , \embX (X_i) \otimes  {\big( \centmat{n} \embX(\Xbf) \big)}_i \Bigr \rangle_{\HSHiX}  \biggr ]\\
    &+ \frac{1}{n^2} \sum_{i=1}^n \sum_{j=1, j\neq i}^n \E \biggl[  \Bigl \langle \embX (X_i) \otimes  {\big( \centmat{n} \embX(\Xbf) \big)}_i , \embX (X_j) \otimes  {\big( \centmat{n}  \embX(\Xbf) \big)}_j \Bigr \rangle_{\HSHiX}  \biggr ] \\
    &\leq \frac{1}{n^2} \sum_{i=1}^n  4 \boundKX^2  + \frac{17 \boundKX^2}{n} +  \frac{{(n-1)}^3}{n^3}  \| \CovXtheo \|^2_{\HSHiX} \\
    &\leq \frac{21}{n} \boundKX^2  +\frac{{(n-1)}^3}{n^3}  \| \CovXtheo  \|^2_{\HSHiX} \\.
\end{align*}
Using Jensen's inequality
\begin{align*}
    &\E \Big[ \| \CovXemp - \CovXtheo \|_{\HSHiX} \Big]\\
    &\leq {\biggl( \E \Big[ \| \CovXemp - \CovXtheo \|_{\HSHiX}^2 \Big] \biggl)}^{\frac{1}{2}}  \\
    &\leq {\biggl( \E \Big[ \| \CovXemp \|_{\HSHiX}^2 + \| \CovXtheo \|_{\HSHiX}^2 - 2\langle \CovXtheo, \CovXemp \rangle_{\HSHiX} \Big]\biggl)}^{\frac{1}{2}}  \\ 
    &\leq {\biggl( \E \Big[ \| \CovXemp \|_{\HSHiX}^2 \Big] + \| \CovXtheo \|_{\HSHiX}^2 - 2\langle \CovXtheo, \E \Big[\CovXemp \Big] \rangle_{\HSHiX}  \biggl)}^{\frac{1}{2}}  \\
    &\leq {\biggl( \frac{21}{n} \boundKX^2  +\frac{{(n-1)}^3}{n^3}  \| \CovXtheo  \|^2_{\HSHiX} + \| \CovXtheo  \|^2_{\HSHiX}- \frac{2(n-1)}{n} \| \CovXtheo \|_{\HSHiX}^2  \biggl)}^{\frac{1}{2}}  \\
    &\leq {\biggl( \frac{21}{n} \boundKX^2  -  \| \CovXtheo  \|^2_{\HSHiX} \frac{n^2 - 3n +1 }{n^3} \biggl)}^{\frac{1}{2}}  \\
    &\leq {\biggl( \frac{21 \boundKX^2}{n} \biggl)}^{\frac{1}{2}}  \\ 
    &\leq \frac{\sqrt{21} \boundKX}{\sqrt{n}}
\end{align*}
where the expectation of $\CovXemp$ is shown in Lemma~\ref{lem: expectation CovXemp} and using that $\frac{n^2 - 3n +1 }{n^3}$ is strictly positive for $n \geq 2$. 
\end{proof}

\begin{lemma}\label{lem: expectation CovXemp}
For $\CovXemp = \frac{1}{n} \sum_{i=1}^n {\big( \centmat{n} \embX(\Xbf) \big)}_i \otimes  {\big( \centmat{n} \embX(\Xbf) \big)}_i $
\[
\E_X \Big[ \CovXemp \Big] = \frac{n-1}{n} \CovXtheo.
\]
\end{lemma}
\begin{proof} 
\begin{align*}
\E \Big[ \CovXemp \Big] &= \E \biggl [ \frac{1}{n} \sum_{i=1}^n {\big( \centmat{n} \embX(\Xbf) \big)}_i \otimes  {\big( \centmat{n} \embX(\Xbf) \big)}_i \biggl ] \\
&= \frac{1}{n} \sum_{j=1}^n \sum_{k=1}^n {(\centmat{n})}_{jk} \E \Big[ \embX(X_j) \otimes \embX(X_j) \Big]\\
&= \frac{1}{n} \sum_{j=1}^n {(\centmat{n})}_{jj} \E \Big[ \embX(X_j) \otimes \embX(X_j) \Big] + \frac{1}{n} \sum_{j=1}^n \sum_{k=1, k\neq j}^n {(\centmat{n})}_{jk} \E \Big[ \embX(X_j) \otimes \embX(X_j) \Big] \\
&= \E \Big[ {\embX(X_1)}^{\otimes 2} \Big] \frac{1}{n} \sum_{j=1}^n \underbrace{{(\centmat{n})}_{jj}}_{1 - \frac{1}{n}} + \E {\Big[ \embX(X_1)  \Big]}^{\otimes 2}\frac{1}{n} \sum_{j=1}^n \sum_{k=1, k\neq j}^n \underbrace{{(\centmat{n})}_{jk}}_{\frac{-1}{n}}  \\
&= \E {\Big[ {\embX(X_1)}^{\otimes 2} \Big]  \frac{n-1}{n} - \E \Big[ \embX(X_1)  \Big]}^{\otimes 2}  \frac{n-1}{n} \\
&= \frac{n-1}{n}\CovXtheo
\end{align*}
\end{proof}

\begin{lemma}\label{lem: Expectation bound CovXtheo - CovXemp, i not j}
Under Assumption~\ref{assump: bound kernels}
\begin{align*}
    &\E \biggl[ \frac{1}{n^2} \sum_{i=1}^n \sum_{j=1, j\neq i}^n \Bigl \langle \embX(X_i) \otimes {\big( \centmat{n} \embX (\Xbf ) \big)}_i ,   \embX(X_j) \otimes {\big( \centmat{n} \embX (\Xbf ) \big)}_j \Bigr \rangle_{\HSHiX} \biggr]\\
    &\leq\frac{17 \boundKX^2}{n} +  \frac{{(n-1)}^3}{n^3} \| \CovXtheo \|^2_{\HSHiX}
\end{align*}
where $\boundKX^2$ is as defined in Assumption. 
\end{lemma}
\begin{proof}
    For ease of notation let $\embX_j$ to denote $\embX(X_j)$. Note that for any $i,j,l,k \in \{1, \dots, n\}$ under Assumption~\ref{assump: bound kernels}
    \begin{align*}
        \Bigl \langle \embX_i \otimes \embX_l, \embX_j \otimes \embX_k \Bigr \rangle_{\HSHiX} &\leq \Big | \Bigl \langle \embX_i \otimes \embX_l, \embX_j \otimes \embX_k \Bigr \rangle_{\HSHiX} \Big| \\
        &\leq \Big| \langle \embX_i, \embX_k \rangle_{\HiX} \Big| \Big| \langle \embX_j, \embX_l \rangle_{\HiX} \Big | \\
        &\leq \boundKX^2.
    \end{align*}
    Then, using that ${(\centmat{n})}_{ij} = \frac{n-1}{n}$ for $i = j$ and ${(\centmat{n})}_{ij} = \frac{-1}{n}$ otherwise, it holds that
    \begin{align*}
        &\frac{1}{n^2} \sum_{i=1}^n \sum_{j=1, j\neq i}^n \Bigl \langle \embX(X_i) \otimes {\big( \centmat{n} \embX (\Xbf ) \big)}_i ,   \embX(X_j) \otimes {\big( \centmat{n} \embX (\Xbf ) \big)}_j \Bigr \rangle_{\HSHiX} \\
        &= \frac{1}{n^2} \sum_{i=1}^n \sum_{j=1, j\neq i}^n {(\centmat{n})}_{ii} {(\centmat{n})}_{jj} \langle \embX_i \otimes \embX_i, \embX_j \otimes \embX_j \rangle_{\HSHiX} +  {(\centmat{n})}_{ij} {(\centmat{n})}_{ji} \langle \embX_i \otimes \embX_j, \embX_j \otimes \embX_i \rangle_{\HSHiX} \\
        &+ {(\centmat{n})}_{ii} {(\centmat{n})}_{ji} \langle \embX_i \otimes \embX_i, \embX_j \otimes \embX_i \rangle_{\HSHiX} + {(\centmat{n})}_{ij} {(\centmat{n})}_{jj} \langle \embX_i \otimes \embX_j , \embX_j \otimes \embX_j \rangle_{\HSHiX} \\
        &+ \frac{1}{n^2}     \sum_{i=1}^n \sum_{j=1, j\neq i}^n \sum_{k=1, k\neq j,i}^n {(\centmat{n})}_{ii}{(\centmat{n})}_{jk} \langle \embX_i \otimes \embX_i , \embX_j \otimes \embX_k \rangle_{\HSHiX} \\
        &+ {(\centmat{n})}_{ij}{(\centmat{n})}_{jk} \langle \embX_i \otimes \embX_j, \embX_j \otimes \embX_k \rangle_{\HSHiX} + {(\centmat{n})}_{ik}{(\centmat{n})}_{ji} \langle \embX_i \otimes \embX_k, \embX_j \otimes \embX_i \rangle_{\HSHiX} \\
        &+ {(\centmat{n})}_{ik}{(\centmat{n})}_{jj} \langle \embX_i \otimes \embX_k, \embX_j \otimes \embX_j \rangle_{\HSHiX} + {(\centmat{n})}_{ik}{(\centmat{n})}_{jk} \langle \embX_i \otimes \embX_k, \embX_j \otimes \embX_k \rangle_{\HSHiX} \\
        &+ \frac{1}{n^2}     \sum_{i=1}^n \sum_{j=1, j\neq i}^n \sum_{k=1, k\neq j,i}^n \sum_{l=1, l \neq k,j,i}^n  {(\centmat{n})}_{ik}{(\centmat{n})}_{jl} \langle \embX_i \otimes \embX_k, \embX_j \otimes \embX_l \rangle_{\HSHiX} \\
        &\leq \frac{{(n-1)}^2}{n^4} \sum_{i=1}^n \sum_{j \neq i}^n \langle \embX_i \otimes \embX_i, \embX_j \otimes \embX_j \rangle_{\HSHiX} + \frac{1}{n^4} \sum_{i=1}^n \sum_{j \neq i}^n \langle \embX_i \otimes \embX_j, \embX_j \otimes \embX_i \rangle_{\HSHiX} \\
        &- \frac{(n-1)}{n^4} \sum_{i=1}^n \sum_{j \neq i}^n \langle \embX_i \otimes \embX_i, \embX_j \otimes \embX_i \rangle_{\HSHiX} - \frac{(n-1)}{n^4} \sum_{i=1}^n \sum_{j \neq i}^n \langle \embX_i \otimes \embX_j, \embX_j \otimes \embX_j \rangle_{\HSHiX}\\ 
        &- \frac{(n-1)}{n^4} \sum_{i=1}^n \sum_{j \neq i}^n\sum_{k=1, k\neq j,i}^n \langle \embX_i \otimes \embX_i, \embX_j \otimes \embX_k \rangle_{\HSHiX}  + \frac{1}{n^4} \sum_{i=1}^n \sum_{j \neq i}^n\sum_{k=1, k\neq j,i}^n \langle \embX_i \otimes \embX_j, \embX_j \otimes \embX_k \rangle_{\HSHiX}  \\   
        &+ \frac{1}{n^4} \sum_{i=1}^n \sum_{j \neq i}^n\sum_{k=1, k\neq j,i}^n \langle \embX_i \otimes \embX_k, \embX_j \otimes \embX_i \rangle_{\HSHiX}\\
        &- \frac{(n-1)}{n^4} \sum_{i=1}^n \sum_{j \neq i}^n\sum_{k=1, k\neq j,i}^n \langle \embX_i \otimes \embX_k, \embX_j \otimes \embX_j \rangle_{\HSHiX} \\
        &+ \frac{1}{n^4} \sum_{i=1}^n \sum_{j \neq i}^n\sum_{k=1, k\neq j,i}^n  \langle \embX_i \otimes \embX_k, \embX_j \otimes \embX_k \rangle_{\HSHiX}\\
        &+ \frac{1}{n^4} \sum_{i=1}^n \sum_{j \neq i}^n\sum_{k=1, k\neq j,i}^n\sum_{l=1, l \neq k,j,i}^n  \langle \embX_i \otimes \embX_k, \embX_j \otimes \embX_l \rangle_{\HSHiX} \\ 
        &\leq \frac{{(n-1)}^2}{n^4} \sum_{i=1}^n \sum_{j \neq i}^n \langle \embX_i \otimes \embX_i, \embX_j \otimes \embX_j \rangle_{\HSHiX} + \frac{1}{n^4} \sum_{i=1}^n \sum_{j \neq i}^n \boundKX^2 + \frac{2(n-1)}{n^4} \sum_{i=1}^n \sum_{j \neq i}^n \boundKX^2 \\
        &- \frac{2(n-1)}{n^4} \sum_{i=1}^n \sum_{j \neq i}^n\sum_{k=1, k\neq j,i}^n \langle \embX_i \otimes \embX_i, \embX_j \otimes \embX_k \rangle_{\HSHiX} + \frac{3}{n^4} \sum_{i=1}^n \sum_{j \neq i}^n\sum_{k=1, k\neq j,i}^n \boundKX^2 \\
        &+  \frac{1}{n^4} \sum_{i=1}^n \sum_{j \neq i}^n\sum_{k=1, k\neq j,i}^n \sum_{l=1, l\neq i,j,k}^n \langle \embX_i \otimes \embX_k, \embX_j \otimes \embX_l \rangle_{\HSHiX} \\ 
        &\leq \frac{(n-1)(5n-7)}{n^3}\boundKX^2 + \frac{{(n-1)}^2}{n^4} \sum_{i=1}^n \sum_{j \neq i}^n \langle \embX_i \otimes \embX_i, \embX_j \otimes \embX_j \rangle_{\HSHiX} \\
        &- \frac{2(n-1)}{n^4} \sum_{i=1}^n \sum_{j \neq i}^n\sum_{k=1, k\neq j,i}^n \langle \embX_i \otimes \embX_i, \embX_j \otimes \embX_k \rangle_{\HSHiX} \\
        &+ \frac{1}{n^4} \sum_{i=1}^n \sum_{j \neq i}^n\sum_{k=1, k\neq j,i}^n \sum_{l=1, l\neq i,j,k}^n \langle \embX_i \otimes \embX_k, \embX_j \otimes \embX_l \rangle_{\HSHiX} \\ 
    \end{align*}
    Therefore taking the expectation
    \begin{align*}
        &\E \biggl [ \frac{1}{n^2} \sum_{i=1}^n \sum_{j=1, j\neq i}^n \Bigl \langle \embX(X_i) \otimes {\big( \centmat{n} \embX (\Xbf ) \big)}_i ,   \embX(X_j) \otimes {\big( \centmat{n} \embX (\Xbf ) \big)}_j \Bigr \rangle_{\HSHiX} \biggr ] \\
        &\leq \frac{(n-1)(5n-7)}{n^3} \boundKX^2 + \frac{n{(n-1)}^3}{n^4} \underbrace{\Bigl \langle \E [\embX_1^{\otimes 2} ],  \E [\embX_1^{\otimes 2} ] \Bigr \rangle_{\HSHiX}}_{: = A} \\
        &- \frac{2n{(n-1)}^2(n-2)}{n^4} \underbrace{\Bigl \langle  \E [\embX_1^{\otimes 2} ],  \meanembX^{\otimes 2} \Bigr \rangle_{\HSHiX}}_{: = B}   + \frac{n(n-1)(n-2)(n-3)}{n^4} \underbrace{\Bigl \langle  \meanembX^{\otimes 2},  \meanembX^{\otimes 2} \Bigr \rangle_{\HSHiX}}_{:= C} \\
        &\leq \frac{5 \boundKX^2}{n} + \frac{(n-1)}{n^3} \biggl( A{(n-1)}^2 - 2B(n-1)(n-2) + C(n-2)(n-3) \biggr) \\
        &\leq \frac{5 \boundKX^2}{n} + \frac{(n-1)}{n^3} \biggl( n^2  \Big( A - 2B + C \Big) + n \Big( -2A + 6B - 5C \Big) + \Big(A - 4B + 6C \Big) \biggr) \\
        &\leq \frac{5 \boundKX^2}{n} + \frac{(n-1)}{n} \Big( A - 2B + C \Big) -2 \frac{(n-1)}{n^2} \Big( A  - 2B  + C \Big)  + \frac{(n-1)}{n^2} \Big( 2B - 3C \Big) \\
        &+ \frac{(n-1)}{n^3} \Big( A - 2B + C \Big) + \frac{(n-1)}{n^3} \Big( -2B + 5C \Big) \\
        &\leq \frac{5 \boundKX^2}{n} + \| \CovXtheo \|^2_{\HSHiX} \frac{(n-1)}{n^3} \Big( n^2 -2n + 1 \Big) + \frac{(n-1)}{n^2} 5 \boundKX^2 + \frac{(n-1)}{n^3} 7 \boundKX^2 \\
        &\leq \frac{17 \boundKX^2}{n} +  \frac{{(n-1)}^3}{n^3} \| \CovXtheo \|^2_{\HSHiX}.
    \end{align*}
    Here, have used that
    \begin{align*}
        A - 2B +C &= \| \E [\embX_1 \otimes \embX_1 ] \|^2_{\HSHiX} - 2 \langle \E [\embX_1 \otimes \embX_1 ],\meanembX \otimes \meanembX \rangle_{\HSHiX} + \| \meanembX \otimes \meanembX \|^2_{\HSHiX} \\
        &= \| \E [\embX_1 \otimes \embX_1 ] - \meanembX \otimes \meanembX \|^2_{\HSHiX} \\
        &= \| \CovXtheo \|^2_{\HSHiX} \\
        B &= \Bigl \langle  \E [\embX_1 \otimes \embX_1 ],  \meanembX \otimes \meanembX\Bigr \rangle_{\HSHiX} \\
        &\leq \boundKX^2  \\
        C &= \Bigl \langle  \meanembX \otimes \meanembX, \meanembX \otimes \meanembX \Bigr \rangle_{\HSHiX} \\
        &\leq \boundKX^2.
    \end{align*}
\end{proof}

\newpage

\section{Computing Hilbert Schmidt Trace using the `kernel trick'}\label{appendix: kernel trick}

The test statistic $\TstatnormHSIC$ is defined taking the trace of Hilbert Schmidt Operators. Proposition~\ref{prop: kernel trick on test stat} shows an equivalent construction which allows the statistic to be computed explicitly from the kernel functions $\kerY, \kerX$ and observations $\Ybf, \Xbf$ and $\YbfTrain, \XbfTrain$. This result uses the `kernel trick' that follows from Aronszajn theorem~\citep{aronszajn50reproducing}, that for all $y, y' \in \suppY$ and $x, x' \in \suppX$
\[
  \kerY(y, y') = \langle \embY (y), \embY (y') \rangle_{\HiY} \quad \text{and} \quad  \kerX(x, x') = \langle \embX (x), \embX (x') \rangle_{\HiX}.
\]

As introduced in Section~\ref{sec: independence testing}, to ensure a well calibrated test we estimate $\empsubspHiX$ using  ${(\widetilde{Y}_i,\widetilde{X}_i)}_{i \in \{1, \dots, \ntrain\}}$ be $\ntrain$ paired i.i.d observations of the same variables $Y$ and $X$. Let
\[ 
    \CovYXempTrain := \ntrain^{-1} \sum_{i=1}^n {\big( \centmat{n}\embY(\YbfTrain) \big)}_i \otimes {\big( \centmat{n}\embX(\XbfTrain) \big)}_i \in \HSHiXHiY.
\]
an estimator of $\CovYXtheo$ where $\embX(\XbfTrain) = {\big( \embX(\widetilde{X}_1), \dots \embX(\widetilde{X}_{\ntrain}) \big)}' \in \HiX^{\ntrain}$ and $\embY(\YbfTrain) = {\big( \embY(\widetilde{Y}_1) , \dots, \embY(\widetilde{Y}_{\ntrain}) \big)}' \in \HiY^{\ntrain}$. We define
\[
\empsubspHiX := \spans{\efunCovXYempTrain_1 \dots \efunCovXYempTrain_{\dimsubspHiX}}
\]
for $\efunCovXYempTrain_1 \dots \efunCovXYempTrain_{\dimsubspHiX}$ the $\dimsubspHiX$ principal eigenfunctions of ${\big( \CovYXempTrain \big)}^* \CovYXempTrain$.

\begin{proposition}\label{prop: kernel trick on test stat}
    It holds that
    \[
        \TstatnormHSIC = n \trace \Big(\predprojembY{}  {\big( {( \projembY{}- \predprojembY{})}^{\top} ( \projembY{} - \predprojembY{}) \big)}^{-1} \predprojembY{}^\top \Big)
    \]
    where $    \predprojembY{} =  \projembX{}{(\projembX{}^{\top} \projembX{})}^{-1} \projembX{}^{\top} \projembY{} \in \mathcal{M}_{n \times \dimsubspHiY}(\R)$ for $\projembY{} \in \mathcal{M}_{n \times \dimsubspHiY}(\R)$ and $\projembX{} \in \mathcal{M}_{n \times \dimsubspHiX}(\R)$ 
    such that $\projembY{} = \centmat{n} \gramYtesttest \centmat{n} \coeffbasisempsubspHiY{}$ and $\projembX{} = \centmat{n} \gramXtesttrain \centmat{\ntrain} \coeffbasisempsubspHiX{}$. The columns of the matrices $\coeffbasisempsubspHiY{} \in \mathcal{M}_{n \times \dimsubspHiY}(\R)$ and $\coeffbasisempsubspHiX{} \in \mathcal{M}_{\ntrain \times \dimsubspHiX}(\R)$ are the 
    principal $\dimsubspHiY$ and $\dimsubspHiX$ eigenvectors of the matrices $n^{-1} \centmat{n} \big( \mathcal{I}_{n} - \Pproj \big) \gramYtesttest \big( \mathcal{I}_{n} - \Pproj \big) \centmat{n}$ and $\ntrain^{-2} \centmat{\ntrain} \gramXtraintrain \centmat{\ntrain} \gramYtraintrain \centmat{\ntrain}$ respectively and $\gramYtesttest \in \mathcal{M}_{n \times n}(\R), \gramYtraintrain, \gramXtraintrain \in \mathcal{M}_{\ntrain}(\R)$ and $\gramXtesttrain \in \mathcal{M}_{n \times \ntrain}(\R)$ are the Gram matrices such that $\gramYtesttest_{ij} = \kerY(Y_i, Y_j)$, $\gramYtraintrain_{ij} = \kerY ( \widetilde{Y}_i, \widetilde{Y}_j)$, $ \gramXtraintrain_{ij} = \kerX ( \widetilde{X}_i, \widetilde{X}_j)$ and $\gramXtesttrain_{ij} = \kerX(X_i, \widetilde{X}_j)$.
\end{proposition}
\begin{proof}
    Let $\Pproj \in \matnR$ be such that ${\big( \Pproj\big)}_{ij} =  n^{-1} \Bigl \langle {\big( \CovXempreg\big)}^{-1} {  \big( \centmat{n} \embX (\Xbf) \big)}_i, {  \big( \centmat{n} \embX (\Xbf) \big)}_j \Bigr \rangle_{\HiX}$ and $P_{\empsubspHiY} \in \matnR$ be such that ${\big(P_{\empsubspHiY}  \big)}_{ij} = n^{-1} \Bigl \langle {\big(\CovEempreg \big)}^{-1} {\big( \centmat{n} \embY(\Ybf) \big)}_i, {\big( \centmat{n} \embY(\Ybf) \big)}_j \Bigr \rangle_{\HiY}$. Then it holds that 
    \begin{align*}
        \TstatnormHSIC &= n \tr \Big( {\big(\CovEempreg \big)}^{-1} \CovYXemp {\big(\CovXempreg  \big)}^{-1} {\big(\CovYXemp\big)}^* \big) \\
        &= n \biggl \langle {\big(\CovEempreg \big)}^{-1}, \CovYXemp {\big(\CovXempreg  \big)}^{-1} {\big(\CovYXemp\big)}^* \biggr \rangle_{\HSHiY} \\
        &= n^{-1} \sum_{i,j=1}^n  \biggl \langle {\big(\CovEempreg \big)}^{-1}, {  \big( \centmat{n} \embY (\Ybf) \big)}_i \otimes {  \big( \centmat{n} \embX (\Xbf) \big)}_i {\big(\CovXempreg  \big)}^{-1} {  \big( \centmat{n} \embX (\Xbf) \big)}_j \otimes {  \big( \centmat{n} \embY (\Ybf) \big)}_j \biggr \rangle_{\HSHiY} \\
        &= n^{-1} \sum_{i, j = 1} \Bigl \langle {\big( \CovXempreg\big)}^{-1} {  \big( \centmat{n} \embX (\Xbf) \big)}_i, {  \big( \centmat{n} \embX (\Xbf) \big)}_j \Bigr \rangle_{\HiX} \Bigl \langle {\big(\CovEempreg \big)}^{-1} {\big( \centmat{n} \embY(\Ybf) \big)}_i, {\big( \centmat{n} \embY(\Ybf) \big)}_j \Bigr \rangle_{\HiY} \\
        &= n \sum_{i, j = 1} {\big( \Pproj\big)}_{ij}     {\big(P_{\empsubspHiY}  \big)}_{ij} \\
        &= n \trace \big( \Pproj P_{\empsubspHiY} \big ).
    \end{align*}
    Lemma~\ref{lem: kernel trick for P_empsubspHiX} shows that $\Pproj = \projembX{}{(\projembX{}^{\top}\projembX{})}^{-1} \projembX{}^{\top}$ for $\projembX{} \in \mathcal{M}_{n \times \dimsubspHiX}(\R)$ as defined in Equation~\eqref{eq:MatrixA}. Lemma~\ref{lem: kernel trick for projembX} shows that $\projembX{} = \centmat{n} \gramXtesttrain \centmat{\ntrain} \coeffbasisempsubspHiX{}$ where the columns of the matrices $\coeffbasisempsubspHiX{} \in \mathcal{M}_{\ntrain \times \dimsubspHiX}(\R)$ are the $\dimsubspHiX$ principal eigenvectors of the matrix
    \[
    \ntrain^{-2} \centmat{\ntrain} \gramXtraintrain \centmat{\ntrain} \gramYtraintrain \centmat{\ntrain} \in \mathcal{M}_{\ntrain}(\R) 
    \]
    and $\gramXtraintrain, \gramYtraintrain \in \mathcal{M}_{\ntrain}(\R)$ and $\gramXtesttrain \in \mathcal{M}_{n \times \ntrain}(\R)$ are the Gram matrices such that $\gramXtraintrain_{ij} = \kerX ( \widetilde{X}_i, \widetilde{X}_j)$, $\gramYtraintrain_{ij} = \kerY ( \widetilde{Y}_i, \widetilde{Y}_j)$ and $\gramXtesttrain_{ij} = \kerX(X_i, \widetilde{X}_j)$. Lemma~\ref{lem: kernel trick for P_empsubspHiY} shows that
     \[
    P_{\empsubspHiY} = \projembY{}{(\projembY{}^{\top}(\mathcal{I}_n - \Pproj)\projembY{})}^{-1} \projembY{}^{\top} \in \matnR 
    \] 
    for $\projembY{} \in \mathcal{M}_{n \times \dimsubspHiY}(\R)$ such that $\projembY{it} = \langle {\big( \centmat{n} \embY(\Ybf) \big)}_i, \efunCovEemp_t \rangle_{\HiY}$. Lemma~\ref{lem: kernel trick for projembY} shows that $\projembY{} = \centmat{n} \gramYtesttest \centmat{n} \coeffbasisempsubspHiY{}$ where the columns of the matrix $\coeffbasisempsubspHiY{} \in \mathcal{M}_{n \times \dimsubspHiY}(\R)$ are the principal $\dimsubspHiX$ and $\dimsubspHiY$ eigenvectors of the matrix
    \[
    n^{-1} \centmat{n} \big( \mathcal{I}_{n} - \Pproj \big) \gramYtesttest \big( \mathcal{I}_{n} - \Pproj \big) \centmat{n} \in \matnR
    \]
    and $\gramYtesttest \in \mathcal{M}_{n \times n}(\R)$ is the Gram matrix such that $\gramYtesttest_{ij} = \kerY(Y_i, Y_j)$. Finally letting $\predprojembY{} = \Pproj \projembY{}$ and using that $\Pproj$ is an orthogonal projection matrix as shown in Lemma~\ref{lem: P orthogonal projection matrix}
    \begin{align*}
        \tr \Big( \Pproj P_{\empsubspHiY} \Big) &= \tr \Big( \Pproj P_{\empsubspHiY} \Pproj \Big) \\
        &= \tr \Big( \Pproj \projembY{}{(\projembY{}^{\top}(\mathcal{I}_n - \Pproj) (\mathcal{I}_n - \Pproj) \projembY{})}^{-1} \projembY{}^{\top} \Pproj \Big) \\
        &= \tr \Big( {(\Pproj \projembY{})}  {\big( {(\projembY{}  - \Pproj\projembY{})}^{\top} (\projembY{}  - \Pproj\projembY{}) \big)}^{-1} {(\Pproj \projembY{})}^{\top} \Big) \\
        &= \tr \Big( \predprojembY{}  {\big( {(\projembY{}  - \predprojembY{})}^{\top} (\projembY{}  - \predprojembY{}) \big)}^{-1} {\predprojembY{}}^{\top} \Big). \\
    \end{align*}
\end{proof}

\begin{lemma}\label{lem: kernel trick for P_empsubspHiX}
    The matrix $\Pproj \in \matnR$ such that
    \[
    {\big( \Pproj\big)}_{ij} =  n^{-1} \Bigl \langle {\big( \CovXempreg\big)}^{-1} {  \big( \centmat{n} \embX (\Xbf) \big)}_i, {  \big( \centmat{n} \embX (\Xbf) \big)}_j \Bigr \rangle_{\HiX}
    \]
    is such that $\Pproj = \projembX{}{(\projembX{}^{\top}\projembX{})}^{-1} \projembX{}^{\top}$ for $\projembX{} \in \mathcal{M}_{n \times \dimsubspHiX}(\R)$ such that $\projembX{is} = \langle {\big( \centmat{n} \embX ( \Xbf) \big)}_{i} , \efunCovXYempTrain_s \rangle_{\HiX}$.
\end{lemma}
\begin{proof}
    Let $\projembX{} \in \mathcal{M}_{n \times \dimsubspHiX}(\R)$ be as defined in Equation~\eqref{eq:MatrixA}. Then 
    \[
     \langle \CovXemp \efunCovXYempTrain_r, \efunCovXYempTrain_s \rangle_{\HiX} = n^{-1} \sum_{i=1}^{n} \Bigl \langle {\big( \centmat{n} \embX ( \Xbf) \big)}_{i} \otimes {\big( \centmat{n} \embX ( \Xbf) \big)}_{i} \efunCovXYempTrain_r, \efunCovXYempTrain_s \Bigr \rangle_{\HiX} = n^{-1} {\big( \projembX{}^{\top}\projembX{} \big)}_{rs}
    \]
    and so  Lemma~\ref{lem: defining inverse of operator} shows that the operator ${\big( \CovXempreg\big)}^{-1}$ can be written of the form
    \[
     {\big( \CovXempreg\big)}^{-1} = \sum_{r,s = 1}^{\dimsubspHiX} n {\big(  \projembX{}^{\top}\projembX{} \big)}^{-1}_{rs} \efunCovXYempTrain_r \otimes \efunCovXYempTrain_s.
    \]
    Therefore for all $i,j = 1, \ldots, n$ it holds that
    \begin{align*}
        {\big( \Pproj\big)}_{ij} &= n^{-1} \Bigl \langle {\big( \CovXempreg\big)}^{-1} {  \big( \centmat{n} \embX (\Xbf) \big)}_i, {  \big( \centmat{n} \embX (\Xbf) \big)}_j \Bigr \rangle_{\HiX} \\
        &= \sum_{r,s = 1}^{\dimsubspHiX} {\big(  \projembX{}^{\top}\projembX{} \big)}^{-1}_{rs} \Bigl \langle \efunCovXYempTrain_r \otimes \efunCovXYempTrain_s {  \big( \centmat{n} \embX (\Xbf) \big)}_i, {  \big( \centmat{n} \embX (\Xbf) \big)}_j \Bigr \rangle_{\HiX} \\
        &= \sum_{r,s = 1}^{\dimsubspHiX} {\big(  \projembX{}^{\top}\projembX{} \big)}^{-1}_{rs} \projembX{ir} \projembX{is} \\
        &= {\Big( \projembX{} {\big(  \projembX{}^{\top}\projembX{} \big)}^{-1} \projembX{}^{\top} \Big)}_{ij}
    \end{align*}
    and hence $\Pproj = \projembX{}{(\projembX{}^{\top}\projembX{})}^{-1} \projembX{}^{\top}$. 
\end{proof}

\begin{lemma}\label{lem: kernel trick for projembX}
    The matrix $\projembX{} \in \mathcal{M}_{n \times \dimsubspHiX}(\R)$ defined by $\projembX{is} = \langle {\big( \centmat{n} \embX ( \Xbf) \big)}_{i} , \efunCovXYempTrain_s \rangle_{\HiX}$ satisfies $\projembX{} = \centmat{n} \gramXtesttrain \centmat{\ntrain} \coeffbasisempsubspHiX{}$ where the columns of the matrices $\coeffbasisempsubspHiX{} \in \mathcal{M}_{\ntrain \times \dimsubspHiX}(\R)$ are the $\dimsubspHiX$ principal eigenvectors of the matrix
    \[
    \ntrain^{-2} \centmat{\ntrain} \gramXtraintrain \centmat{\ntrain} \gramYtraintrain \centmat{\ntrain} \in \mathcal{M}_{\ntrain}(\R) , 
    \]
    and $\gramXtraintrain, \gramYtraintrain \in \mathcal{M}_{\ntrain}(\R)$ and $\gramXtesttrain \in \mathcal{M}_{n \times \ntrain}(\R)$ are the Gram matrices such that $\gramXtraintrain_{ij} = \kerX ( \widetilde{X}_i, \widetilde{X}_j)$, $\gramYtraintrain_{ij} = \kerY ( \widetilde{Y}_i, \widetilde{Y}_j)$ and  $\gramXtesttrain_{ij} = \kerX(X_i, \widetilde{X}_j)$.
\end{lemma}
\begin{proof}
    Let $\coeffbasisempsubspHiX{} \in \mathcal{M}_{\ntrain \times \dimsubspHiX}(\R)$ be the matrix with columns that are the $\dimsubspHiX$ principal eigenvectors of the matrix
    \[
    \ntrain^{-2} \centmat{\ntrain} \gramXtraintrain \centmat{\ntrain} \gramYtraintrain \centmat{\ntrain} \in \mathcal{M}_{\ntrain}(\R) 
    \]
    where $\gramXtraintrain \in \mathcal{M}_{\ntrain}(\R)$ and $\gramYtraintrain \in \mathcal{M}_{\ntrain}(\R)$ are the Gram matrices such that $\gramXtraintrain_{ij} = \kerX ( \widetilde{X}_i, \widetilde{X}_j)$ and $\gramYtraintrain_{ij} = \kerY ( \widetilde{Y}_i, \widetilde{Y}_j)$ and $\evalCovXYempTrain_1, \dots \evalCovXYempTrain_{\dimsubspHiX}$ the decreasing eigenvalues corresponding to each column. Let $f_s \in \HiX$ be such that
    \[
    f_s = \sum_{i=1}^{\ntrain} \coeffbasisempsubspHiX{is} {\big( \centmat{\ntrain} \embX ( \XbfTrain) \big)}_{i}.
    \]
    Then
    \begin{align*}
        &\CovXYempTrain \CovYXempTrain f_s \\
        &= n^{-2} \sum_{i,j,k = 1}^{\ntrain}   \coeffbasisempsubspHiX{ks}  {\big( \centmat{\ntrain} \embX ( \XbfTrain) \big)}_{i} \otimes {\big( \centmat{\ntrain} \embY ( \YbfTrain) \big)}_{i} {\big( \centmat{\ntrain} \embY ( \YbfTrain) \big)}_{j} \otimes {\big( \centmat{\ntrain} \embX ( \XbfTrain) \big)}_{j} {\big( \centmat{\ntrain} \embX ( \XbfTrain) \big)}_{k} \\
        &= n^{-2} \sum_{i,j,k = 1}^{\ntrain} \coeffbasisempsubspHiX{ks} \Bigl \langle  {\big( \centmat{\ntrain} \embX ( \XbfTrain) \big)}_{k}, {\big( \centmat{\ntrain} \embX ( \XbfTrain) \big)}_{j} \Bigr \rangle_{\HiX} \Bigl \langle {\big( \centmat{\ntrain} \embY ( \YbfTrain) \big)}_{j} , {\big( \centmat{\ntrain} \embY ( \YbfTrain) \big)}_{i} \Bigr \rangle_{\HiY} {\big( \centmat{\ntrain} \embX ( \XbfTrain) \big)}_{i} \\
        &=  \ntrain^{-2}   \sum_{i,j,k = 1}^{\ntrain}  \coeffbasisempsubspHiX{ks} { \big( \centmat{\ntrain} \gramXtraintrain \centmat{\ntrain} \big)}_{kj} {  \big(  \centmat{\ntrain}\gramYtraintrain \centmat{\ntrain} \big)}_{ij} {\big( \centmat{\ntrain} \embX ( \XbfTrain) \big)}_{i} \\
         &=   \sum_{i}^{\ntrain} { \big(   \ntrain^{-2} \centmat{\ntrain} \gramXtraintrain \centmat{\ntrain} \gramYtraintrain \centmat{\ntrain}   \coeffbasisempsubspHiX{} \big) }_{is} {\big( \centmat{\ntrain} \embX ( \XbfTrain) \big)}_{i} \\
         &= \sum_{i}^{\ntrain}  \evalCovXYempTrain_s \coeffbasisempsubspHiX{is}  {\big( \centmat{\ntrain} \embX ( \XbfTrain) \big)}_{i} \\
         &= \evalCovXYempTrain_s f_s. 
    \end{align*} 
    Therefore $f_s$ is the eigenfunction of $\CovXYempTrain \CovYXempTrain$ corresponding to eigenvalue $\evalCovXYempTrain_s$ and hence for all $s \in \{1, \dots \dimsubspHiX\}$
    \[
    \efunCovXYempTrain_s  =     \sum_{i=1}^{\ntrain} \coeffbasisempsubspHiX{is} {\big( \centmat{\ntrain} \embX ( \XbfTrain) \big)}_{i}.
    \]
    Finally then
    \begin{align*}
         \projembX{is} &= \langle {\big( \centmat{n} \embX ( \Xbf) \big)}_{i} , \efunCovXYempTrain_s \rangle_{\HiX} \\
         &= \sum_{j=1}^{\ntrain} \coeffbasisempsubspHiX{js} \langle {\big( \centmat{n} \embX ( \Xbf) \big)}_{i} ,{\big( \centmat{\ntrain} \embX ( \XbfTrain) \big)}_{j} \rangle_{\HiX} \\
         &= \sum_{j=1}^{\ntrain} \coeffbasisempsubspHiX{js} {\big(\centmat{n}  \gramXtesttrain \centmat{\ntrain} \big)}_{ij} \\
         &= {\big( \centmat{n}  \gramXtesttrain \centmat{\ntrain} \coeffbasisempsubspHiX{} \big)}_{is}
    \end{align*}
    and so $\projembX{} = \centmat{n} \gramXtesttrain \centmat{\ntrain} \coeffbasisempsubspHiX{}$ where $\gramXtesttrain \in \mathcal{M}_{n \times \ntrain}(\R)$ are the Gram matrices such that $\gramXtesttrain_{ij} = \kerX(X_i, \widetilde{X}_j)$.
\end{proof}

\begin{lemma}\label{lem: kernel trick for P_empsubspHiY}
    The matrix $P_{\empsubspHiY} \in \matnR$ where ${\big(P_{\empsubspHiY}  \big)}_{ij} = n^{-1} \Bigl \langle {\big(\CovEempreg \big)}^{-1} {\big( \centmat{n} \embY(\Ybf) \big)}_i, {\big( \centmat{n} \embY(\Ybf) \big)}_j \Bigr \rangle_{\HiY}$ is such that $P_{\empsubspHiY} = \projembY{}{(\projembY{}^{\top}(\mathcal{I}_n - \Pproj)\projembY{})}^{-1} \projembY{}^{\top} \in \matnR$ for $\projembY{} \in \mathcal{M}_{n \times \dimsubspHiY}(\R)$ such that \\
    $\projembY{it} = \langle {\big( \centmat{n} \embY(\Ybf) \big)}_i, \efunCovEemp_t \rangle_{\HiY}$.
\end{lemma}
\begin{proof}
    By definition $\CovEemp := n^{-1} \sum_{i=1}^n {\big( \centmat{n}\Ebfemp \big)}_i \otimes {\big( \centmat{n}\Ebfemp \big)}_i$ where $\Ebfemp \in {\big(  \HiY \big)}^{n} $ with ${\big(\Ebfemp\big)}_i = \embY(Y_i) - \CovYXemp {\big(\CovXempreg \big)}^{-1} \embX(X_i)$. It holds that
    \begin{align*}
        {\big( \centmat{n}\Ebfemp \big)}_i &= {\big( \centmat{n} \embY(\Ybf) \big)}_i - \CovYXemp {\big(\CovXempreg \big)}^{-1} {\big( \centmat{n} \embX(\Xbf) \big)}_i \\
        &= {\big( \centmat{n} \embY(\Ybf) \big)}_i - n^{-1} \sum_{j=1}^n  {\big( \centmat{n} \embY(\Ybf) \big)}_j \otimes {\big( \centmat{n} \embX(\Xbf) \big)}_j  {\big(\CovXempreg \big)}^{-1} {\big( \centmat{n} \embX(\Xbf) \big)}_i \\
        &= {\big( \centmat{n} \embY(\Ybf) \big)}_i - \sum_{j=1}^n \underbrace{n^{-1} \Bigl \langle {\big(\CovXempreg \big)}^{-1} {\big( \centmat{n} \embX(\Xbf) \big)}_i, {\big( \centmat{n} \embX(\Xbf) \big)}_j \Bigr \rangle_{\HiY} }_{{\big(  \Pproj \big)}_{ij}} {\big( \centmat{n} \embY(\Ybf) \big)}_j \\
        &= {\big( \centmat{n} \embY(\Ybf) \big)}_i -  {\big(\Pproj  \centmat{n} \embY(\Ybf) \big)}_i
    \end{align*}
    for $\Pproj \in \matnR$ is as defined in Proposition~\ref{prop: kernel trick on test stat} and so $\centmat{n}\Ebfemp = {\big( (\mathcal{I}_n - \Pproj)  \centmat{n} \embY(\Ybf) \big)}$. Let $\projembY{} \in \mathcal{M}_{n \times \dimsubspHiY}(\R)$ be the matrix such that $\projembY{it} = \langle {\big( \centmat{n} \embY(\Ybf) \big)}_i, \efunCovEemp_t \rangle_{\HiY}$.
    Then 
    \begin{align*}
        \langle \CovEempreg \efunCovEemp_m,  \efunCovEemp_t \rangle_{\HiY} &= n^{-1} \sum_{i=1}^n \Bigl \langle  {\big( \centmat{n}\Ebfemp \big)}_i \otimes  {\big( \centmat{n}\Ebfemp \big)}_i \efunCovEemp_m,  \efunCovEemp_t \Bigr \rangle_{\HiY} \\
        &=  n^{-1} \sum_{i=1}^n \Bigl \langle  {\big( (\mathcal{I}_n - \Pproj)  \centmat{n} \embY(\Ybf) \big)}_i \otimes  {\big( (\mathcal{I}_n - \Pproj)  \centmat{n} \embY(\Ybf) \big)}_i \efunCovEemp_m,  \efunCovEemp_t \Bigr \rangle_{\HiY} \\
        &= n^{-1} \sum_{i,j,k=1}^n {(\mathcal{I}_n - \Pproj)}_{ij} {(\mathcal{I}_n - \Pproj)}_{ik} \langle {\big( \centmat{n} \embY(\Ybf) \big)}_j, \efunCovEemp_m \rangle_{\HiY} \langle {\big( \centmat{n} \embY(\Ybf) \big)}_k, \efunCovEemp_t \rangle_{\HiY} \\
        &= n^{-1} {\big( \projembY{}(\mathcal{I}_n - \Pproj) \projembY{}\big)}_{mt}
        \end{align*}
    using that $(\mathcal{I}_n - \Pproj)$ is an orthogonal projection matrix as shown in Lemma~\ref{lem: P orthogonal projection matrix}. Therefore using Lemma~\ref{lem: defining inverse of operator} the operator ${\big(\CovEempreg \big)}^{-1} $ can be written of the form
    \[
    {\big(\CovEempreg \big)}^{-1} = \sum_{m,t = 1}^{\dimsubspHiY} n {\big( \projembY{}(\mathcal{I}_n - \Pproj) \projembY{}\big)}_{mt}^{-1}\efunCovEemp_m \otimes \efunCovEemp_t
    \]
    and it follows that
    \begin{align*}
        {\big(P_{\empsubspHiY}  \big)}_{ij} &= n^{-1} \Bigl \langle {\big(\CovEempreg \big)}^{-1} {\big( \centmat{n} \embY(\Ybf) \big)}_i, {\big( \centmat{n} \embY(\Ybf) \big)}_j \Bigr \rangle_{\HiY} \\
        &= \sum_{m,t = 1}^{\dimsubspHiY} {\big( \projembY{}(\mathcal{I}_n - \Pproj) \projembY{}\big)}_{mt}^{-1} \Bigl \langle \efunCovEemp_m \otimes \efunCovEemp_t {\big( \centmat{n} \embY(\Ybf) \big)}_i, {\big( \centmat{n} \embY(\Ybf) \big)}_j \Bigr \rangle_{\HiY} \\
        &= \sum_{m,t = 1}^{\dimsubspHiY} {\big( \projembY{}(\mathcal{I}_n - \Pproj) \projembY{}\big)}_{mt}^{-1} \langle {\big( \centmat{n} \embY(\Ybf) \big)}_i, \efunCovEemp_t \rangle_{\HiY} \langle {\big( \centmat{n} \embY(\Ybf) \big)}_j, \efunCovEemp_m \rangle_{\HiY}\\
        &= {\Big( \projembY{} {\big( \projembY{}(\mathcal{I}_n - \Pproj) \projembY{}\big)}^{-1}  \projembY{}^{\top}\Big)}_{ij}.
    \end{align*}.
\end{proof}

\begin{lemma}\label{lem: kernel trick for projembY}
    If $\projembY{} \in \mathcal{M}_{n \times \dimsubspHiY}(\R)$ is such that $\projembY{it} = \langle {\big( \centmat{n} \embY(\Ybf) \big)}_i, \efunCovEemp_t \rangle_{\HiY}$ then $\projembY{} = \centmat{n} \gramYtesttest \centmat{n} \coeffbasisempsubspHiY{}$ where the columns of the matrix $\coeffbasisempsubspHiY{} \in \mathcal{M}_{n \times \dimsubspHiY}(\R)$ are the principal $\dimsubspHiX$ and $\dimsubspHiY$ eigenvectors of the matrix $n^{-1} \centmat{n} \big( \mathcal{I}_{n} - \Pproj \big) \gramYtesttest \big( \mathcal{I}_{n} - \Pproj \big) \centmat{n} \in \matnR$ where $\gramYtesttest \in \mathcal{M}_{n \times n}(\R)$ is the Gram matrix such that $\gramYtesttest_{ij} = \kerY(Y_i, Y_j)$.
\end{lemma}
\begin{proof}
    Let $\coeffbasisempsubspHiY{} \in \mathcal{M}_{n \times \dimsubspHiY}(\R)$ be the matrix with columns that are the $\dimsubspHiY$ principal eigenvectors of the matrix
    \[
    n^{-1} \centmat{n} \big( \mathcal{I}_{n} - \Pproj \big) \gramYtesttest \big( \mathcal{I}_{n} - \Pproj \big) \centmat{n} \in \matnR
    \]
    where $\gramYtesttest \in \mathcal{M}_{n \times n}(\R)$ is the Gram matrix such that $\gramYtesttest_{ij} = \kerY(Y_i, Y_j)$ and $\evalCovEemp_1, \dots, \efunCovEemp_{\dimsubspHiY}$ the decreasing eigenvalues corresponding to each column. Let $f_t \in \HiY$ be such that
    \[
    f_t = \sum_{i=1}^n \coeffbasisempsubspHiY{it} {\big( \centmat{n} \embY(\Ybf) \big)}_i.
    \]
    Then using that $\centmat{n}\Ebfemp = {\big( (\mathcal{I}_n - \Pproj)  \centmat{n} \embY(\Ybf) \big)}$ as shown in the proof of Lemma~\ref{lem: kernel trick for P_empsubspHiY} it holds that
    \begin{align*}
        \CovEemp f_t &=  n^{-1} \sum_{i,j =1}^n  \coeffbasisempsubspHiY{jt} {\big( \centmat{n}\Ebfemp \big)}_i \otimes {\big( \centmat{n}\Ebfemp \big)}_i {\big( \centmat{n} \embY(\Ybf) \big)}_j \\
        &= n^{-1} \sum_{i,j =1}^n \coeffbasisempsubspHiY{jt} {\big( (\mathcal{I}_n - \Pproj)  \centmat{n} \embY(\Ybf) \big)}_i {\big( (\mathcal{I}_n - \Pproj)  \centmat{n} \embY(\Ybf) \big)}_i  {\big( \centmat{n} \embY(\Ybf) \big)}_j \\
        &= n^{-1} \sum_{i,j,k,l  =1}^n \coeffbasisempsubspHiY{jt} {(\mathcal{I}_n - \Pproj) }_{ik}  {(\mathcal{I}_n - \Pproj) }_{il} \Bigl \langle {\big( \centmat{n} \embY(\Ybf) \big)}_j , {\big( \centmat{n} \embY(\Ybf) \big)}_l \Bigr \rangle_{\HiX} {\big( \centmat{n} \embY(\Ybf) \big)}_k \\
        &= n^{-1} \sum_{i,j,k,l  =1}^n \coeffbasisempsubspHiY{jt} {(\mathcal{I}_n - \Pproj) }_{ik}  {(\mathcal{I}_n - \Pproj) }_{il} {\big(  \centmat{n} \gramYtesttest \centmat{n} \big)}_{jl} {\big( \centmat{n} \embY(\Ybf) \big)}_k \\
        &= n^{-1} \sum_{k=1}^n {\Big( (\mathcal{I}_n - \Pproj) \centmat{n} \gramYtesttest \centmat{n} (\mathcal{I}_n - \Pproj)  \coeffbasisempsubspHiY{}  \Big)}_{tk}  {\big( \centmat{n} \embY(\Ybf) \big)}_k \\
        &=  n^{-1} \sum_{k=1}^n {\Big(  \centmat{n} (\mathcal{I}_n - \Pproj) \gramYtesttest (\mathcal{I}_n - \Pproj) \centmat{n}  \coeffbasisempsubspHiY{}  \Big)}_{tk}  {\big( \centmat{n} \embY(\Ybf) \big)}_k \\
        &= \sum_{k=1}^n  \evalCovEemp_t \coeffbasisempsubspHiY{tk} {\big( \centmat{n} \embY(\Ybf) \big)}_k \\
        &= \evalCovEemp_t f_t
    \end{align*}
    using that $(\mathcal{I}_n - \Pproj)$ is an orthogonal projection matrix as shown in Lemma~\ref{lem: P orthogonal projection matrix}. Therefore $f_t$ is the eigenfunction of $\CovEemp$ corresponding to the eigenvalue $\evalCovEemp_t$ and hence for all $t \in \{1, \dots, \dimsubspHiY\}$
    \[
    \efunCovEemp_t = \sum_{i=1}^n \coeffbasisempsubspHiY{it} {\big( \centmat{n} \embY(\Ybf) \big)}_i.
    \]
    Finally then 
    \begin{align*}
        \projembY{it} &= \Bigl \langle {\big( \centmat{n} \embY(\Ybf) \big)}_i, \efunCovEemp_t \Bigr \rangle_{\HiY} \\
        &= \sum_{j=1}^n  \coeffbasisempsubspHiY{jt} \Bigl \langle {\big( \centmat{n} \embY(\Ybf) \big)}_i, j  \Bigr \rangle_{\HiY} \\
        & \sum_{j=1}^n  \coeffbasisempsubspHiY{jt} {\big( \centmat{n}  \gramYtesttest \centmat{n} \big)}_{ij} \\
        &= {\big( \centmat{n}  \gramYtesttest \centmat{n} \coeffbasisempsubspHiY{}  \big)}_{it}
    \end{align*}
    and so $\projembY{} = \centmat{n}  \gramYtesttest \centmat{n} \coeffbasisempsubspHiY{}$ where $\gramYtesttest \in \mathcal{M}_{n \times n}(\R)$ is the Gram matrix such that $\gramYtesttest_{ij} = \kerY(Y_i, Y_j)$.
\end{proof}

\section{Additional Results}\label{appendix: additional results}

\subsection{Manipulating Hilbert Schmidt Operators}\label{subsec: manipulating HS operators}
It holds that
\begin{align*}
    \E_X\left[\left\|\proj{V'}\big(\embX(X)-\meanembX\big)\right\|_{\HiX}^2\right] &=   \E_X\left[ \bigl \langle \proj{V'}\big(\embX(X)-\meanembX\big) , \proj{V'}\big(\embX(X)-\meanembX\big) \bigr \rangle_{\HiX} \right]\\
    &= \E_X\left[  \bigl \langle \proj{V'} \embX(X), \proj{V'} \embX(X) \bigr \rangle_{\HiX} \right] -  \bigl \langle \proj{V'} \meanembX, \proj{V'} \meanembX \bigr \rangle_{\HiX}\\
    &=    \bigl \langle \proj{V'} \E \big[  \embX(X) \otimes \embX(X) \big], \proj{V'}\bigr \rangle_{\HSHiX} -  \bigl \langle \proj{V'} \meanembX \otimes \meanembX, \proj{V'}  \bigr \rangle_{\HSHiX}\\ 
    &= \bigl \langle \proj{V'} \CovXtheo , \proj{V'} \bigr \rangle_{\HSHiX} \\
    &= \tr \big( \proj{V'} \CovXtheo \proj{V'} \big).
\end{align*}

\subsection{Asymptotic normality for the least squares estimator}

In this section we give a standard result on the normality of the least squares estimator in a multivariate linear model with random design and homoscedastic errors. The univariate version of this theorem is standard, see for instance Section 2.3 in~\cite{hayashi2000econometrics}. The Theorem given is an extension to the multivariate setting.
\begin{theorem}\label{prop: convergence of HL stat for multi random LM}
Let ${(X_i,Y_i)}_{i\geq 1}$ be an i.i.d.~sequence of random vectors, where $X_i\in\mathbb{R}^S$ and $Y_i\in\mathbb{R}^T$, satisfying the linear model
\[
Y_i= \E[Y_i] +  \beta'  X_i+\varepsilon_i,
\]
where $\beta$ is a $S \times T$ matrix  and the error $\varepsilon_i$ is a random vector in $\mathbb{R}^T$. We assume the following conditions
\begin{enumerate}
    \item $\mathbb{E}[\|X_i\|^2]<\infty$ and the covariance
    matrix $\CovMatX{}= \E[X_i X_i'] - \E[X_i] \E[X_i]' \in \mathcal{M}_{\dimsubspHiX}(\R) $
    is positive definite;
    \item $\mathbb{E}[\varepsilon_i\mid X_i]=0$ almost surely;
    \item There exists a symmetric positive definite matrix
    $\CovMatE{} \in\mathbb{R}^{q\times q}$ such that
    \[
    \mathbb{E}[\varepsilon_i\varepsilon_i' \mid X_i]
    = \CovMatE{}
    \quad\text{almost surely}.
    \]
\end{enumerate}
Let $\textbf{X} \in \mathcal{M}_{n \times S}(\R)$, $\textbf{Y} \in \mathcal{M}_{n \times \dimsubspHiY}(\R)$ and $\Ebf \in \mathcal{M}_{n \times \dimsubspHiY}(\R)$ be matrices whose $i^{th}$ rows are $X_i$, $Y_i$ and $\etheo_i$ respectively. Define the OLS estimator by
\[
\betaH := {\big( \Xbf' \centmat{n} \Xbf \big)}^{-1} \Xbf' \centmat{n} \Ybf.
\]
where  $\centmat{n} = \mathcal{I}_n - n^{-1} \mathbf{1}_n \mathbf{1}_n'$ denotes the centering matrix. Then, as $n\to\infty$,
\[
\sqrt n\,\operatorname{vec}(\betaH -\beta)
\xrightarrow{\mathcal D}
\mathcal N_{ST}
\left(0,\CovMatE{}\otimes {\left(\CovMatX{}\right)}^{-1}\right)
\]
and moreover if $\beta = 0$ then
\[n \text{trace} \Big(  {\big( \CovMatE{} \big)}^{-1} \betaH' \CovMatX{} \betaH \Big) \underset{}{\overset{\mathcal{D}}{\longrightarrow}} \chi^2_{\dimsubspHiX \dimsubspHiY}.
    \]
\end{theorem}

\begin{proof}
The proof is a direct extension of the univariate case, see for instance Section 2.3 in~\cite{hayashi2000econometrics}. We only give the main steps. 

First note that 
\[
\sqrt n ( \betaH -\beta)=   \left( \frac 1n \Xbf' \centmat{n}\Xbf \right)
^{-1} \frac 1{\sqrt n}\Xbf' \centmat{n}\Ebf.
\]
as
\begin{align*}
    \betaH &:=  {\big( \Xbf' \centmat{n} \Xbf \big)}^{-1} \Xbf' \centmat{n} \Ybf \\
    &= {\big( \Xbf' \centmat{n} \Xbf \big)}^{-1} \Xbf' \centmat{n} \big( \mathbf{1}_n \E[Y_1] + \Xbf \beta + \Ebf  \big) \\
    &= {\big( \Xbf' \centmat{n} \Xbf \big)}^{-1} \Xbf' \underbrace{\centmat{n} \mathbf{1}_n}_{0} \E[Y_1]  + {\big( \Xbf' \centmat{n} \Xbf \big)}^{-1} \Xbf' \centmat{n} \Xbf \beta + {\big( \Xbf' \centmat{n} \Xbf \big)}^{-1} \Xbf'  \centmat{n}\Ebf  \\
    &= \beta + {\big( \Xbf' \centmat{n} \Xbf \big)}^{-1} \Xbf'  \centmat{n}\Ebf. 
\end{align*}
By applying the property $\operatorname{vec}(ABC)=(C^\top\otimes A)\operatorname{vec}(B)$ to this last equation, we obtain that 
\begin{equation}
\label{decompOLS}
\sqrt{n}\operatorname{vec}(\hat \betaH -\beta) = \left[ I_T\otimes {\left(\frac{1}{n}\Xbf' \centmat{n}\Xbf\right)}^{-1}\right] \operatorname{vec}\left(\frac{1}{\sqrt{n}}\Xbf' \centmat{n}\Ebf \right).
\end{equation}
The law of large numbers and the continuous theorem gives that ${\left( \frac 1n \Xbf' \centmat{n}\Xbf \right)}^{-1}$ tends to ${(\CovMatX{})}^{-1}$ in probability.  

Next, note that 
\begin{eqnarray*}
    \left(
\frac{1}{\sqrt{n}}\Xbf' \centmat{n}\Ebf
\right)
&=& \frac{1}{\sqrt{n}}
\sum_{i=1}^{n}
(X_i-\E X_i)\varepsilon_i'
+ \sqrt n (\bar X_n - \E X_1) \bar \varepsilon_n'\\
&=&
\frac{1}{\sqrt{n}}
\sum_{i=1}^{n}
(X_i-\E X_i)\varepsilon_i'
+o_{\mathbb{P}}(1).
\end{eqnarray*} 
where $\bar X_n $ and $\bar \varepsilon_n$ are the empirical mean of the $X_i$'s and the $\varepsilon_i$'s. Moreover, the random variables $Z_i = \text{vec} \big( (X_i - \E[X]) \etheo_i ' \big) \in \R^{ST}$ satisfy
\[
\begin{aligned}
\mathbb{E} ( \|Z_i\|^2) & =  
\mathbb{E}\left[
\|X_i- \E[X_i] \|^2 \, \|\varepsilon_i\|^2
\right] \\
&= 
\mathbb{E}\left[
\|X_i- \E[X_i] \|^2 \, 
\mathbb{E}[\|\varepsilon_i\|^2\mid X_i]
\right]\\
&=
\mathbb{E}\left[
\|X_i- \E[X_i]\|^2\operatorname{tr}(\Omega)
\right]\\
&= \operatorname{tr}(\CovMatX{}) \, 
\operatorname{tr}(\CovMatE{})  <\infty.
\end{aligned}
\]
Thus, a multivariate Lindeberg-Levy Central Limit Theorem (see for instance Theorem D.18 A in~\citep{Econometric_analysis}) can be applied to the vectors $\text{vec} (Z_i)$. By computing the covariance of these vectors, the CLT gives that 
\[ 
\frac1{\sqrt n} \text{vec} \left( \Xbf' \centmat{n}\Ebf \right) \xrightarrow{\mathcal D}
\mathcal N_{ST}
\left(0,\CovMatE{}\otimes  \CovMatX{} \right).
\]

Finally, by applying Slutsky's Theorem to Equation~\ref{decompOLS} yields
\[
\sqrt{n}\operatorname{vec}(\hat \betaH -\beta) 
\xrightarrow{\mathcal{D}}
\mathcal{N}_{ST} \Big(
0, \,
 \left( I_T \otimes  {(\CovMatX{} )}^{-1}\right) \quad
\left(  \CovMatE{}\otimes \CovMatX{} \right)
\quad(I_T\otimes {(\CovMatX{})}^{-1}) \Big).
\]
Using the mixed-product property of the Kronecker product: $(A\otimes B)(C\otimes D)
= (AC)\otimes(BD)$, we obtain that the asymptotic variance operator is equal to $\CovMatE{} \otimes {(\CovMatX{})}^{-1}$.
\end{proof}

\subsection{Bounds following Assumption~\ref{assump: bound kernels}}

\begin{corollary}\label{cor: bound on norm epsilon}
    Under Assumption~\ref{assump: bound kernels}, for $\etheo_i = \embY(Y_i) - \condmeanembYXi$ it holds that $\| \etheo_i \| \leq 2 \sqrt{\boundKY} := \boundE$ for all $i \in \{1, \dots, n\}$.
\end{corollary}
\begin{proof}
    For $\etheo_i = \embY(Y_i) - \condmeanembYXi$ it holds that
    \begin{align*}
        {\| \etheo_i \|}_{\HiY} &\leq {\Big\| \embY(Y_i) \Big\|}_{\HiY} + {\Big\| \condmeanembYXi  \Big\|}_{\HiY} \\
        &\leq \sqrt{\boundKY} + \E_{Y \mid X} \big[  {\|\embY(Y_i)\|}_{\HiY} \mid X_i \big]   \\
        &\leq 2\sqrt{\boundKY}
    \end{align*}
    under Assumption~\ref{assump: bound kernels} and using the triangle inequality and Jensen's inequality. 
\end{proof}

\begin{corollary}\label{cor: bound on centmat emb}
    Under Assumption~\ref{assump: bound kernels} for all $i,j \in \{1, \dots n \}$
    \[
    \biggl| \Bigl \langle {\big( \centmat{n} \embX(\Xbf ) \big)}_i,  {\big( \centmat{n} \embX(\Xbf ) \big)}_j \Bigr \rangle_{\HiX} \biggr| < 4 \boundKX 
    \]
    and 
    \[
    \biggl| \Bigl \langle {\big( \centmat{n} \embY(\Ybf ) \big)}_i, {\big( \centmat{n} \embY(\Ybf ) \big)}_j \Bigr \rangle_{\HiY} \biggr| < 4 \boundKY  
    \]
    for $\centmat{n} = \mathcal{I}_n - n^{-1}1_n 1_n'$.
\end{corollary}

\begin{proof}
For all $i,j \in \{1, \dots n \}$, under Assumption~\ref{assump: bound kernels}
\begin{align*}
    \biggl| \Bigl \langle {\big( \centmat{n} \embX(\Xbf ) \big)}_i,  {\big( \centmat{n} \embX(\Xbf ) \big)}_j \Bigr \rangle_{\HiX} \biggr| &= \biggl| \Bigl \langle \embX(X_i) - n^{-1} \sum_{k=1}^n \embX(X_k),  \embX(X_j) - n^{-1} \sum_{l=1}^n \embX(X_l) \Bigr \rangle_{\HiX} \biggr| \\
    &\leq \Big| \langle \embX(X_i), \embX(X_j) \rangle_{\HiX} \Big| + n^{-1} \sum_{k=1}^n \Big| \langle \embX(X_i), \embX(X_k) \rangle_{\HiX} \Big| \\
    &+ n^{-1} \sum_{l=1}^n \Big| \langle \embX(X_j), \embX(X_l) \rangle_{\HiX} \Big| + n^{-2} \sum_{k=1}^n \sum_{l=1}^n \Big| \langle \embX(X_k), \embX(X_l) \rangle_{\HiX} \Big| \\
    &\leq \Big| \kerX(X_i, X_j) \Big| + n^{-1} \sum_{k=1}^n \Big| \kerX(X_i, X_k) \Big| \\
    &+ n^{-1} \sum_{l=1}^n \Big|\kerX(X_j, X_l) \Big|  + n^{-2} \sum_{k=1}^n \sum_{l=1}^n \Big| \kerX(X_l, X_k) \Big| \\
   &\leq \boundKX  + n^{-1} \sum_{k=1}^n \boundKX  + n^{-1} \sum_{l=1}^n \boundKX  + n^{-2} \sum_{k=1}^n \sum_{l=1}^n \boundKX  \\
   &\leq 4 \boundKX 
\end{align*}
and 
\begin{align*}
    \biggl| \Bigl \langle {\big( \centmat{n} \embY(\Ybf ) \big)}_i,  {\big( \centmat{n} \embY(\Ybf ) \big)}_j \Bigr \rangle_{\HiY} \biggr| &= \biggl| \Bigl \langle \embY(Y_i) - n^{-1} \sum_{k=1}^n \embY(Y_k), \embY(Y_j) - n^{-1} \sum_{l=1}^n \embY(Y_l) \Bigr \rangle_{\HiY} \biggr| \\
    &\leq \Big| \langle \embY(Y_i), \embY(Y_j) \rangle_{\HiY} \Big| + n^{-1} \sum_{k=1}^n \Big| \langle \embY(Y_i), \embY(Y_k) \rangle_{\HiY} \Big| \\
    &+ n^{-1} \sum_{l=1}^n \Big| \langle \embY(Y_j), \embY(Y_l) \rangle_{\HiY} \Big| + n^{-2} \sum_{k=1}^n \sum_{l=1}^n \Big| \langle \embY(Y_k), \embY(Y_l) \rangle_{\HiY} \Big| \\
    &\leq \Big| \kerY(Y_i, Y_j) \Big| + n^{-1} \sum_{k=1}^n \Big| \kerY(Y_i, Y_k) \Big| + n^{-1} \sum_{l=1}^n \Big|\kerY(Y_j, Y_l) \Big| \\
    & + n^{-2} \sum_{k=1}^n \sum_{l=1}^n \Big| \kerY(Y_l, Y_k) \Big| \\
   &\leq \boundKY  + n^{-1} \sum_{k=1}^n \boundKY  + n^{-1} \sum_{l=1}^n \boundKY  + n^{-2} \sum_{k=1}^n \sum_{l=1}^n \boundKY  \\
   &\leq 4 \boundKY .
\end{align*}
\end{proof}

\subsection{Null Hypothesis in RKHS}

\begin{lemma}\label{lem: equivalence of hyp}
    If $\hypnull: X \indep Y$ is true then the eigenvalues of the operator $\CovYXtheo$ are zero. Furthermore for all $i \in \{1, \dots, n\}$ $\condmeanembYXi = \meanembY$ and $\E_{Y \mid X} \big[ \langle \embY(Y_i), \embY(Y_i) \rangle_{\HiY} \mid X_i \big] = \E_{Y} \big[ \langle \embY(Y_i), \embY(Y_i) \rangle_{\HiY}\big]$.
\end{lemma}
\begin{proof}
    As $\kerX$ and $\kerY$ are supposed characteristic then
    \begin{align*}
        X \indep Y &\iff \PP_{YX} = \PP_{Y} \PP_{X} \\
        &\iff \E_{XY} \big[ \embY(Y_i) \otimes \embX(X_i) \big] = \meanembY \otimes \meanembX \\
        &\iff \E_{XY} \big[ \embY(Y_i) \otimes \embX(X_i) \big]\elemHiX = \meanembY  \otimes \meanembX \elemHiX \quad \forall \elemHiX \in \HiX \\
        &\iff \Big( \E_{XY} \big[ \embY(Y_i) \otimes \embX(X_i) \big] - \meanembY  \otimes \meanembX \Big) \elemHiX = 0 \elemHiX  \quad \forall \elemHiX \in \HiX \\
        &\iff \CovYXtheo \elemHiX = 0 \elemHiX \quad \forall \elemHiX \in \HiX 
    \end{align*}
    and hence the  eigenvalues of $\CovYXtheo$ are all zero. Furthermore for all $i \in \{1, \dots, n\}$
    \begin{align*}
        X \indep Y &\iff \PP_{Y \mid X = x} = \PP_{Y} \quad \forall x \in \suppX \\
        &\iff \condmeanembYx = \meanembY \quad \forall x \in \suppX \\
        &\implies  \condmeanembYXi = \meanembY
    \end{align*}
    for all $i \in \{1, \dots, n\}$. Letting $f : \suppY \2 \R$ be the function such that $f(y) = \kerY(y)$ then under the null hypothesis that $X$ and $Y$ are independent the distributions of the random variable $f(Y_i)$ and $f(Y_i) \mid X_i$ are equal and hence
    \[
        \E_{Y \mid X} \big[ \langle \embY(Y_i), \embY(Y_i) \rangle_{\HiY} \mid X_i \big] = \E_{Y \mid X} [ f(Y_i) \mid X_i ] = \E_{Y } [ f(Y_i)] =  \E_{Y} \big[ \langle \embY(Y_i), \embY(Y_i) \rangle_{\HiY} \big].
        \]
        for all $i \in \{1, \dots, n\}$.
\end{proof}
    
\subsection{Results on spectral decomposition of Hilbert Space Operators}

\begin{lemma}\label{lem: spec decomp of Pi_U L Pi_U}
    Let $\Hi$ be an RKHS and $L: \Hi \2 \Hi$ be an operator. Let $\subspHi = \spans{\elemHi_1, \dots \elemHi_R }$  for $\elemHi_1, \dots, \elemHi_R$ a family of $R < \infty$ linearly independent functions in $\Hi$ and let
    \[
    \proj{\subspHi} = \sum_{r=1}^R \elemHi_r \otimes \elemHi_r 
    \]
    a projection operator onto $\subspHi$. Then the operator $\proj{\subspHi} L \proj{\subspHi}$ has the same spectrum as the matrix $\widetilde{L} \in \mathcal{M}_R(\R)$ where for all $r,s \in \{1, \dots, R\}$ 
    \[
    \widetilde{L}_{rs} = \langle \elemHi_r, L \elemHi_\indexsubspHiX \rangle_{\Hi}
    .\] In particular, the rank of $\widetilde{L}$ is at most $R$.
    Furthermore, if $\elemHi_1, \dots, \elemHi_R$ are orthogonal functions and $\widetilde{v} \in \R^R$ is a unit eigenvector of $\widetilde{L}$ corresponding to eigenvalue $\widetilde{\lambda}$ then
    \[
    h = \sum_{r=1}^R \widetilde{v}_r \elemHi_r
    \]
    is a unit eigenfunction of $\proj{\subspHi} L \proj{\subspHi}$ corresponding to eigenvalue $\widetilde{\lambda}$.
\end{lemma}
\begin{proof}
    Let $\widetilde{\lambda}$ be an eigenvalue of $\widetilde{L}$ and $\widetilde{v} \in \R^R$ be a corresponding eigenvalue. Then 
    \begin{align*}
        \widetilde{L} \widetilde{v} &= \widetilde{\lambda} \widetilde{v} \\
        \implies \sum_{r=1}^R {\big( \widetilde{L} \widetilde{v} \big)}_r \elemHi_r &= \widetilde{\lambda} \underbrace{\sum_{r=1}^R \widetilde{v}_r \elemHi_r}_{:= \widetilde{h}} \\
        \implies \sum_{\indexsubspHiX=1}^R \sum_{r=1}^R \langle \elemHi_r, L \elemHi_\indexsubspHiX \rangle_{\Hi} \widetilde{v}_\indexsubspHiX \elemHi_r &= \widetilde{\lambda} \widetilde{h} \\  
        \implies \sum_{r=1}^R  \elemHi_r \otimes \elemHi_r L \sum_{\indexsubspHiX=1}^R \elemHi_\indexsubspHiX v_\indexsubspHiX &= \widetilde{\lambda} \widetilde{h} \\  
        \implies \proj{\subspHi} L \proj{\subspHi} \widetilde{h} &= \widetilde{\lambda} \widetilde{h} \\
    \end{align*}
noting that $\proj{\subspHi} \widetilde{h} = \widetilde{h}$. Therefore $\text{spec} \big(\widetilde{L} \big) \subseteq \text{spec} \big(\proj{\subspHi} L \proj{\subspHi} \big)$. Conversely, let $\lambda$ be an eigenvalue of $\proj{\subspHi} L \proj{\subspHi}$ and $h$ a corresponding eigenfunction. Then
\begin{align*}
    \proj{\subspHi} L \proj{\subspHi} h &= \lambda h \\
    \implies \langle \proj{\subspHi} L \proj{\subspHi} h , \elemHi_r \rangle_{\Hi} &= \lambda \underbrace{\langle h , \elemHi_r \rangle_{\Hi}}_{:= v_r} \quad \forall r \in \{1, \dots, R\} \\
    \implies \sum_{\indexsubspHiX=1}^R \langle \proj{\subspHi} L \elemHi_\indexsubspHiX \otimes \elemHi_\indexsubspHiX h, \elemHi_r  \rangle_{\Hi} &= \lambda v_r  \quad \forall r \in \{1, \dots, R\} \\
    \implies \sum_{\indexsubspHiX=1}^R  \langle L \elemHi_\indexsubspHiX , \elemHi_r  \rangle_{\Hi} \langle \elemHi_\indexsubspHiX, h \rangle_{\Hi} &= \lambda v_r  \quad \forall r \in \{1, \dots, R\} \\
    \implies \sum_{\indexsubspHiX=1}^R  \widetilde{L}_{rs} v_\indexsubspHiX &= \lambda v_r  \quad \forall r \in \{1, \dots, R\} \\
    \implies \widetilde{L} \widetilde{v} &= \lambda \widetilde{v}
\end{align*}
and hence $\text{spec} \big(\proj{\subspHi} L \proj{\subspHi} \big) \subseteq \text{spec} \big(\widetilde{L} \big)$.
Therefore $\text{spec} \big(\proj{\subspHi} L \proj{\subspHi} \big) = \text{spec} \big(\widetilde{L} \big)$.

It is shown above that for $\widetilde{v} \in \R^R$ an eigenvector of $\widetilde{L}$ corresponding to eigenvalue $\widetilde{\lambda}$ then $\sum_{r=1}^R \widetilde{v}_r \elemHi_r$ is an eigenfunction of $\proj{\subspHi} L \proj{\subspHi}$ corresponding to eigenvalue $\widetilde{\lambda}$. Furthermore if $\elemHi_1, \dots, \elemHi_R$ are orthogonal functions then if $\widetilde{v}$ is a unit eigenvector then as
\begin{align*}
    \| \sum_{r=1}^R \widetilde{v}_r \elemHi_r \|^2_{\Hi} &= \sum_{r=1}^R \sum_{\indexsubspHiX=1}^R \widetilde{v}_r \widetilde{s} \Bigl \langle \elemHi_r, \elemHi_\indexsubspHiX \Bigr \rangle_{\Hi} \\
    &= \sum_{r=1}^R \sum_{\indexsubspHiX=1}^R \widetilde{v}_r \widetilde{v}_\indexsubspHiX \Bigl \langle \elemHi_r, \elemHi_\indexsubspHiX \Bigr \rangle_{\Hi} \\
    &= \sum_{r=1}^R \widetilde{v}_r^2 \\
    &= 1
\end{align*}
then $\sum_{r=1}^R \widetilde{v}_r \elemHi_r$ is the unit eigenfunction of $\proj{\subspHi} L \proj{\subspHi}$ corresponding to eigenvalue $\widetilde{\lambda}$.

\end{proof}

\begin{lemma}\label{lem: defining inverse of operator}
    Let $\Hi$ be an RKHS and $L: \Hi \2 \Hi$ be an operator. Let $\subspHi = \spans{\elemHi_1, \dots \elemHi_R}$, for $\elemHi_1, \dots, \elemHi_R$ a set of $R < \infty$ linearly independent functions in $\Hi$, be some subset of $\Hi$ and 
    \[
    \proj{\subspHi} = \sum_{r=1}^R \elemHi_r \otimes \elemHi_r 
    \]
    a projection operator onto $\subspHi$. Define the generalised inverse of the operator $\proj{\subspHi} L \proj{\subspHi}$ as
    \[
    {\big( \proj{\subspHi} L \proj{\subspHi} \big)}^{-1} = \sum_{r = 1}^{\min(R, \text{rank}(L))} \lambda_r^{-1} f_r \otimes f_r
    \]
    where $\lambda_1, \lambda_2, \dots, $ are the descending eigenvalues of $ \proj{\subspHi} L \proj{\subspHi}$ and $f_1, f_2, \dots $ are the corresponding \\
    eigenfunctions. Then ${\big( \proj{\subspHi} L \proj{\subspHi} \big)}^{-1}$ is well defined on $\subspHi$ if and only if the matrix $\widetilde{L} \in \mathcal{M}_R(\R)$ with
    \[
    \widetilde{L}_{rs} = \Bigl \langle \elemHi_r, L \elemHi_\indexsubspHiX \Bigr \rangle_{\Hi}
    \]
    for all $r,s \in \{1, \dots ,R\}$ is invertible. Furthermore if $\elemHi_1 ,\dots, \elemHi_R$ are orthogonal then
    \[   
     {\big( \proj{\subspHi} L \proj{\subspHi} \big)}^{-1} = \sum_{r,s = 1}^R {\big( \widetilde{L}^{-1} \big)}_{rs} \elemHi_r \otimes \elemHi_\indexsubspHiX.
    \]
\end{lemma}
\begin{proof}
Lemma~\ref{lem: spec decomp of Pi_U L Pi_U} shows that $\proj{\subspHi} L \proj{\subspHi}$ and the matrix $L$ share a spectrum and hence have equal rank. Therefore
\begin{align*}
    \widetilde{L} \text{ is invertible } &\iff \widetilde{L} \text{ has rank }R \\
    &\iff \proj{\subspHi} L \proj{\subspHi} \text{ has rank }R \\
    &\iff {\big(\proj{\subspHi} L \proj{\subspHi}\big)}^{-1} \text{ is well defined on } \subspHi.\\
\end{align*}
Furthermore if $\elemHi_1 ,\dots, \elemHi_R$ are orthogonal it holds that
    \begin{align*}
        \proj{\subspHi} L \proj{\subspHi} &= \sum_{r=1}^R \sum_{\indexsubspHiX=1}^R \elemHi_r \otimes \elemHi_r L \elemHi_\indexsubspHiX \otimes \elemHi_\indexsubspHiX \\
        &= \sum_{r=1}^R \sum_{\indexsubspHiX=1}^R \Bigl \langle \elemHi_r, L \elemHi_\indexsubspHiX \Bigr \rangle_{\Hi} \elemHi_r \otimes \elemHi_\indexsubspHiX \\
        &= \sum_{r=1}^R \sum_{\indexsubspHiX=1}^R \widetilde{L}_{rs} \elemHi_r \otimes \elemHi_\indexsubspHiX 
    \end{align*}
and
    \begin{align*}
        {\Big( \proj{\subspHi} L \proj{\subspHi} \Big)}^{-1} &= \sum_{r=1}^R \sum_{\indexsubspHiX=1}^R \underbrace{\Bigl \langle \elemHi_r, {\big( \proj{\subspHi} L \proj{\subspHi} \big)}^{-1} \elemHi_\indexsubspHiX \Bigr \rangle_{\Hi}}_{:= {\big( \widetilde{L}_1 \big)}_{rs}} \elemHi_r \otimes \elemHi_\indexsubspHiX \\
        &= \sum_{r=1}^R \sum_{\indexsubspHiX=1}^R {\big( \widetilde{L}_1 \big)}_{rs} \elemHi_r \otimes \elemHi_\indexsubspHiX.
    \end{align*}
for $\widetilde{L}_1 \in \mathcal{M}_R(\R)$ as defined above. As for all $r,s \in \{1, \dots R\}$
\begin{align*}
    {\big( \widetilde{L} \widetilde{L}_1 \big)}_{rs} &= \sum_{t=1}^R \widetilde{L}_{rt} {\big( \widetilde{L}_1 \big)}_{ts} \\
    &= \sum_{t=1}^R \Bigl \langle L \elemHi_r, \elemHi_T \Bigr \rangle_{\Hi} \Bigl \langle {\big( \proj{\subspHi} L \proj{\subspHi} \big)}^{-1} \elemHi_T, \elemHi_\indexsubspHiX \Bigr \rangle_{\Hi} \\
    &= \Bigl \langle {\big( \proj{\subspHi} L \proj{\subspHi} \big)}^{-1} \sum_{t=1}^R \elemHi_T \otimes \elemHi_T L \elemHi_r ,\elemHi_\indexsubspHiX \Bigr \rangle_{\Hi} \\
    &= \Bigl \langle {\big( \proj{\subspHi} L \proj{\subspHi} \big)}^{-1} \proj{\subspHi} L \proj{\subspHi} \elemHi_r ,\elemHi_\indexsubspHiX \Bigr \rangle_{\Hi} \\
    &= \langle \elemHi_r, \elemHi_\indexsubspHiX \rangle_{\Hi}  \\
    &= \textbf{1}_{rs}.
\end{align*}
then 
\[
\widetilde{L} \widetilde{L}_1 = \mathcal{I}_n.
\]
Hence  $\widetilde{L}^{-1} = \widetilde{L}_1$ meaning 
\[
{\big( \proj{\subspHi} L \proj{\subspHi} \big)}^{-1} = \sum_{r,s = 1}^R {\big( \widetilde{L}^{-1} \big)}_{rs} \elemHi_r \otimes \elemHi_\indexsubspHiX.
\]
\end{proof}

\begin{lemma}\label{lem: operator and matrix share spectrum}
    Let $\Hi$ be an RKHS and $\elemHi_1, \dots \elemHi_n$ a set of $n < \infty$ functions in $\Hi$. Let $L: \Hi \2 \Hi$ be an operator and $M : \R^n \2 \R^n$ the matrix such that
    \[
        L = \sum_{i=1}^n \elemHi_i \otimes \elemHi_i \quad \text{and} \quad M_{ij} = \langle \elemHi_i, \elemHi_j \rangle_{\Hi}.
    \]
    Then $L$ and $M$ share a spectrum.
\end{lemma}
\begin{proof}
    Let $\elemHi$ be an eigenfunction of $L$ corresponding to eigenvalue $\lambda$ and let $v \in \R^n$ be the vector such that for all $i \in \{1, \dots, n\}$ $v_i = \langle \elemHi, \elemHi_i \rangle_{\Hi}$. Then for all $j \in \{1, \dots, n\}$
    \begin{align*}
        {\big( Mv \big)}_j &= \sum_{i=1}^n \langle \elemHi, \elemHi_i \rangle_{\Hi} \langle \elemHi_i, \elemHi_j \rangle_{\Hi} \\
        &= \sum_{i=1}^n \langle \elemHi_i \otimes \elemHi_i \elemHi, \elemHi_j \rangle_{\Hi} \\
        &=  \langle L \elemHi, \elemHi_j \rangle_{\Hi} \\
        &= \lambda \langle \elemHi, \elemHi_j \rangle_{\Hi} \\
        &= {\big( \lambda v \big)}_j
    \end{align*}
    and so $\lambda$ is also an eigenvalue of $M$.
    Let $\widetilde{v}$ be an eigenvector of $M$ corresponding to eigenvalue $\widetilde{\lambda}$. Let $\widetilde{\elemHi} = \sum_{k=1}^n \elemHi_k \widetilde{v}_k \in \Hi$. Then 
    \begin{align*}
        L \widetilde{\elemHi} &= \sum_{i=1}^n  \sum_{k=1}^n \elemHi_i \otimes \elemHi_i \elemHi_k \widetilde{v}_k \\
        &= \sum_{i=1}^n  \sum_{k=1}^n \langle \elemHi_i , \elemHi_k \rangle_{\Hi} \elemHi_i \widetilde{v}_k \\
        &= \sum_{i=1}^n  \sum_{k=1}^n M_{ik} \elemHi_i  \widetilde{v}_k \\
        &=   \sum_{i=1}^n  {\big( M \widetilde{v} \big)}_{i} \elemHi_i \\
        &= \widetilde{\lambda} \sum_{i=1}^n  \widetilde{v}_i \elemHi_i \\
        &= \widetilde{\lambda} \widetilde{\elemHi}
    \end{align*}
    and so $\widetilde{\lambda}$ is also an eigenvalue of $L$.
\end{proof}

\subsection{Properties of the Centering Matrix}

\begin{lemma}\label{lem: sum over Hh = 0}
For any $x$ for $E$ a vector space of dimension $n$ it holds that
\[
 \sum_{i=1}^n {(\centmat{n} x ) }_i = 0.
\]
\end{lemma}
\begin{proof}
    Let $x \in E$ for $E$ a vector space of dimension $n$. Then 
    \[\sum_{i=1}^n {(\centmat{n} x )}_i = \sum_{i=1}^n x_i - n^{-1} \sum_{i=1}^n \sum_{j=1}^n x_j = 0. \]
\end{proof}

\begin{lemma}\label{lem: P orthogonal projection matrix}
    The matrix $\Pproj \in \matnR$ such that for all $i,j \in \{1, \dots,n \}$ 
    \[
    \Pproj_{ij} = n^{-1} \Bigl\langle  {( \CovXempreg)}^{-1} {\big( \centmat{n} \embX (\Xbf) \big)}_i  ,{\big( \centmat{n} \embX (\Xbf) \big)}_j \Bigr \rangle_{\HiX}\]
    is an orthogonal projection matrix. 
\end{lemma}
\begin{proof}
    For all $i,j \in \{1, \dots,n \}$
    \[
        \Pproj_{ij} =  n^{-1}\Bigl \langle  {( \CovXempreg)}^{-1} {\big( \centmat{n} \embX (\Xbf) \big)}_i  ,{\big( \centmat{n} \embX (\Xbf) \big)}_j \Bigr \rangle_{\HiX} =   n^{-1} \Bigl \langle  {\big( \centmat{n} \embX (\Xbf) \big)}_i  ,  {( \CovXempreg)}^{-1} {\big( \centmat{n} \embX (\Xbf) \big)}_j \Bigr \rangle_{\HiX} = \Pproj_{ji}
    \]
    as $\CovXempreg$ is self adjoint. Therefore $\Pproj = \Pproj^{\top}$. Furthermore
    \begin{align*}
        &{(\Pproj \Pproj)}_{ij} \\
        &= n^{-2} \sum_{k=1}^n \Bigl \langle  {( \CovXempreg)}^{-1} {\big( \centmat{n} \embX (\Xbf) \big)}_i  ,{\big( \centmat{n} \embX (\Xbf) \big)}_k \Bigr \rangle_{\HiX} \Bigl \langle  {( \CovXempreg)}^{-1} {\big( \centmat{n} \embX (\Xbf) \big)}_j  ,{\big( \centmat{n} \embX (\Xbf) \big)}_k \Bigr \rangle_{\HiX} \\
        &= n^{-1} \sum_{k=1}^n  \Biggl \langle  {( \CovXempreg)}^{-1} {\big( \centmat{n} \embX (\Xbf) \big)}_j  , n^{-1} \sum_{k=1}^n  \Bigl \langle  {( \CovXempreg)}^{-1} {\big( \centmat{n} \embX (\Xbf) \big)}_i  ,{\big( \centmat{n} \embX (\Xbf) \big)}_k \Bigr \rangle_{\HiX}  {\big( \centmat{n} \embX (\Xbf) \big)}_k \Biggr \rangle_{\HiX} \\\
        &= n^{-1} \Bigl \langle  {( \CovXempreg)}^{-1} {\big( \centmat{n} \embX (\Xbf) \big)}_j  ,        n^{-1} \sum_{k=1}^n {\big( \centmat{n} \embX (\Xbf) \big)}_k \otimes {\big( \centmat{n} \embX (\Xbf) \big)}_k  {( \CovXempreg)}^{-1} {\big( \centmat{n} \embX (\Xbf) \big)}_i  \Bigr \rangle_{\HiX} \\
        &= n^{-1} \Bigl \langle  { {\big( \centmat{n} \embX (\Xbf) \big)}_j  ,  ( \CovXempreg)}^{-1}   \CovXemp    {( \CovXempreg)}^{-1} {\big( \centmat{n} \embX (\Xbf) \big)}_i  \Bigr \rangle_{\HiX} \\
        &= n^{-1} \Bigl \langle  {( \CovXempreg)}^{-1} {\big( \centmat{n} \embX (\Xbf) \big)}_j  ,     {\big( \centmat{n} \embX (\Xbf) \big)}_i  \Bigr \rangle_{\HiX} \\
        &= \Pproj_{ij}
    \end{align*}
    and so as $\Pproj = \Pproj \Pproj$ then $\Pproj $ is an orthogonal matrix. 
\end{proof}

\section{Supplementary Figures}

\begin{figure}[ht!]
    \centering
    \includegraphics[width=0.9\linewidth]{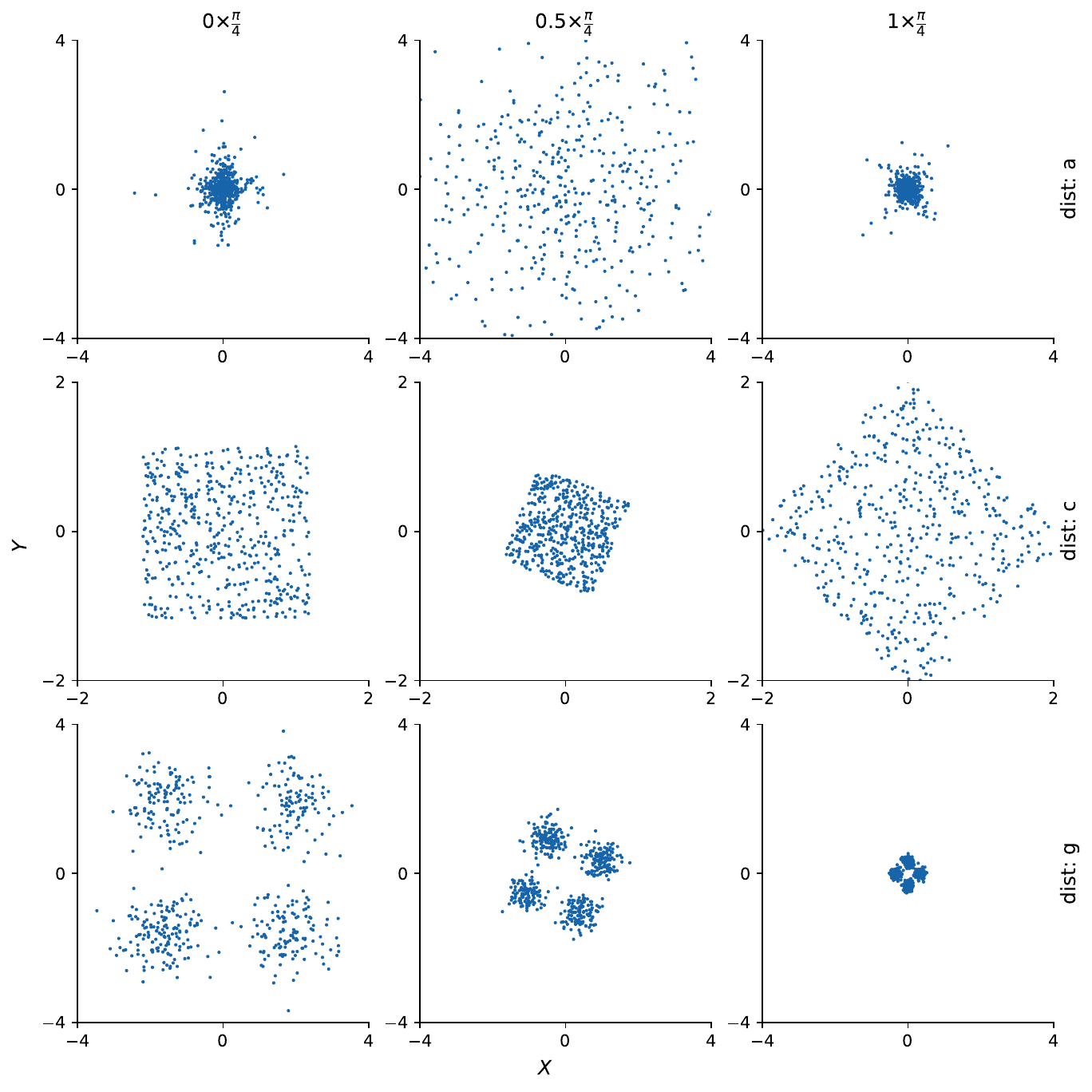}
    \caption{Simulation from Empirical Experiments in Section~\ref{sec: numerical experiments}. Columns vary the measure of dependence $\theta \in \{0, \frac{1}{2}, 1\} \times \frac{\pi}{4}$. Rows vary the initial distribution, generated from Student T-Distributions with 3 degrees of freedom, Uniform and a symmetric mixture of multi-modal Gaussian (distributions~'a',~'c' and~'g' from Table 3~\citep{gretton_kernel_2005}).}\label{fig: simulation design}
\end{figure}

\begin{figure}
    \centering
    \includegraphics[width=\linewidth]{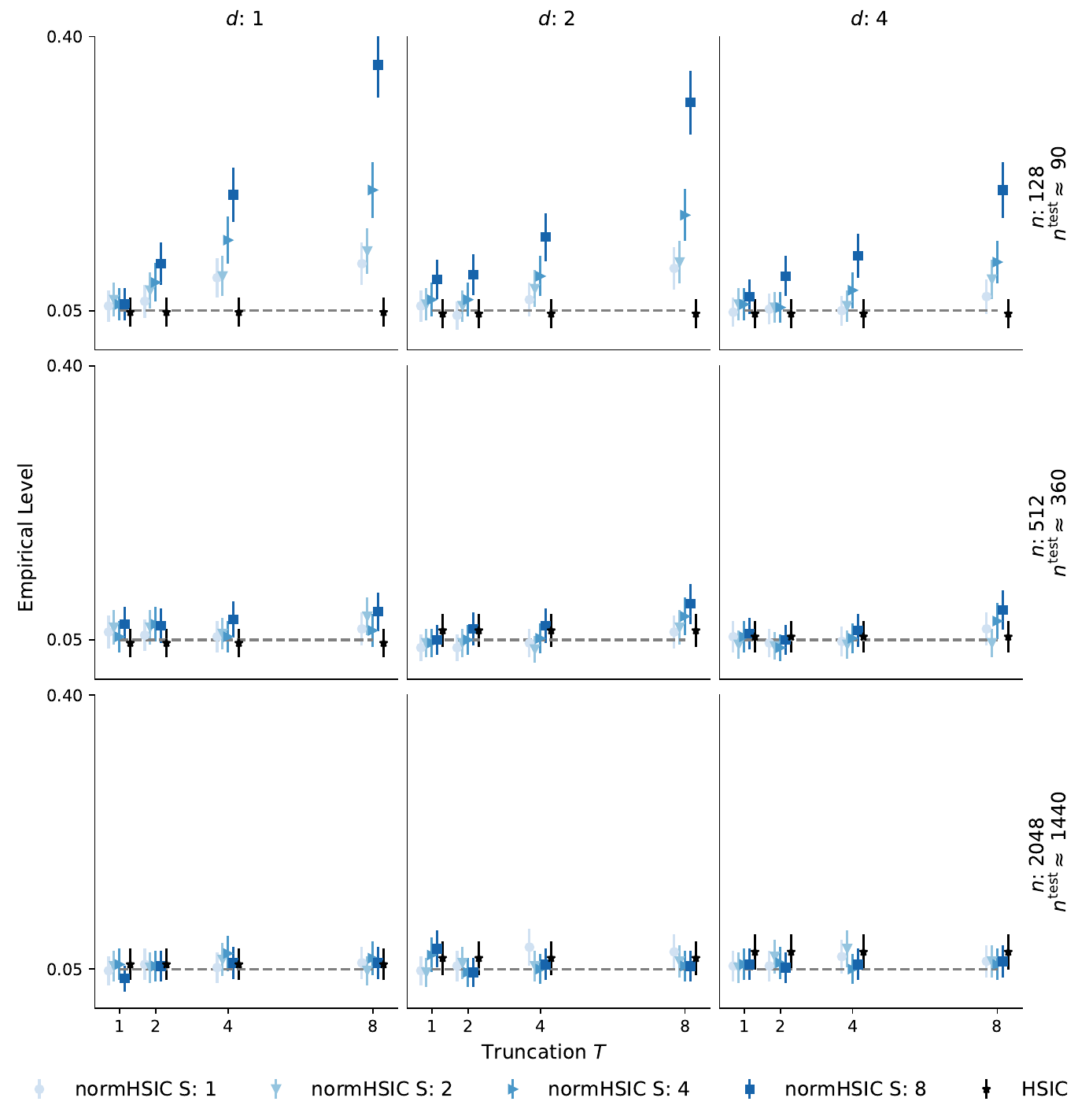}
    \caption{Empirical level at different combinations of truncation hyperparameters $S$ and $T$. For $n \in \{128, 512, 2048 \}$ (rows) and $ d \in \{1, 2, 4\}$ (columns). The size of the test sets as in Theorem\ref{theorem: chi2 of null dist} are noted $\ntest \in \{90, 360, 1440\}$. Marginal Distributions are Uniform.}\label{fig: hsic comparision level dist c}
\end{figure}

\begin{figure}
    \centering
    \includegraphics[width=\linewidth]{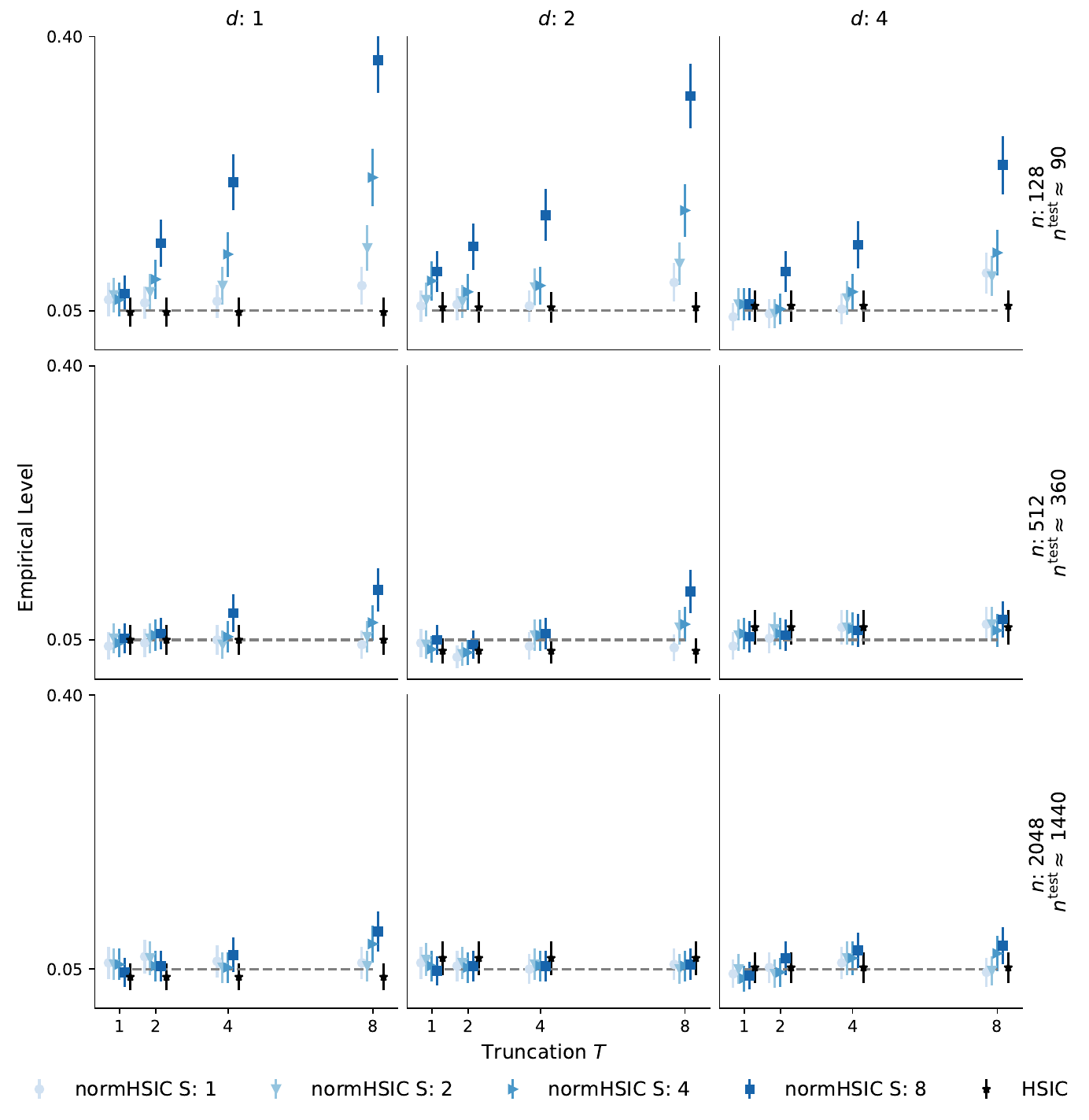}
    \caption{Empirical level at different combinations of truncation hyperparameters $S$ and $T$. For $n \in \{128, 512, 2048 \}$ (rows) and $ d \in \{1, 2, 4\}$ (columns). The size of the test sets as in Theorem\ref{theorem: chi2 of null dist} are noted $\ntest \in \{90, 360, 1440\}$. Marginal Distributions are a symmetric mixture of multi-modal Gaussians.}\label{fig: hsic comparision level dist g}
\end{figure}

\begin{figure}
    \centering
    \includegraphics[width=\linewidth]{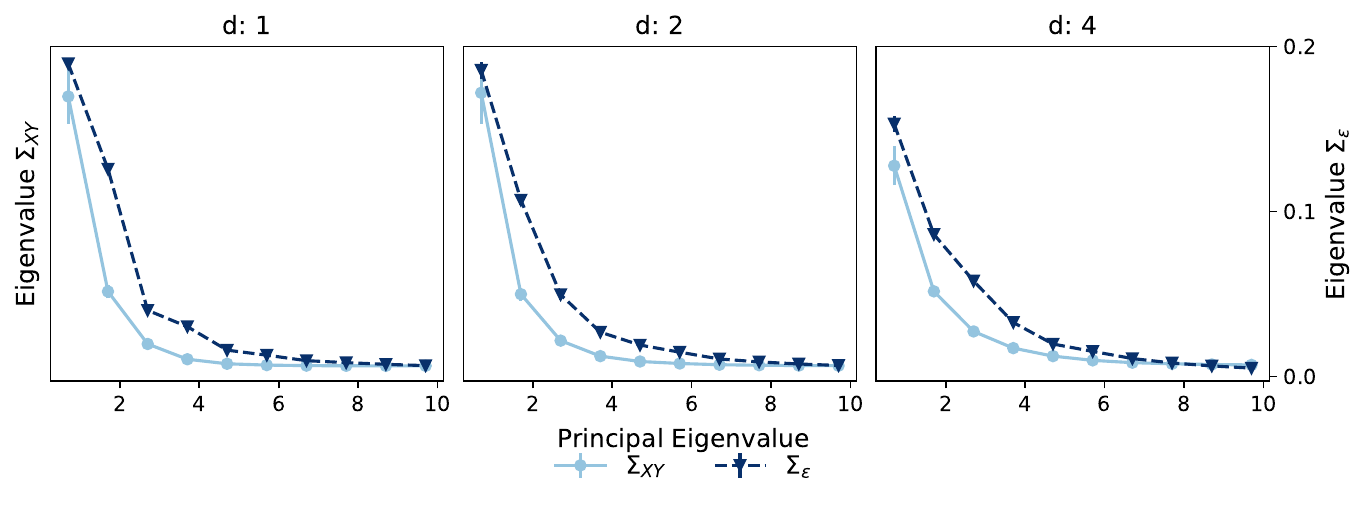}
    \caption{Estimation of eigenvalues of empirical covariance operators $\CovYXempTrain$ and $\CovEemp$ under the null hypothesis ($\theta$ = 0). The samples are of size $n = 512$ and $\ntest \approx 360$ with $d \in \{1, 2, 4\}$ (columns). Marginal Distributions are Student T-Distributions with 3 degrees of freedom.}\label{fig: sup_mat spectre of CovYX and Cov E}
\end{figure}

\begin{figure}
    \centering
    \includegraphics[width=\linewidth]{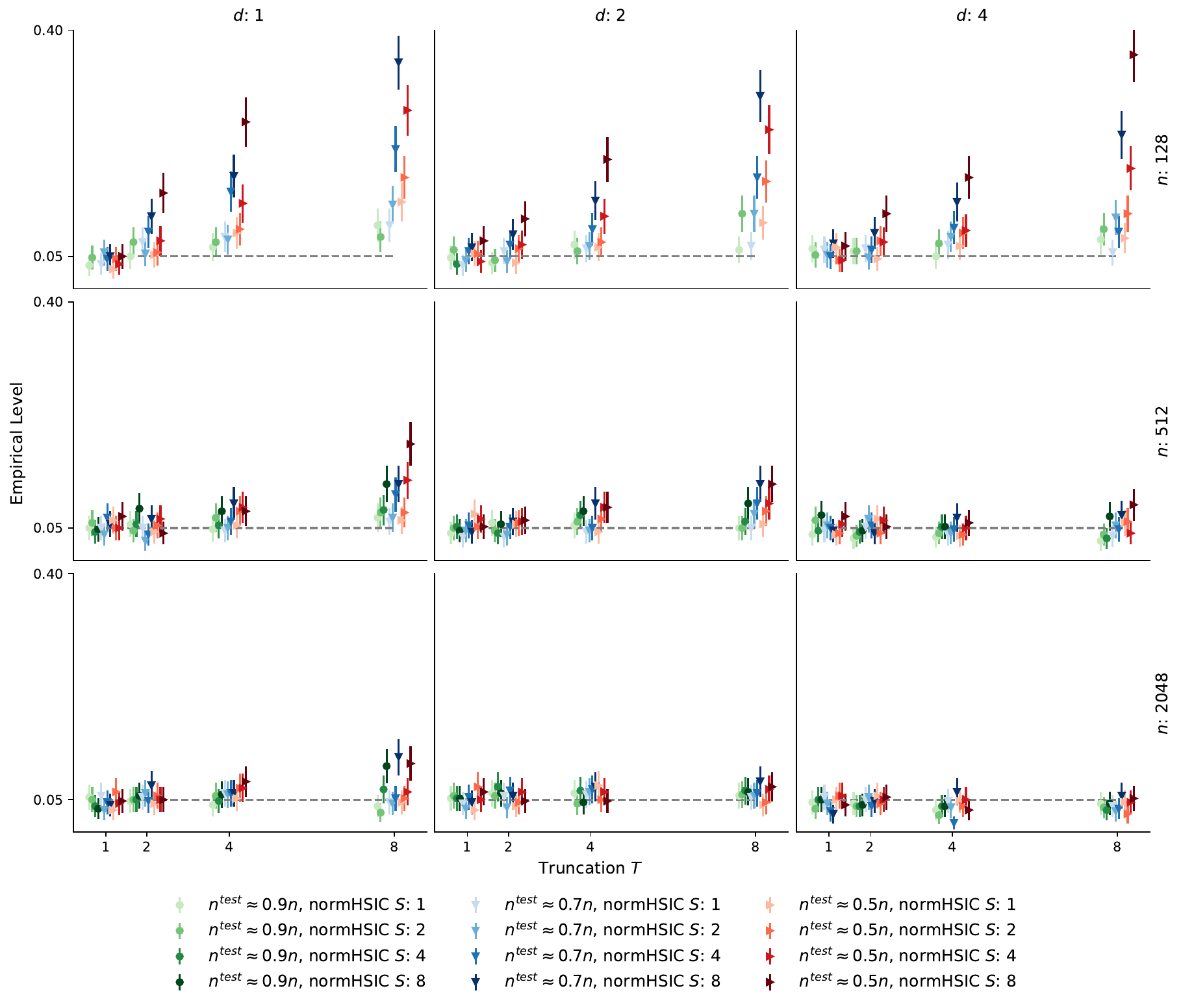}
    \caption{Empirical level for aggregated normHSIC statistic at different combinations of truncation hyperparameters $S$ and $T$ and size of test set $\ntest$ as a proportion of the size of the train set $n$. For $n \in \{128, 512, 2048 \}$ (rows) and $ d \in \{1, 2, 4\}$ (columns). Marginal Distributions are Student T-Distributions with 3 degrees of freedom.}\label{fig: proportion train level}
\end{figure}

\begin{figure}
    \centering
    \includegraphics[width=0.9\linewidth]{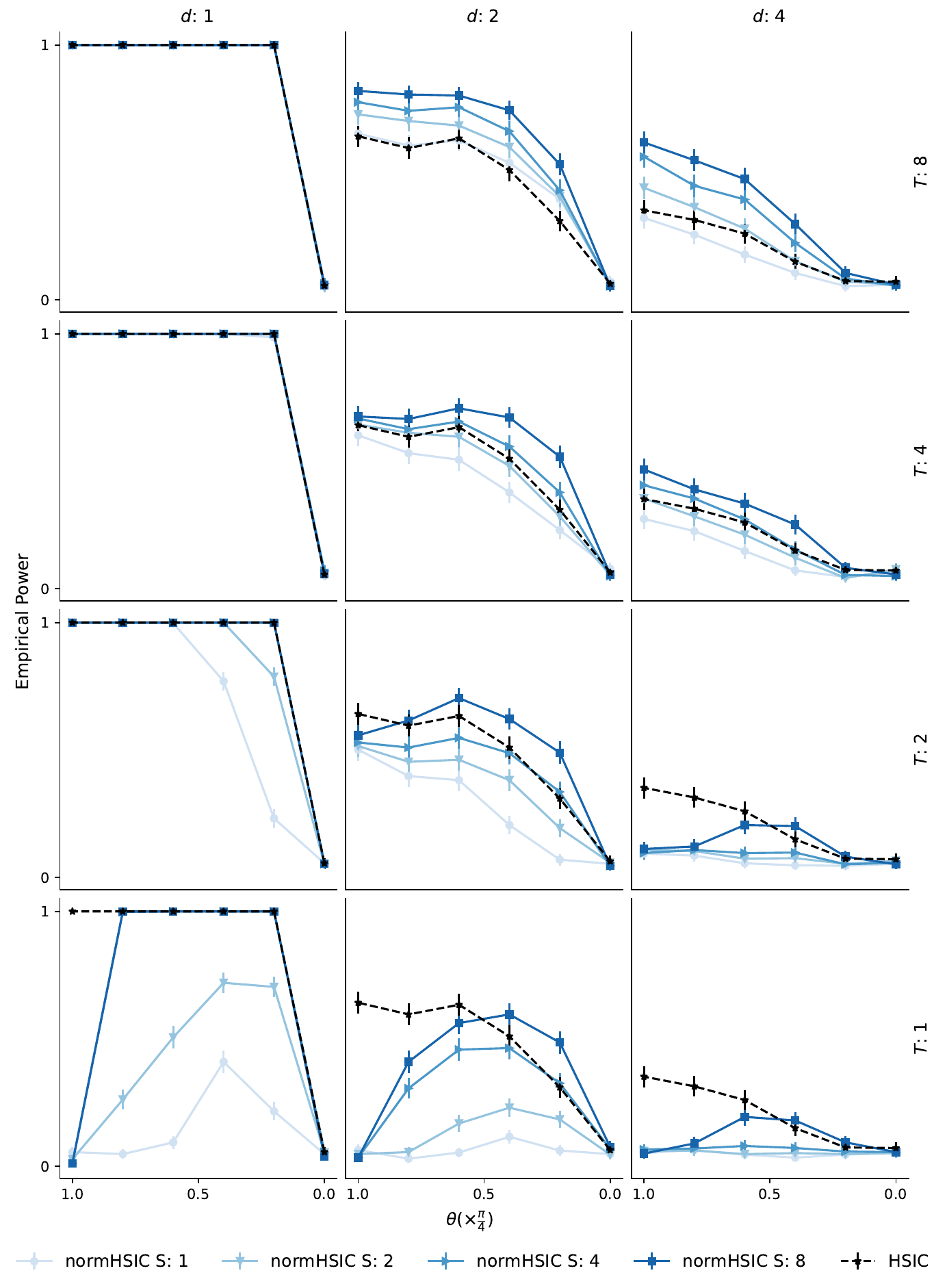}
    \caption{Empirical power against decreasing dependence. For $n = 2048$ ($\widetilde{n} \approx 1440$), $T \in \{8, 4, 2, 1\}$ (rows) and $d \in \{1, 2, 4\}$ (columns). Marginal Distributions are Uniform.}\label{fig: hsic comparision power dist c n 2048}
\end{figure}

\begin{figure}
    \centering
    \includegraphics[width=0.9\linewidth]{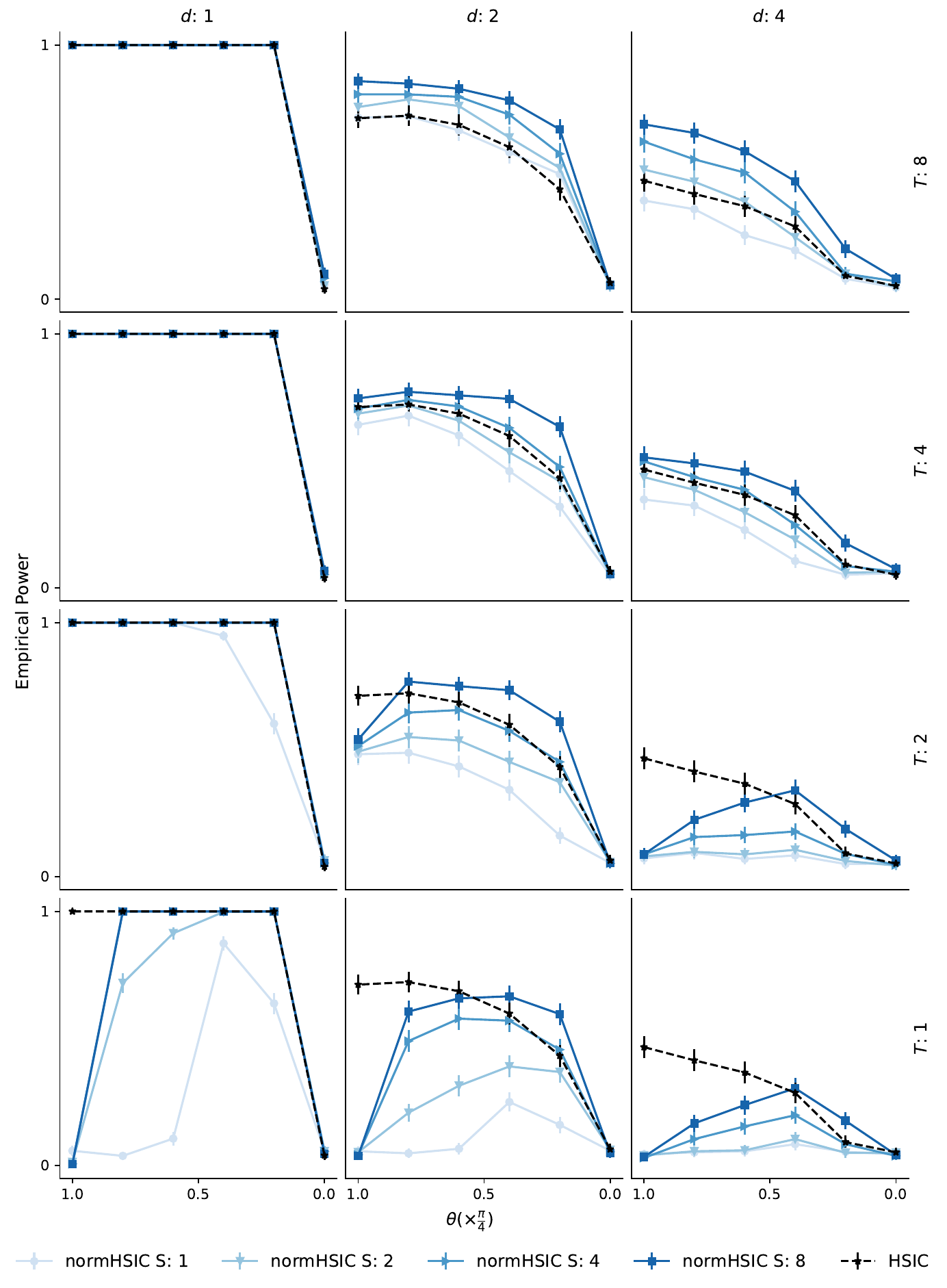}
    \caption{Empirical power against decreasing dependence. For $n = 2048$ ($\widetilde{n} \approx 1440$), $T \in \{8, 4, 2, 1\}$ (rows) and $d \in \{1, 2, 4\}$ (columns). Marginal Distributions are a symmetric mixture of multi-modal Gaussians.}\label{fig: hsic comparision power dist g n 2048}
\end{figure}

\begin{figure}
    \centering
    \includegraphics[width=0.9\linewidth]{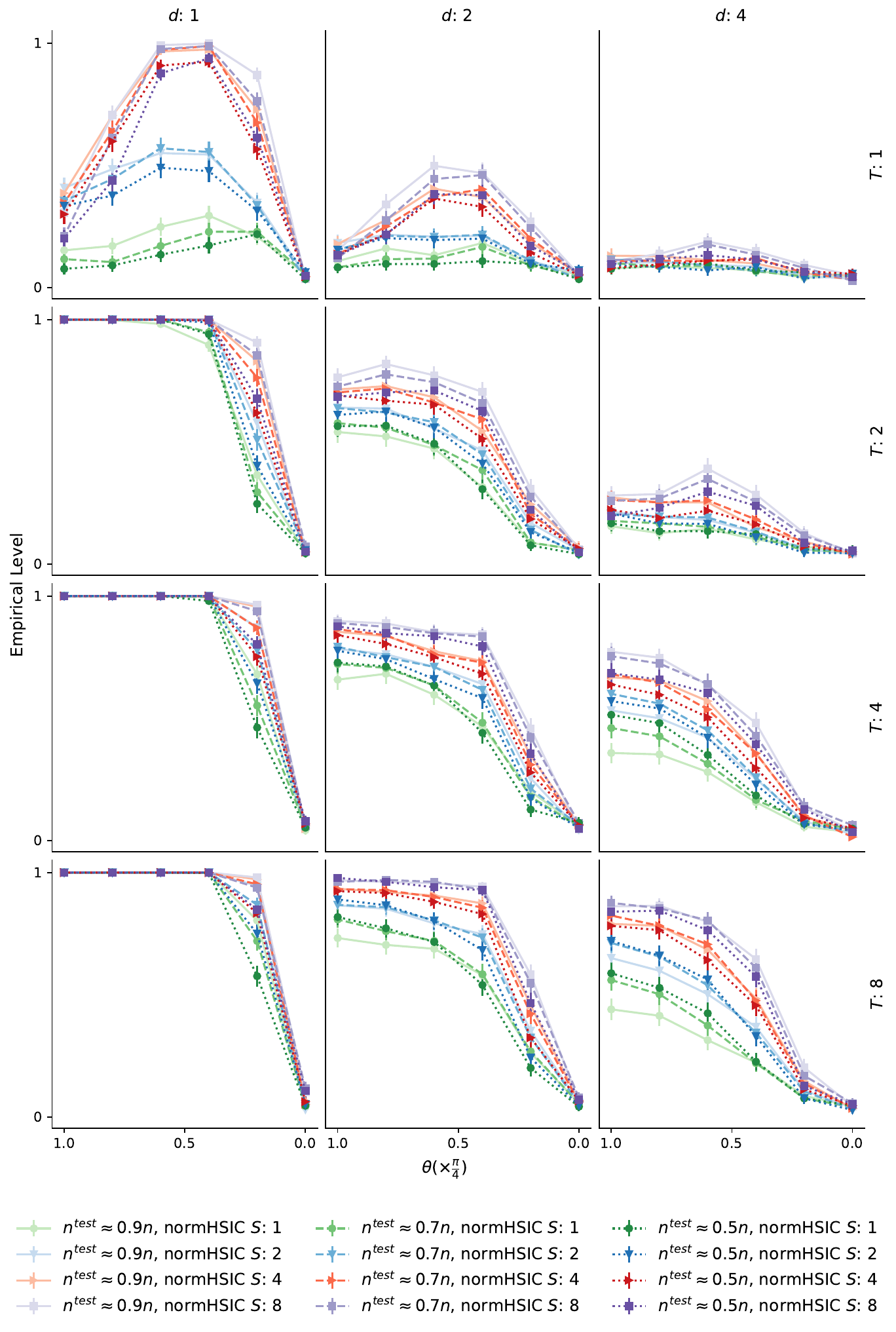}
    \caption{Empirical power against decreasing dependence. For $n = 2048$ and varying $\ntest \in \{0.5, 0.8, 0.9\} \times n$, $T \in \{8, 4, 2, 1\}$ (rows) and $d \in \{1, 2, 4\}$ (columns). Marginal Distributions are Student T-Distributions with 3 degrees of freedom.}\label{fig: proportion train power}
\end{figure}

\begin{figure}
    \centering
    \includegraphics[width=\linewidth]{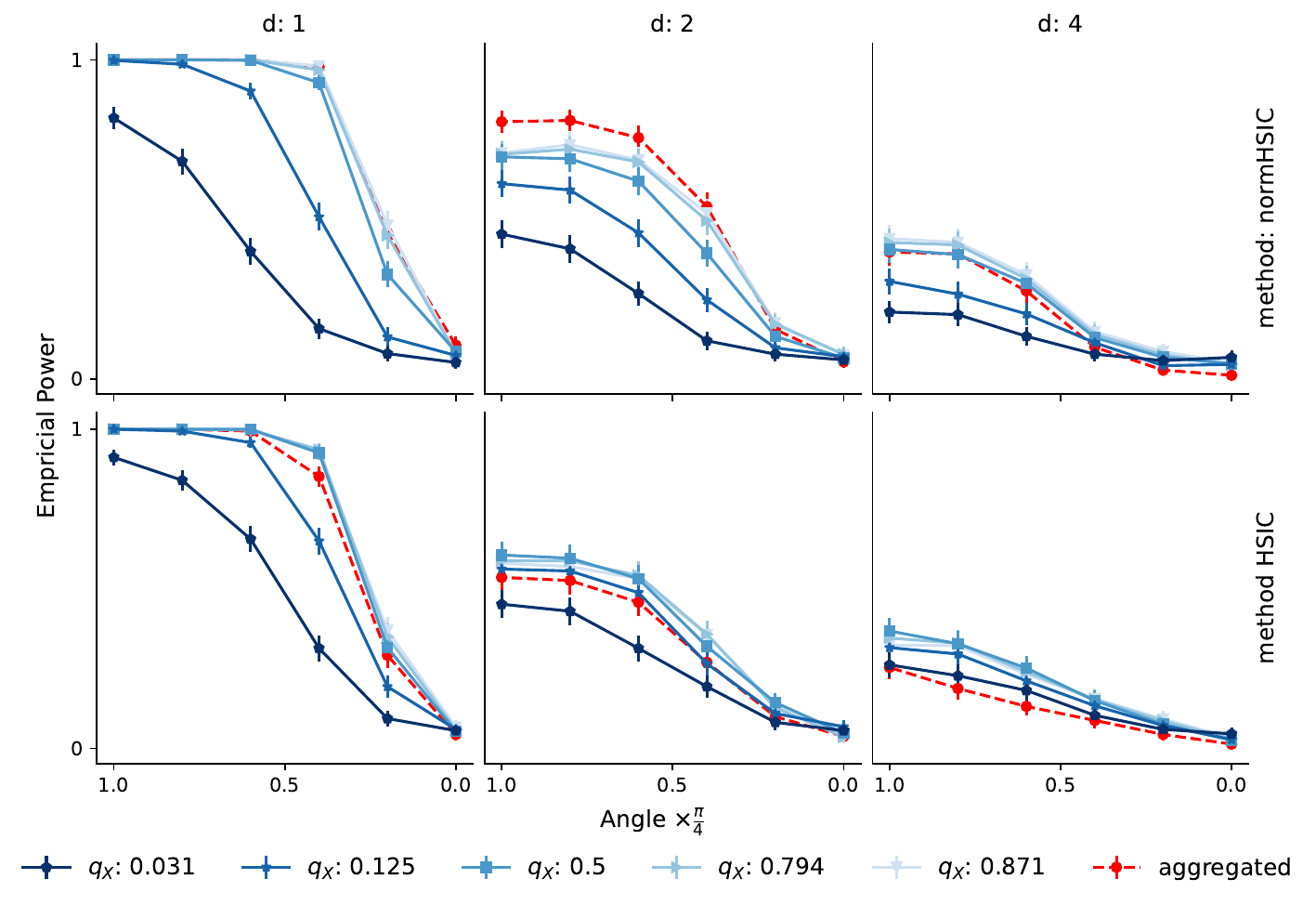}
    \caption{Empirical power for normHSIC and HSIC\@. Taking the bandwidths for $\kerX$ as the quantiles $\{2^{-5}, 2^{-3}, 2^{-1}, 2^{-\frac{1}{3}}, 2^{-\frac{1}{5}}\}$ and $\kerY$ as the median of the strictly positive values of the distance matrix. For $ d \in \{1, 2, 4\}$ (columns). The samples are of size $n = 512$ and the size of the test set as in Theorem\ref{theorem: chi2 of null dist} is $\ntest \approx 360$. Marginal Distributions are Student T-Distributions with 3 degrees of freedom. For normHSIC $\dimsubspHiX = \dimsubspHiY = 4$. Aggregated $p$-values are computed using the Bonferroni procedure. Aggregated power should be compared with the power at $q_X=0.5$ that was used in the original simulations.}\label{fig: hsic comparision quantiles qX power}
\end{figure}

\begin{figure}
    \centering
    \includegraphics[width=\linewidth]{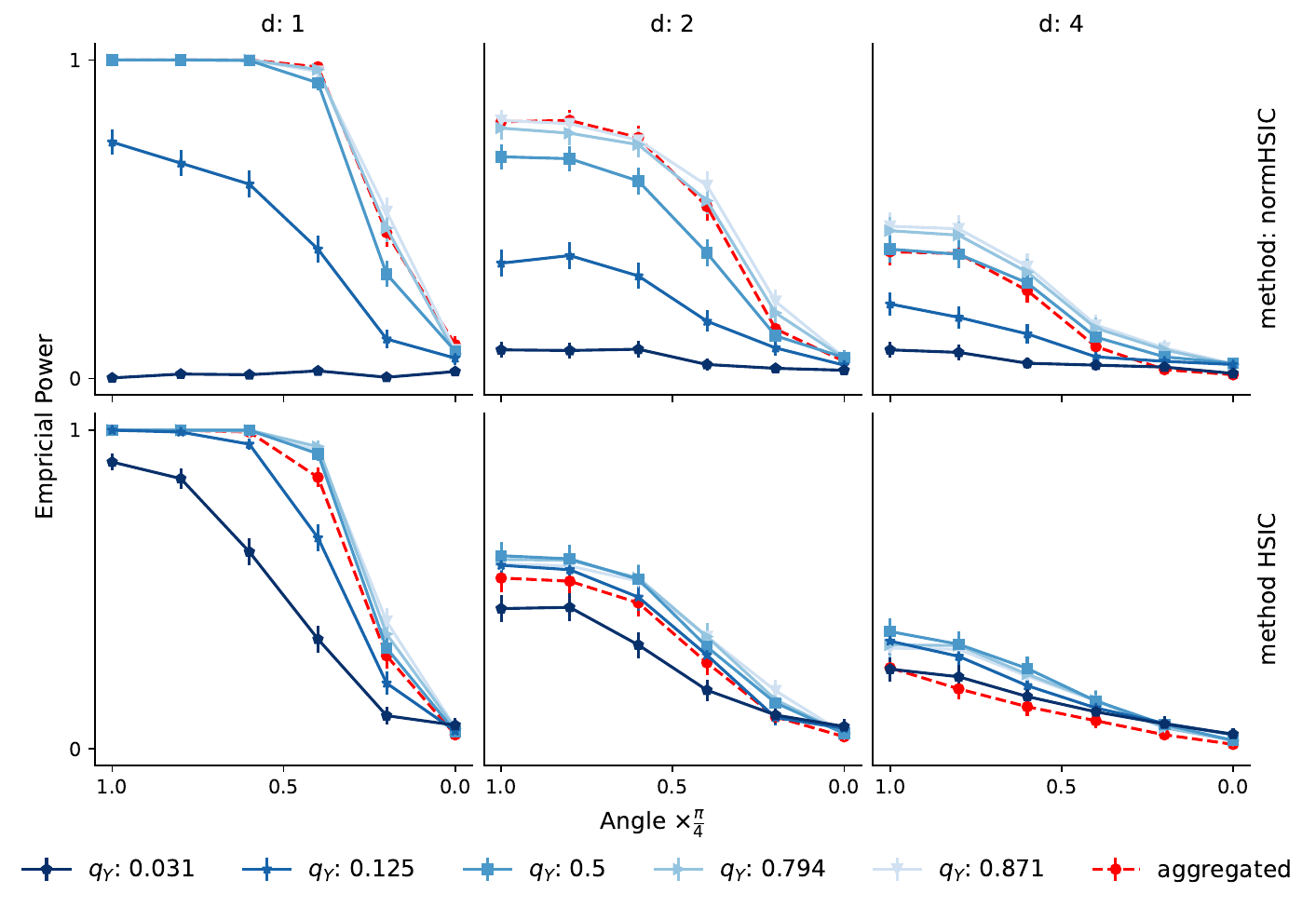}
    \caption{Empirical power for normHSIC and HSIC\@. Taking the bandwidths for $\kerY$ as the quantiles $\{2^{-5}, 2^{-3}, 2^{-1}, 2^{-\frac{1}{3}}, 2^{-\frac{1}{5}}\}$ and $\kerX$ as the median of the strictly positive values of the distance matrix. For $ d \in \{1, 2, 4\}$ (columns). The samples are of size $n = 512$ and the size of the test set as in Theorem\ref{theorem: chi2 of null dist} is $\ntest \approx 360$. Marginal Distributions are Student T-Distributions with 3 degrees of freedom. For normHSIC $\dimsubspHiX = \dimsubspHiY = 4$. Aggregated $p$-values are computed using the Bonferroni procedure. Aggregated power should be compared with the power at $q_Y=0.5$ that was used in the original simulations.}\label{fig: hsic comparision quantiles qY power}
\end{figure}

\begin{figure}[ht]
    \centering
    \includegraphics[scale=0.5]{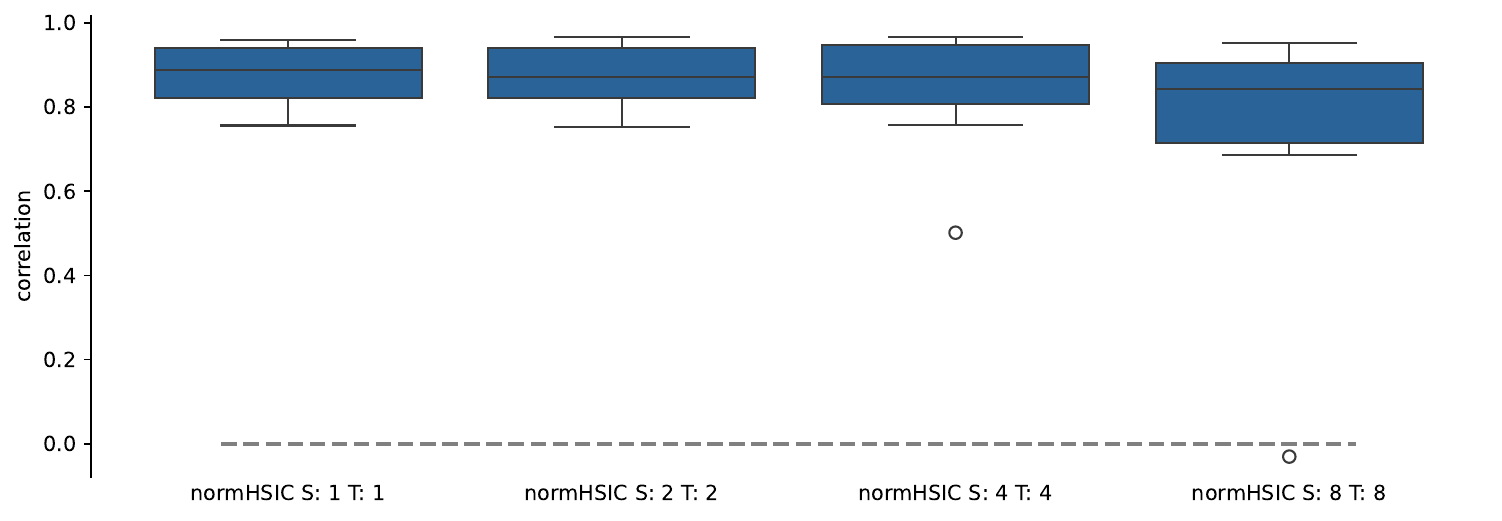}
    \caption{Accuracy of spatially variable gene (SVG) detection for varying truncation parameters of $normHSIC$. Accuracy is measured by the correlation between the simulated strength of spatial variation and the spatial variability scores reported by each method, across 7 simulated datasets from a range of tissue types and technologies.}\label{fig: accuracy_truncation_comparision}
\end{figure}

\begin{figure}[ht]
    \centering
    \includegraphics[scale=0.5]{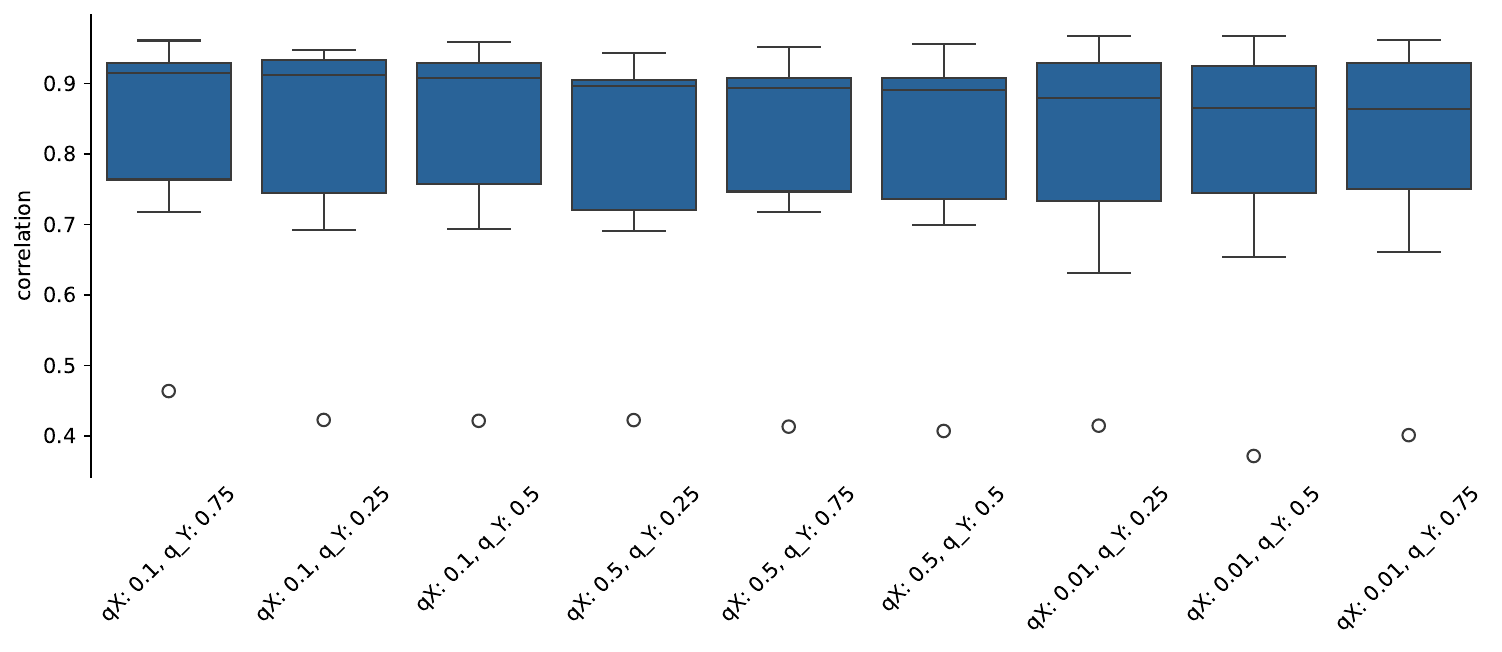}
    \caption{Accuracy of spatially variable gene (SVG) detection for varying quantile of distance matrix used for the kernel bandwidth of $normHSIC$. Accuracy is measured by the correlation between the simulated strength of spatial variation and the spatial variability scores reported by each method, across 7 simulated datasets from a range of tissue types and technologies.}\label{fig: accuracy_quantile_comparision}
\end{figure}

\begin{figure}[ht]
    \centering
    \includegraphics[scale=0.5]{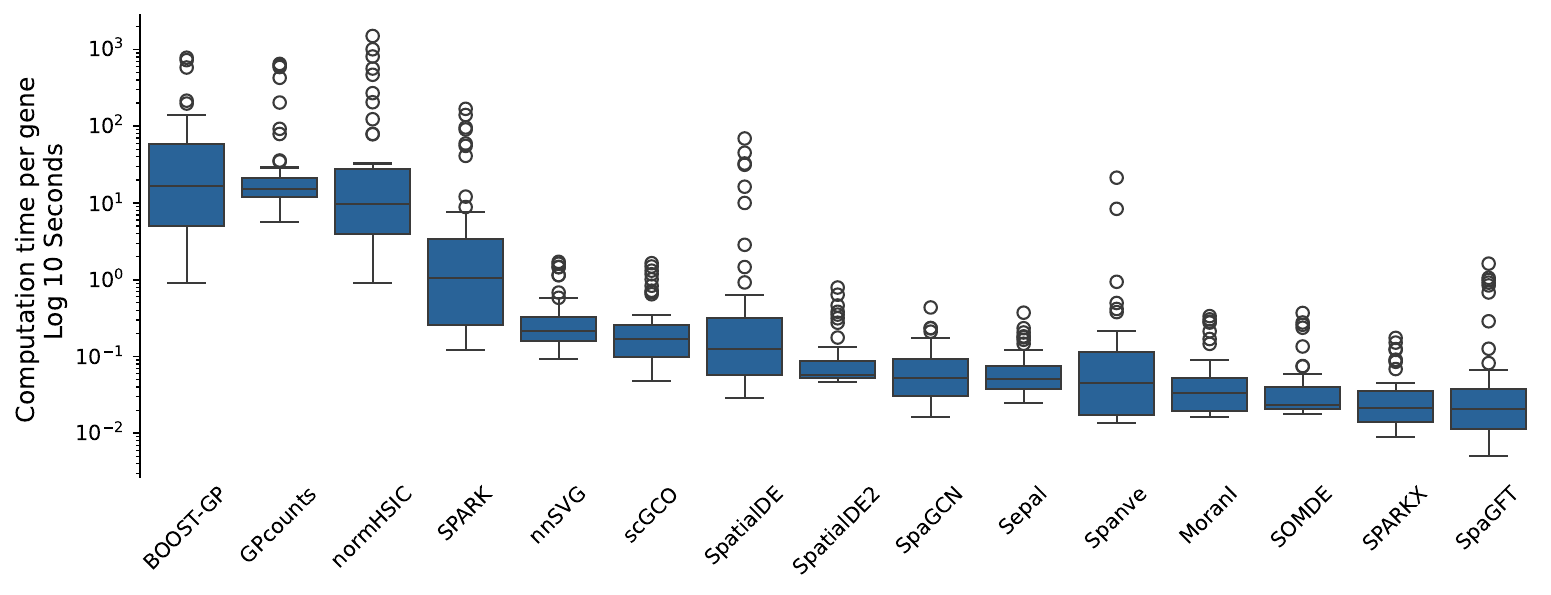}
    \caption{Computation time per gene of spatially variable gene (SVG) detection methods. Across 7 simulated datasets from a range of tissue types and technologies.}\label{fig: svg benchmark computation time}
\end{figure}

\begin{figure}
    \centering
    \includegraphics[width = 0.6\linewidth]{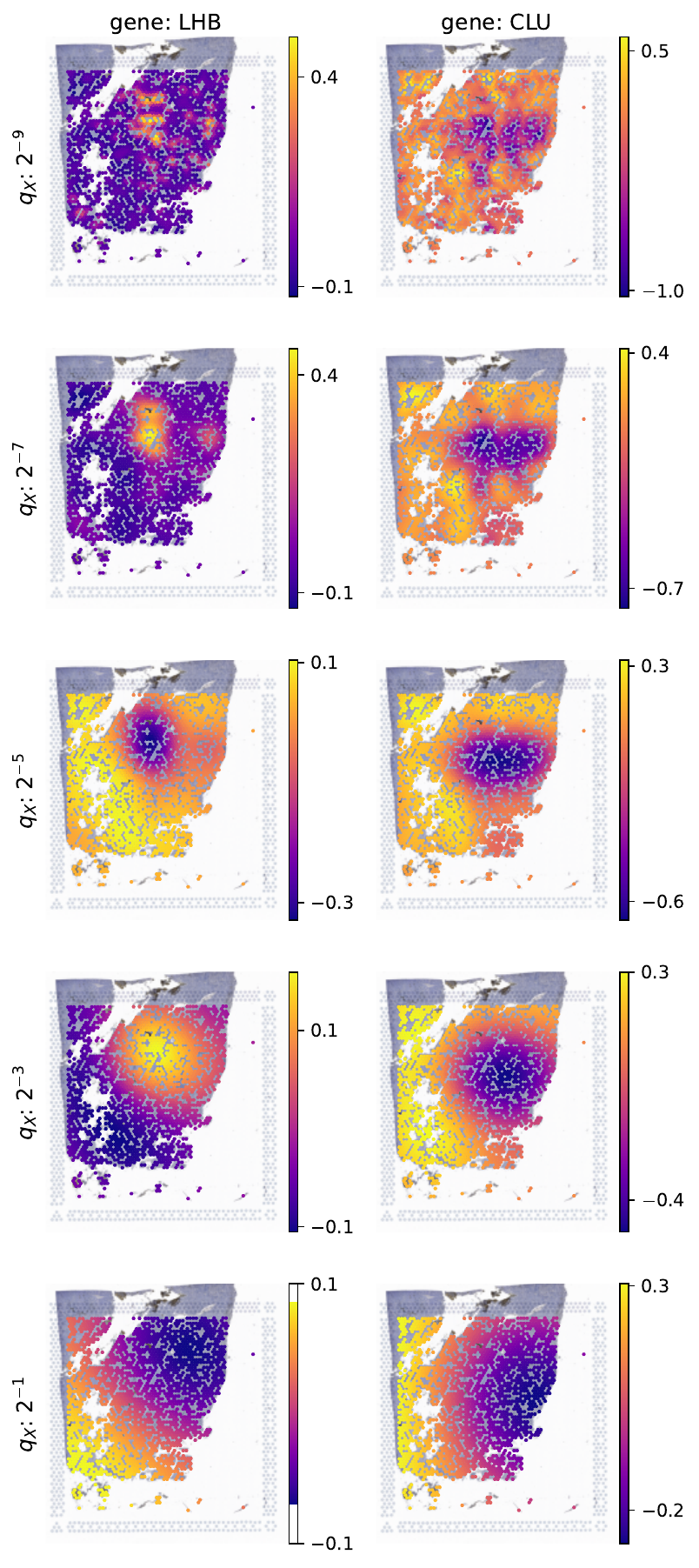}
    \caption{$\predprojembY{}$ against $X$. $\predprojembY{\bullet 1}$ computed from $X$ cell locations and $Y$ gene expression of genes \textit{LHB} (left column) and \textit{CLU} (right column). Taking the $\{2^{-9}, 2^{-7}, 2^{-5}, 2^{-3}, 2^{-1}\}$ quantiles ($q_X$) of the strictly positive distance matrix for $X$ for bandwidths of kernel $X$ (rows). P-values for gene \textit{LHB} (quantiles smallest to largest): $6.5 \times 10^{-34}, 1.7 \times 10^{-51}, 8.4 \times 10^{-46}, 7.5 \times 10^{-30}, 1.2 \times 10^{-12}$. For gene \textit{CLU}: $1.5 \times 10^{-147}, 2.5 \times 10^{-157}, 1.1 \times 10^{-154}, 4.3 \times 10^{-125}, 3.7 \times 10^{-64}$.}\label{fig: predB vs X for LHB CLU quantiles X}
\end{figure}

\end{appendix}

\end{document}